\documentclass[12pt,a4paper]{article}
\usepackage[T1]{fontenc}
\usepackage{lmodern,amsmath,amssymb,amsthm,bm,mathtools}
\usepackage[margin=27mm]{geometry}
\usepackage{setspace,booktabs}
\usepackage[round,authoryear]{natbib}
\usepackage[hidelinks]{hyperref}
\usepackage{comment}
\allowdisplaybreaks[2]
\newtheorem{theorem}{Theorem}
\newtheorem{lemma}[theorem]{Lemma}
\newtheorem{corollary}[theorem]{Corollary}
\theoremstyle{definition}
\newtheorem{assumption}{Assumption}
\newtheorem{example}{Example}
\title{Identification and maximum likelihood estimation of sequential multivariate probit models and their extensions}
\author{%
    Sofiia Dolgikh\\
    {\small Department of Theoretical Economics, HSE University}\\
    Bogdan Potanin\\
    {\small Department of Applied Economics, HSE University}\\
}

\date{}
\begin{document}
\maketitle
\begin{abstract}
\textbf{Purpose.}
We develop identification and maximum likelihood estimation theory for sequential multivariate probit models with an arbitrary number of selection criteria and extend the analysis to more general observation mechanisms.

\textbf{Methods.}
Combining real analyticity of the multivariate normal CDF with limiting-probability arguments, we derive geometric identification conditions on regression coefficients and extend these arguments to directional derivatives of sequential probabilities.

\textbf{Results.}
The proposed conditions, imposed only at the true parameter vector, ensure global identification without requiring exclusion restrictions, independent variation of all indices or unbounded regressor support. Four is the smallest number of continuous regressors for which these conditions can hold for an arbitrary number of binary equations. Under the identification conditions and standard sampling and compactness assumptions, maximum likelihood estimators exist and are strongly consistent without moment restrictions on the regressors. Finite second moments of the regressors additionally ensure finiteness and positive definiteness of the Fisher information matrix and, under further standard regularity conditions, asymptotic normality.

\textbf{Conclusion.}
Identification and strong consistency extend to more general observation mechanisms, including endogenous switching in binary equations, through sequential subsystems whose outcomes can be reconstructed from the observed data. Of independent mathematical interest, we establish sharp linear and quadratic growth bounds in the norm of the centered arguments for mixed argument--covariance derivatives and second covariance derivatives of the multivariate normal log-CDF, respectively.
\end{abstract}


\section{Introduction}\label{sec:intro}

Non-random sample selection arises when the observability of outcomes is related to the underlying processes generating their values. While extensively investigated in the context of continuous outcomes, it is also relevant to categorical ones. Of particular interest among models with categorical outcomes are those with sequential sample selection, in which the realizations of preceding variables determine the observability of subsequent ones.

Sequential multivariate probit models and related models with sequential observation mechanisms have found applications in various areas of empirical research, including educational transitions \citep{Pal2004}, union organizing drives \citep{Ferguson2008} and credit rationing among firms \citep{DrakosGiannakopoulos2018}. In medical research, sequential observation mechanisms arise in discrete-time survival analysis, where survival over each interval is modeled conditional on survival through the preceding intervals \citep{Barrett2015}, and in studies of in vitro fertilization, where subsequent outcomes are observed only upon successful completion of the preceding stages \citep{Maity2014}. Sequential multivariate probit models are also closely related to endogenous switching probit models, in which a binary selection variable determines which of the regime-specific outcomes is observed \citep{LokshinSajaia2011}.

Despite the widespread use of sequential multivariate probit models in empirical research and the availability of software for their estimation, such as the Stata command \texttt{cmp} \citep{Roodman2011} and the R package \texttt{switchSelection} \citep{Potanin2026switchSelection}, relatively little attention has been devoted to their theoretical properties. An early formulation of the two-equation special case, commonly referred to as a probit model with sample selection, was proposed by \citet{VanDeVenVanPraag1981}. \citet{Meng1985} consider this model alongside other bivariate probit models with incomplete observability, examining local identification and losses in asymptotic efficiency relative to full observability. To facilitate estimation of the probit model with sample selection without exclusion restrictions, \citet{Sartori2003} proposes a maximum likelihood estimator based on the assumption of identical errors in the selection and outcome equations. Allowing for imperfectly correlated errors, \citet[Proposition~2 and Remark~7]{Freedman2010} establish sufficient conditions for identification under exclusion restrictions, assuming full joint support of the equation-specific regressors and at least one nonzero slope coefficient. Beyond the two-equation case, \citet[Section~4]{Lee1995} extends semiparametric maximum likelihood estimation to sequential choice models with correlated errors, establishing consistency and asymptotic normality under regularity conditions but assuming identification rather than deriving sufficient conditions for it. For a three-equation sequential probit model, \citet{LahiriSong1999} develop a Lagrange multiplier test of joint normality based on an Edgeworth expansion. \citet{Lahiri2020} derive likelihood functions for a four-equation sequential probit model with and without information on intermediate decisions, discussing identification issues without establishing general sufficient conditions for identification.

Identification has been more extensively studied in the closely related class of discrete-time duration models, in which the occurrence of an event precludes observation of subsequent transition decisions. For such models, sufficient conditions for semiparametric identification of regression coefficients and the joint error distribution exploit independent variation of the indices without necessarily imposing equation-specific exclusion restrictions \citep{HeckmanNavarro2007,AbbringHeckman2008}.

Identification has also been studied in multivariate probit models with partial observability \citep{Poirier1980,Poirier2014} and endogenous binary regressors. For recursive probit models, \citet{Mourifie2014} demonstrate that the identification criterion of \citet{Wilde2000} based on the presence of a varying regressor in each equation is insufficient. Subsequent research examines the role of exclusion restrictions \citep{HanVytlacil2017, HanLee2019} and identification by functional form \citep{LiPoskittZhao2019}. These results do not directly extend to sequential probit models, where preceding binary outcomes determine the observability of subsequent outcomes rather than entering the corresponding equations as endogenous regressors. Limiting-probability arguments have also been employed by \citet[Theorem~2]{KomarovaMatcham2026} to establish semiparametric identification of regression coefficients in multivariate ordered choice models with interdependent thresholds, relying on equation-specific exclusion restrictions. To our knowledge, sufficient conditions for global identification of sequential multivariate probit models with an arbitrary number of equations that require neither exclusion restrictions nor independent variation of all the linear indices have yet to be established.

The first contribution of this paper is to establish sufficient conditions for global identification of sequential multivariate probit models with an arbitrary number of selection criteria. While \citet{Freedman2010} exploit exclusion restrictions and full joint support of equation-specific regressors to establish identification in the bivariate case, we develop limiting-probability arguments based on geometric conditions on the vectors of regression coefficients. These conditions admit an interpretation in terms of directions of joint variation of the regressors and allow for identification without imposing exclusion restrictions or requiring independent variation of all the linear indices. Furthermore, exploiting real analyticity in identification arguments \citep{IariaWang2025}, we establish that the proposed limiting-probability arguments remain applicable even under bounded regressor support. The geometric conditions are imposed only at the true parameter vector and do not require full column rank of the matrix of coefficients on continuous regressors. In particular, we establish that four is the smallest number of continuous regressors for which these conditions can hold for an arbitrary number of binary equations.

The second contribution concerns maximum likelihood estimation and statistical inference. Global identification alone does not ensure positive definiteness of the Fisher information matrix, which is essential for conventional likelihood-based inference. By extending our identification arguments to the directional derivatives of the sequential probabilities, we establish positive definiteness under the same identification conditions and finite variances of the regressors. Furthermore, exploiting the structure of the likelihood function and adapting classical results on extremum estimation \citep{Jennrich1969, Wooldridge2002, ChafaiConcordet2007}, we establish existence and strong consistency of maximum likelihood estimators without moment restrictions on the regressors. Under finite variances of the regressors and additional standard regularity conditions, we establish asymptotic normality of maximum likelihood estimators and strong consistency of the estimator of the Fisher information matrix.

The third contribution of this paper is to extend the identification and strong consistency results to a broader class of multivariate probit models. Lower-dimensional components of statistical models have been exploited in composite likelihood estimation \citep{Varin2011}, in the identification and estimation of conventional multivariate probit models through their bivariate marginals \citep{Mullahy2016}, and in identification analysis under pairwise partial observability \citep[Section~5]{Poirier2014}. We establish general conditions under which identification of the parameters entering the likelihood function of the original system follows from identification of its sequential subsystems whose outcomes can be reconstructed from the observed data. Unlike composite likelihood approaches, we retain the original likelihood function for estimation. The proposed framework encompasses various observation mechanisms encountered in empirical research, including those arising in studies of low pay transitions \citep{CappellariJenkins2006}, consent bias in household surveys \citep{Jenkins2006} and models with endogenous switching in binary equations \citep{LokshinSajaia2011,Hasebe2022}. Importantly, the proposed approach remains applicable when some potential binary outcomes are mutually exclusive in terms of their observability.

As a contribution of independent mathematical interest, we extend the results of \citet{Potanin2026bounds} on the derivatives of the log-CDF of the multivariate normal distribution. Combining previously established bounds with properties of truncated normal distributions \citep{Manjunath2021}, log-concavity \citep{Prekopa1973} and the reduction formula of \citet{Plackett1954}, we derive explicit bounds on mixed argument--covariance derivatives and second covariance derivatives that grow at most linearly and quadratically in the norm of the centered arguments, respectively. We also establish that these orders of growth are sharp. The bounds hold uniformly over compact sets of positive definite covariance matrices, allowing us to control the growth of Gaussian log-likelihood Hessians and thereby facilitating verification of the regularity conditions for asymptotic normality in a broad class of models whose likelihood contributions are represented by multivariate normal probabilities.

The structure of the paper is as follows. Section~\ref{sec:model} introduces the model, while Sections~\ref{sec:id} and \ref{sec:est} develop its identification and estimation theory. Section~\ref{sec:extensions} considers more general observation mechanisms. Section~\ref{sec:aux} outlines the proofs and presents bounds on derivatives of the multivariate normal log-CDF. Complete proofs and the remaining auxiliary theoretical results are provided in the supplementary material.

\section{Sequential multivariate probit model}\label{sec:model}

Consider $n_{Z}\geq 1$ latent binary (selection) variables:
\begin{equation}\label{eq:latent}
    Z_{ji}^{*}=
    \begin{cases}
    1\text{, if }W_{i}\gamma_{j} + U_{ji}\geq 0\\
    0\text{, otherwise}
    \end{cases},\qquad j\in\{1, \ldots, n_{Z}\},
\end{equation}
where $U_{ji}$ is a random error, $W_{i}$ is an $n_W$-dimensional row vector of regressors and $\gamma_{j}$ is an $n_{W}$-dimensional column vector of regression coefficients. Notice that no exclusion restrictions are imposed, since the set of regressors is the same in all equations.

The model is sequential in the sense that $Z_{1i}^{*}$ is always observed, whereas each subsequent variable $Z_{ji}^{*}$ is observed only when all preceding variables equal one. Thus, $Z_{1i}=Z_{1i}^{*}$ and for $j\geq 2$, we have:
\begin{equation}\label{eq:observed}
    Z_{ji}=\begin{cases}
    Z_{ji}^{*}\text{, if }Z_{1i}^{*}=\cdots=Z_{(j-1)i}^{*} = 1\\
    -1\text{, otherwise}
    \end{cases},
\end{equation}
where $-1$ indicates that the corresponding binary variable is not observed. Denote by $Z_{i}^{*}=(Z_{1i}^{*}, \ldots, Z_{n_{Z} i}^{*})$ and $Z_{i} = (Z_{1i}, \ldots, Z_{n_{Z} i})$ the vectors of latent and observed selection variables, respectively.

For example, in the context of credit rationing studied by \citet{DrakosGiannakopoulos2018}, we have $Z_{i} = (Z_{1i}, Z_{2i}, Z_{3i})$, where the components indicate whether a firm needs a bank loan ($Z_{1i} = 1$), applies for it ($Z_{2i} = 1$) and faces bank credit rationing ($Z_{3i} = 1$), respectively. Thus, $Z_{i}=(1, 0, -1)$ corresponds to a firm that needs a loan but does not apply for it, so that the bank's lending decision is not observed, whereas $Z_{i} = (1, 1, 0)$ corresponds to a firm that needs a loan, applies for it and is not credit rationed.

Following the conventional specification of probit models with sample selection \citep{VanDeVenVanPraag1981, LahiriSong1999, Freedman2010, Lahiri2020}, we assume that the error vector $U_{i} = (U_{1i}, \ldots, U_{n_{Z} i})$ follows a multivariate normal distribution and is independent of the regressors:
\begin{align}\label{eq:errors}
    U_{i}\mid W_{i}&\sim \text{N}\left(\begin{bmatrix} 0 & \cdots & 0 \end{bmatrix}, \Sigma\right),\nonumber\\
    \Sigma &= \operatorname{Cov}\left(U_{i}\right) =
    \begin{bmatrix}
    1             & \rho_{12}  &\cdots  &\rho_{1n_Z} \\
    \rho_{12}     & 1          &\cdots &\rho_{2n_Z} \\
    \vdots        &\vdots      &\ddots &\vdots      \\
    \rho_{1n_{Z}} &\rho_{2n_Z} &\cdots & 1
    \end{bmatrix},
\end{align}
where $\Sigma$ is positive definite, the variances of the random errors are normalized to one and $\rho_{jt} = \operatorname{Corr}\left(U_{ji},U_{ti}\right)$. The conditional distribution in (\ref{eq:errors}) is understood to be specified for every $w\in\mathbb{R}^{n_W}$.

The parameter vector consists of the regression coefficients and the error correlations:
\begin{align}\label{eq:theta}
    \theta=(\gamma_{1}^{T}, \ldots, \gamma_{n_{Z}}^{T}, \rho_{12},\ldots, \rho_{(n_{Z} - 1)n_{Z}})^{T},
\end{align}
where the correlation coefficients $\rho_{jt}$, $1\leq j < t\leq n_{Z}$, are ordered lexicographically by the pairs $(j, t)$, and $n_{\theta} = n_{Z} n_{W} + n_{Z} (n_{Z} - 1) / 2$ is the dimension of $\theta$.

Let $\mathcal{D}$ denote the open set of all parameter vectors for which $\Sigma$ is positive definite. Let $\Theta\subseteq \mathcal{D}$ be the parameter space and $\theta^{0}\in \Theta$ the true parameter vector. The marginal distribution of $W_{i}$ does not depend on $\theta$.

Let $\mathcal{Z}$ denote the set of the $n_{Z} + 1$ admissible realizations of $Z_{i}$, comprising the vector of ones and the vectors with a single zero preceded by ones and followed by elements equal to $-1$. For example, for $n_{Z} = 3$ we have:
\begin{align}
    \mathcal{Z} = \left\{
    (0, -1, -1),
    (1,  0, -1),
    (1,  1,  0),
    (1,  1,  1)
    \right\}.
\end{align}

To derive the likelihood function, denote by $n_{Z,i}$ the number of observed selection variables and by $n_{z}$ its realization corresponding to $z\in \mathcal{Z}$:
\begin{align}
    n_{Z,i} &= \sum\limits_{j = 1}^{n_{Z}}\mathbb{I}\left(Z_{ji}\ne -1\right), \qquad
    n_{z} = \sum\limits_{j=1}^{n_{Z}}\mathbb{I}\left(z_{j}\ne -1\right).
\end{align}

Define the transformed values of the observed selection variables:
\begin{align}
    \breve{Z}_{ji} = 2Z_{ji} - 1\in\{-1, 1\}, \qquad j\leq n_{Z, i},\qquad
    \breve{Z}_{i} = (\breve{Z}_{1i}, \ldots, \breve{Z}_{n_{Z,i}i}).
\end{align}

For each $k\in \{1, \ldots, n_{Z}\}$, denote by $\Sigma_{k}$ the covariance matrix of the first $k$ elements of $U_{i}$ and, for any deterministic vector $a\in\{-1, 1\}^k$, define the following matrices:
\begin{align}\label{eq:signcov}
    A^{(a)} = \operatorname{diag}\left(a_{1},\ldots, a_{k}\right), \qquad
    \breve{\Sigma}^{(a)}=A^{(a)}\Sigma_{k} A^{(a)}.
\end{align}
Notice that $\breve{\Sigma}^{(a)}$ is the positive definite covariance matrix of $(a_{1} U_{1i}, \ldots, a_{k} U_{ki})^{T}$.

According to (\ref{eq:observed}), for every $z\in \mathcal{Z}$ the event $Z_{i} = z$ is equivalent to $Z_{1i}^{*} = z_{1}, \ldots, Z_{n_{z} i}^{*} = z_{n_{z}}$. Hence, taking into account (\ref{eq:latent}) and (\ref{eq:errors}), the likelihood contribution associated with an individual observation is as follows:
\begin{align}\label{eq:likelihood}
    &\text{L}\left(\theta; z, w\right) = \mathbb{P}_{\theta}\left(Z_{i} = z\mid W_{i} = w\right) = \nonumber \\
    =&\mathbb{P}_{\theta}\left(Z_{1i}^{*}=z_{1}, \ldots, Z_{n_{z} i}^{*}=z_{n_{z}}\mid W_{i} = w\right) = \nonumber \\
    =&\mathbb{P}_{\theta}\left(-\breve{z}_{1} U_{1i}\leq \breve{z}_{1}w\gamma_{1}, \ldots, 
    -\breve{z}_{n_{z}}U_{n_{z} i}\leq \breve{z}_{n_{z}}w\gamma_{n_{z}}\mid W_{i} = w\right) = \nonumber \\
    =&\Phi_{n_{z}}\left(\breve{z}_{1} w\gamma_{1}, \ldots, \breve{z}_{n_{z}} w\gamma_{n_{z}}; \breve{\Sigma}^{(\breve{z})}\right),
\end{align}
where $\breve{z} = (\breve{z}_1, \ldots, \breve{z}_{n_{z}})$ is the realization of $\breve Z_{i}$ corresponding to $z$, and $\Phi_{k}(\cdot; \Sigma)$ denotes the cumulative distribution function of the $k$-variate normal distribution with zero mean vector and covariance matrix $\Sigma$. Notice that the likelihood contributions admit strictly positive extensions to $\mathcal{D}\times \mathbb{R}^{n_{W}}$ given by the same expressions.

Finally, for each $k\in\{1, \ldots, n_{Z}\}$, define the probability of satisfying the first $k$ selection criteria:
\begin{align}\label{eq:prefix}
    p_{k}\left(\theta; w\right)
    &=\mathbb{P}_\theta\left(Z_{1i} = \cdots = Z_{ki} = 1\mid W_{i} = w\right) = \nonumber\\
    &=\mathbb{P}_\theta\left(Z_{1i}^{*} = \cdots=Z_{ki}^{*} = 1\mid W_{i} = w\right) = \nonumber\\
    &=\Phi_{k}\left(w\gamma_{1}, \ldots, w\gamma_{k}; \Sigma_{k}\right) 
    = \sum\limits_{z\in\mathcal{Z}_{k}}\text{L}\left(\theta; z, w\right),
\end{align}
where $\mathcal{Z}_k=\{z\in\mathcal{Z}:z_{1} = \cdots = z_{k} = 1\}$.

\section{Identification}\label{sec:id}

\subsection{Identification conditions}
\label{sec:id_conditions}

Partition the vector of regressors $W_i$ and the corresponding vectors of regression coefficients $\gamma_j$ as follows:
\begin{align}
    W_{i} = (W_{i}^{(c)}, W_{i}^{(d)}), \qquad 
    \gamma_{j} = \begin{bmatrix}\gamma_{j}^{(c)}\\ \gamma_{j}^{(d)}\end{bmatrix},
\end{align}
where $W_{i}^{(c)}$ is an $n_{W}^{(c)}$-dimensional vector of continuous regressors (with continuous marginal cumulative distribution functions), whereas $W_{i}^{(d)}$ contains the remaining regressors, potentially including discrete regressors, continuous regressors, their nonlinear transformations and a constant.

We impose the following conditions on the true coefficient vectors $\gamma_{j}^{(c), 0}$ and the support of $W_{i}$.

\begin{assumption}\label{ass:id}
\leavevmode
\begin{enumerate}
    \item\label{ass:support} There exists a value $w^{(d)}$ such that the following set contains a nonempty open subset of $\mathbb{R}^{n_{W}^{(c)}}$:
    \begin{align}
        \left\{w^{(c)}\in \mathbb{R}^{n_{W}^{(c)}}:
        \left(w^{(c)}, w^{(d)}\right)\in \operatorname{supp}\left(W_{i}\right)\right\}.
    \end{align}

    \item\label{ass:geometry} For each $k\in\{2, \ldots, n_{Z}\}$ the following conditions hold\footnote{Intuitively, Condition~\ref{ass:single} facilitates identification of the regression coefficients by allowing all preceding indices to increase while keeping the $k$-th index unchanged. Condition~\ref{ass:pair} facilitates identification of the error correlations by allowing all preceding indices except the $j$-th one to increase while keeping the $j$-th and $k$-th indices unchanged.}:
    \begin{enumerate}
        \item\label{ass:single} There exists a row vector $v\in \mathbb{R}^{1\times n_{W}^{(c)}}$ such that:
        \begin{equation}\label{eq:single}
            v\gamma_{k}^{(c), 0} = 0,\qquad
            v\gamma_{l}^{(c), 0} > 0 \qquad  \text{for all } l < k.
        \end{equation}

        \item\label{ass:pair} For every $j < k$, there exists a row vector $v\in \mathbb{R}^{1\times n_{W}^{(c)}}$ such that:
        \begin{align}\label{eq:pair}
            v\gamma_{j}^{(c),0}& = v\gamma_{k}^{(c), 0}=0, \nonumber\\
            v\gamma_{l}^{(c),0}& > 0\quad(l < k, l\ne j).
        \end{align}
    \end{enumerate}

    \item\label{ass:span} The linear span of the support of the regressors is the whole space:
    \begin{equation}\label{eq:span}
        \operatorname{span}\left(\operatorname{supp}\left(W_i\right)\right)
        =\mathbb{R}^{n_W}.
    \end{equation}
\end{enumerate}
\end{assumption}

Condition~\ref{ass:support} requires sufficient joint variation of a subset of continuous regressors for at least one fixed vector of values of the remaining regressors. Notably, it allows for bounded regressor support and does not preclude the inclusion of polynomial terms or other nonlinear transformations of regressors in $W_{i}^{(d)}$, provided that sufficient variation in $W_{i}^{(c)}$ is preserved. Since the support is understood as the joint topological support of $W_{i}$, the fixed value of $W_{i}^{(d)}$ need not have positive probability. Following the idea of \citet[Corollary~2]{IariaWang2025}, we exploit real analyticity to extend equalities between sequential probabilities beyond the regressor support.

Condition~\ref{ass:geometry} requires sufficient heterogeneity in the effects of continuous regressors across binary equations. In particular, Condition~\ref{ass:single} requires a direction $v\in \mathbb{R}^{1\times n_{W}^{(c)}}$ along which the marginal probabilities of satisfying all preceding criteria approach one while that of the current criterion remains unchanged. Similarly, Condition~\ref{ass:pair} requires a direction along which the marginal probabilities associated with the current criterion and one of the preceding criteria remain unchanged while those associated with all other preceding criteria approach one. Importantly, the direction $v$ is sought over the entire space $\mathbb{R}^{1\times n_{W}^{(c)}}$, without requiring that variation along this direction be feasible within the support of the continuous regressors, $\operatorname{supp}(W_{i}^{(c)})$.

For example, consider the three sequential schooling decisions studied by \citet{Pal2004}: enrolment in primary school ($Z_{1i} = 1$), progression to secondary school ($Z_{2i} = 1$) and progression to post-secondary education ($Z_{3i} = 1$). If $\gamma_{1}^{(c), 0}$ is proportional to $\gamma_{2}^{(c), 0}$, then $v\gamma_{2}^{(c), 0} = 0$ implies $v\gamma_{1}^{(c), 0} = 0$, violating Condition~\ref{ass:single} for $k = 2$. Similarly, if $\gamma_1^{(c), 0}$ is a linear combination of $\gamma_2^{(c), 0}$ and $\gamma_3^{(c), 0}$, then Condition~\ref{ass:pair} fails for $j = 2$ and $k = 3$. However, the effects of household resources and local labour market characteristics may differ substantially across stages of educational attainment. Indeed, the coefficient estimates on predicted household expenditure and local adult participation rates in market employment and home production reported by \citet[Table~2]{Pal2004} yield three linearly independent coefficient vectors, thereby satisfying both geometric conditions at the estimated parameter vector when these regressors are treated as continuous\footnote{Linear independence of the coefficient vectors $\gamma_{1}^{(c), 0},\ldots,\gamma_{n_{Z}}^{(c), 0}$ is sufficient but not necessary for Condition~\ref{ass:geometry}, since it allows the products $v\gamma_{j}^{(c), 0}$, $j\in \{1, \ldots, n_{Z}\}$, to be specified arbitrarily through an appropriate choice of $v$.}.

Condition~\ref{ass:span} rules out perfect multicollinearity, which may arise, for example, when both a constant and a complete set of regional dummy variables are included. Unlike Condition~\ref{ass:geometry}, it can typically be satisfied by an appropriate choice of regressors without imposing restrictions on their coefficients. When second moments exist, it is equivalent to nonsingularity of $\mathbb{E}\left(W_{i}^{T} W_{i}\right)$.

\begin{example}\label{ex:four}
Consider $n_{W}^{(c)} = 4$ continuous regressors with the following coefficients:
\begin{align}
    \gamma_{j}^{(c), 0}=\left(1, t_{j}, t_{j}^{2}, t_{j}^{3}\right)^{T}, \qquad 
    t_{1} < \cdots < t_{n_{Z}}.
\end{align}
For any fixed finite $n_{Z}$, Conditions~\ref{ass:single} and \ref{ass:pair} hold for these coefficient vectors and remain satisfied under sufficiently small perturbations thereof. The proof is provided in the supplementary material.
\end{example}

As further established in the supplementary material, if $n_{Z}\geq 5$, Condition~\ref{ass:geometry} implies linear independence of the first four coefficient vectors on continuous regressors. Thus, four is the smallest number of continuous regressors for which Condition~\ref{ass:geometry} can hold for an arbitrary number of binary equations.

\subsection{Global identification}\label{sec:id_prefix}

The use of limiting-probability arguments is closely related to the literature on identification at infinity in sample selection models \citep{Chamberlain1986,Heckman1990}. In the context of sequential binary choice models, \citet[Section~2.2]{HeckmanNavarro2007} and \citet[Section~24.5.1.2]{AbbringHeckman2008} exploit variation in the indices across equations to eliminate the effects of preceding selection criteria through limiting arguments. Building on these arguments and those employed by \citet[Section~7]{Freedman2010}, we develop an identification strategy that accommodates an arbitrary number of binary equations without requiring equation-specific exclusion restrictions or independent variation of all the linear indices. The key feature distinguishing our identification strategy from the existing approaches is the use of the proposed geometric conditions to isolate individual linear indices and pairwise error correlations through appropriately chosen directions of joint regressor variation. Furthermore, real analyticity allows us to employ these directions even when variation along them is not feasible within the support of the regressors. The following lemma establishes that the sequential probabilities $p_{k}\left(\theta; w\right)$ defined by (\ref{eq:prefix}) uniquely determine the true parameter vector.

\begin{lemma}\label{lemma:prefix_injective}
Suppose that Assumption~\ref{ass:id} holds. If $\tilde{\theta}\in\Theta$ satisfies:
\begin{align}\label{eq:prefixequal}
    p_{k}\left(\theta^{0}; w\right)=p_{k}\left(\tilde{\theta}; w\right)
\end{align}
for every $w\in\operatorname{supp}\left(W_{i}\right)$ and $k\in\{1, \ldots, n_{Z}\}$, then $\tilde{\theta} = \theta^{0}$.
\end{lemma}

The following theorem establishes global identification of $\theta^{0}$ over the entire parameter space $\Theta$, even though Condition~\ref{ass:geometry} is imposed only at $\theta^{0}$.

\begin{theorem}\label{theorem:id}
If Assumption~\ref{ass:id} holds, the true parameter vector is the unique maximizer of the expected log-likelihood:
\begin{align}\label{eq:id}
    \left\{\theta^{0}\right\}
    =\operatorname*{argmax}_{\theta\in \Theta}
    \mathbb{E}\left(\ln\text{L}\left(\theta; Z_{i}, W_{i}\right)\right).
\end{align}
The expectation is finite at $\theta^{0}$ and may equal $-\infty$ at other points of $\Theta$. Equivalently, equality of the conditional distributions of $Z_{i}$ given $W_{i}$ at $\theta$ and $\theta^{0}$ almost surely implies $\theta = \theta^{0}$.
\end{theorem}

\subsection{Directional derivatives of sequential probabilities}\label{sec:id_rank}

Global identification alone does not guarantee positive definiteness of the Fisher information matrix. To establish this property under the proposed identification conditions and appropriate moment restrictions, we extend our identification arguments to the directional derivatives of the sequential probabilities. All derivatives with respect to $\theta$ are taken on the open set $\mathcal{D}$ containing the parameter space $\Theta$.

\begin{lemma}\label{lemma:prefix_rank}
Suppose that Assumption~\ref{ass:id} holds. If a column vector $h$ of the same dimension as $\theta$ satisfies:
\begin{align}\label{eq:prefix_rank_condition}
    D_{h} p_{k}\left(\theta^{0}; w\right)
    =\left.\frac{d}{dt}p_{k}\left(\theta^{0} + th; w\right)\right|_{t=0}
    =0
\end{align}
for every $w\in \operatorname{supp}\left(W_{i}\right)$ and $k\in\{1, \ldots, n_{Z}\}$, then $h = 0$.
\end{lemma}

Lemma~\ref{lemma:prefix_rank} establishes that all sequential probabilities remain unchanged to the first order throughout the support of the regressors if and only if there is no parameter perturbation ($h = 0$). This property ensures positive definiteness of the Fisher information matrix whenever it is finite.

\section{Maximum likelihood estimation}\label{sec:est}

For a sample of $n$ observations, define the normalized sample log-likelihood and, whenever a maximizer exists, the maximum likelihood estimator as follows:
\begin{align}
    Q_{n}\left(\theta\right)
     &= \frac{1}{n}\sum\limits_{i = 1}^{n}
    \ln\text{L}\left(\theta; Z_{i}, W_{i}\right),\\
    \hat{\theta}^{\text{ML}}_{n}
    &\in \operatorname*{argmax}_{\theta\in \Theta}
    Q_{n}\left(\theta\right).
    \label{eq:mle}
\end{align}

\subsection{Strong consistency}\label{sec:est_cons}

To establish strong consistency, we impose the following standard assumption.

\begin{assumption}\label{ass:cons}
The observations $(Z_{i}, W_{i})$ are independent and identically distributed, and the parameter space $\Theta$ is compact.
\end{assumption}

As discussed in Section~\ref{sec:proof_estimation}, exploiting the finiteness of the set of observable outcomes $\mathcal{Z}$ allows us to establish the following result without imposing any moment conditions on the regressors.

\begin{theorem}\label{theorem:cons}
If Assumptions~\ref{ass:id} and \ref{ass:cons} hold, then a measurable maximum likelihood estimator exists for every $n\geq 1$, and every sequence of such estimators is strongly consistent:
\[
    \hat{\theta}^{\text{ML}}_{n}\xrightarrow{\mathrm{a.s.}}\theta^{0}.
\]
\end{theorem}

\subsection{Properties of the Fisher information matrix and asymptotic normality}\label{sec:est_normal}

For every $\theta\in\mathcal{D}$, define the score vector and Hessian of the $i$-th log-likelihood contribution as follows:
\begin{align}
    s_{i}\left(\theta\right)
    &= \nabla_\theta\ln\text{L}\left(\theta; Z_{i}, W_{i}\right),\\
    H_{i}\left(\theta\right)
    &= \nabla_{\theta}^{2}\ln\text{L}\left(\theta; Z_{i}, W_{i}\right).
\end{align}

Define the conditional Fisher information matrix:
\begin{align}
    J\left(\theta; w\right)
    &=\sum\limits_{z\in\mathcal{Z}}
    \frac{
    \nabla_\theta\text{L}\left(\theta; z, w\right)
    \left[\nabla_{\theta}\text{L}\left(\theta; z, w\right)\right]^{T}
    }{\text{L}\left(\theta; z, w\right)},
\end{align}

Moreover, whenever $\mathbb{E}\left(\left\|s_{i}\left(\theta^{0}\right)\right\|_{2}^{2}\right) < \infty$, define the Fisher information matrix:
\begin{align}
    I\left(\theta^0\right)
    = \mathbb{E}\left(
    s_{i}\left(\theta^{0}\right) s_{i}\left(\theta^{0}\right)^{T}
    \right).
\end{align}

To establish asymptotic normality, we impose the following additional assumption.

\begin{assumption}\label{ass:normal}
The true parameter vector $\theta^{0}$ is an interior point of $\Theta$, and $\mathbb{E}\left(\left\|W_{i}\right\|_{2}^{2}\right) < \infty$.
\end{assumption}

Notice that neither Assumption~\ref{ass:cons} nor the requirement that $\theta^{0}$ be an interior point of $\Theta$ is needed to establish finiteness and positive definiteness of the Fisher information matrix.

\begin{theorem}\label{theorem:normal}
The following statements hold:
\begin{enumerate}
    \item\label{item:information_pd} If Assumption~\ref{ass:id} holds and $\mathbb{E}\left(\left\|W_{i}\right\|_{2}^{2}\right) < \infty$, then the Fisher information matrix $I\left(\theta^{0}\right)$ is finite and positive definite.

    \item\label{item:asymptotic_normality} If Assumptions~\ref{ass:id}, \ref{ass:cons} and \ref{ass:normal} hold, then every sequence of measurable maximum likelihood estimators is asymptotically normal:
    \begin{align}\label{eq:normal}
    \sqrt{n}\left(\hat{\theta}^{\text{ML}}_{n} - \theta^{0}\right)
    \xrightarrow{d}\text{N}\left(\left(0, \ldots, 0\right)^{T},
    I\left(\theta^{0}\right)^{-1}\right).
\end{align}
    Moreover, the estimator of the Fisher information matrix is strongly consistent:
    \begin{align}\label{eq:information_consistency}
        -\frac{1}{n}\sum\limits_{i = 1}^{n}
        H_{i}\left(\hat{\theta}^{\text{ML}}_{n}\right)
        \xrightarrow{\mathrm{a.s.}}I\left(\theta^{0}\right).
    \end{align}
\end{enumerate}
\end{theorem}

In contrast to the common practice of imposing positive definiteness of the Fisher information matrix as a separate regularity condition \citep[e.g., Theorem~13.2]{Wooldridge2002}, we establish this property under the proposed identification conditions and finite second moments of the regressors by exploiting Lemma~\ref{lemma:prefix_rank}.

\section{Generalized sequential multivariate probit model}\label{sec:extensions}

\subsection{Identification and strong consistency}\label{sec:extensions_theory}

Consider a more general observation mechanism in which $R_{i}$ is generated from $Z_{i}^*$ by a deterministic function $M$ that does not depend on the parameter vector:
\begin{align}
    R_{i} = M\left(Z_{i}^{*}\right), \qquad
    M:\{0, 1\}^{n_{Z}}\to \mathcal{R},
\end{align}
where $\mathcal{R}$ is the image of $M$ and, therefore, the set of possible realizations of $R_{i}$.

First, suppose that there exists a deterministic function $T:\mathcal{R}\to \mathcal{Z}$ such that:
\begin{align}\label{eq:observation_refinement}
    Z_{i} = T\left(R_{i}\right),
\end{align}
where $Z_{i}$ is defined by (\ref{eq:observed}). Although both $Z_{i}$ and $R_{i}$ can be obtained from $Z_{i}^{*}$, condition (\ref{eq:observation_refinement}) ensures that $Z_{i}$ can also be reconstructed from $R_{i}$, but not necessarily vice versa. Hence, the observation mechanism associated with $R_{i}$ is at least as informative as the sequential observation mechanism in the sense of \citet[Theorem~3]{Blackwell1953}. From a practical perspective, for a given observation mechanism associated with $R_{i}$, it suffices to find any ordering of the underlying binary equations such that the corresponding sequentially observed vector $Z_{i}$ can be reconstructed from $R_{i}$ and the identification conditions hold.

For example, consider the trivariate probit model of low-pay transitions studied by \citet[Section~3.5]{CappellariJenkins2006}. The three potential binary outcomes indicate whether an individual is low paid in the base year ($Z_{1i}^{*} = 1$), is retained in the sample in a subsequent year ($Z_{2i}^{*} = 1$) and is low paid in that year ($Z_{3i}^{*} = 1$). The first two outcomes are always observed, whereas the third outcome is observed only for individuals retained in the sample. Hence, the observed vector $R_{i} = M\left(Z_{i}^{*}\right)$ is determined by the following observation mechanism:
\begin{align}
    M\left(z^*\right)=
    \begin{cases}
        (z_{1}^{*}, 0,        -1), & \text{if } z_{2}^{*} = 0, \\
        (z_{1}^{*}, 1, z_{3}^{*}), & \text{if } z_{2}^{*} = 1.
    \end{cases}
\end{align}

Although the actual observation mechanism is not sequential, a sequential observation mechanism can be constructed using the above ordering of the binary equations. Under this ordering, $Z_i$ is constructed as if sample retention and subsequent low-pay status were observable only for individuals who were low paid in the base year. Hence, $Z_i$ is less informative than $R_i$, since it does not contain information on subsequent outcomes among individuals who were not low paid in the base year. Specifically, the corresponding sequentially observed vector $Z_i$ can be reconstructed from $R_i$ as follows:
\begin{align}
    T\left(r\right)=
    \begin{cases}
        (0, -1, -1), & \text{if } r_{1} = 0,\\
        r, & \text{otherwise}.
    \end{cases}
\end{align}

The following corollary extends the identification and strong consistency results to such observation mechanisms, allowing identification to be established through the less informative sequential observation mechanism while retaining all available information for estimation.

\begin{corollary}\label{cor:refine}
Suppose that there exists an ordering of the binary equations such that the corresponding sequentially observed vector $Z_i$ satisfies condition (\ref{eq:observation_refinement}) and Assumption~\ref{ass:id} holds for this ordering. Then the following holds:
\begin{enumerate}
    \item The true parameter vector $\theta^0$ is globally identified from the distribution of $\left(R_i,W_i\right)$.

    \item Under Assumption~\ref{ass:cons}, with $R_i$ substituting for $Z_i$, a measurable maximum likelihood estimator based on $\left(R_i,W_i\right)$ exists for every $n\geq 1$, and every sequence of such estimators is strongly consistent.
\end{enumerate}
\end{corollary}

\subsection{Endogenous switching and reconstruction of sequential subsystems}
\label{sec:extensions_subsystems}

Unfortunately, condition (\ref{eq:observation_refinement}) may be violated under some observation mechanisms commonly encountered in empirical research. An important example is endogenous switching in binary equations. Specifically, consider the model of the effects of husbands' migration on wives' labour force participation studied by \citet[Section~5]{LokshinSajaia2011}. The three potential binary outcomes indicate whether a woman's husband migrates ($Z_{1i}^*=1$), whether she would work outside the home if her husband did not migrate ($Z_{2i}^*=1$) and whether she would work outside the home if her husband migrated ($Z_{3i}^*=1$). Since the woman's employment status is observed only under the realized migration regime, the corresponding observation mechanism is as follows:
\begin{align}
    M\left(z^*\right)=
    \begin{cases}
        (0, z_{2}^{*},        -1), & \text{if }z_{1}^{*} = 0\\
        (1,        -1, z_{3}^{*}), & \text{if }z_{1}^{*} = 1
    \end{cases}.
\end{align}

Consider a woman who works outside the home and whose husband has migrated, so that $R_i=(1,-1,1)$. Since it is not observed whether she would work outside the home had her husband not migrated, this realization of $R_i$ is compatible with two distinct realizations of the sequentially observed vector $Z_i$ defined by (\ref{eq:observed}), namely $(1,0,-1)$ and $(1,1,1)$. Hence, $Z_i$ cannot be uniquely reconstructed from $R_i$. Moreover, reordering the binary equations does not resolve this problem, since the realizations $Z_i^*=(1,0,1)$ and $Z_i^*=(1,1,1)$ generate distinct sequentially observed vectors regardless of the ordering. Nevertheless, two sequential subsystems can be constructed by considering women's labour force participation separately under the two migration regimes. The first subsystem comprises the potential binary outcomes $(1-Z_{1i}^*,Z_{2i}^*)$, whereas the second comprises $(Z_{1i}^*,Z_{3i}^*)$. Although the sequentially observed vector associated with the entire system cannot be reconstructed from $R_i$, those associated with both subsystems can be uniquely reconstructed.

Motivated by this example, we replace condition (\ref{eq:observation_refinement}) with a more general condition allowing identification through the reconstruction of sequential subsystems rather than the entire system.

Specifically, suppose that there are $K$ subsystems indexed by $l\in\{1,\ldots,K\}$. Let $\mathcal{J}_l=(j_{l1},\ldots,j_{ln_l})$ be an ordered collection of distinct indices of the original binary equations included in subsystem $l$. The corresponding potential binary outcomes are defined as follows:
\begin{align}\label{eq:subsystem_latent}
    Z_{ti}^{*(l)}
    =\frac{1+d_{lt}\left(2Z_{j_{lt}i}^*-1\right)}{2},
    \qquad t\in\{1,\ldots,n_l\},
\end{align}
where $d_{lt}\in\{-1,1\}$ indicates whether the corresponding binary outcome is retained ($d_{lt}=1$) or complemented ($d_{lt}=-1$).

Denote by $Z_i^{(l)}$ the sequentially observed vector associated with $Z_i^{*(l)}$ according to (\ref{eq:observed}) and by $\mathcal{Z}^{(l)}$ the set of its possible realizations. As before, let $R_i=M\left(Z_i^*\right)$ denote the actually observed vector and $\mathcal{R}$ the set of its possible realizations. Suppose that for each subsystem there exists a deterministic function $T_l:\mathcal{R}\to\mathcal{Z}^{(l)}$ such that:
\begin{align}\label{eq:subsystem_refinement}
    Z_i^{(l)}=T_l\left(R_i\right).
\end{align}

To illustrate, consider an extension of the preceding example involving the effects of husbands' migration on wives' labour force participation. Suppose that a fourth potential binary outcome indicates whether a woman would have a written employment contract if her husband migrated and she worked outside the home ($Z_{4i}^{*} = 1$). Information on employment contracts is collected only for women who work outside the home and whose husbands have migrated.
\begin{align}
    M\left(z^*\right)=
    \begin{cases}
        (0, z_2^*,-1,      -1), & \text{if } z_{1}^{*} = 0              \\
        (1, -1,    0,      -1), & \text{if } z_{1}^{*} = 1, z_3^{*} = 0 \\
        (1, -1,    1, z_{4}^*), & \text{if } z_{1}^{*} = z_{3}^{*} = 1
    \end{cases}.
\end{align}

In this case, we can construct $K = 2$ sequential subsystems with $n_{1} = 2$ and $n_{2} = 3$. The first subsystem describes husbands' non-migration and wives' labour force participation under this regime. Since labour force participation in this case is observed conditional on non-migration ($Z_{1i}^{*} = 0$), the first potential binary outcome is complemented. The second subsystem describes husbands' migration, wives' labour force participation under this regime and the presence of a written employment contract among women working outside the home. In the second subsystem, each subsequent outcome is observed whenever all preceding outcomes equal one, so no complementation is required. Therefore, we have:
\begin{align}
    \mathcal{J}_{1} &= (1, 2),    & (d_{11}, d_{12})         & = (-1, 1), \\
    \mathcal{J}_{2} &= (1, 3, 4), & (d_{21}, d_{22}, d_{23}) & = ( 1, 1, 1).
\end{align}

Consequently, the corresponding vectors of potential binary outcomes are as follows:
\begin{align}
    Z_{i}^{*(1)} = (1 - Z_{1i}^{*}, Z_{2i}^{*}),\qquad Z_{i}^{*(2)} = (Z_{1i}^{*}, Z_{3i}^{*}, Z_{4i}^{*}).
\end{align}

Hence, the sequentially observed vectors associated with both subsystems can be reconstructed from $R_{i}$ using the following functions:
\begin{align}
    T_{1}\left(r\right) = (1 - r_{1}, r_{2}),\qquad T_{2}\left(r\right) = (r_{1}, r_{3}, r_{4}).
\end{align}

Thus, condition (\ref{eq:subsystem_refinement}) holds for both subsystems, although no sequentially observed vector associated with the entire system can be reconstructed from $R_i$. In this example, $Z_i^{(1)}$ and $Z_i^{(2)}$ are jointly as informative as $R_i$, since the latter can be uniquely reconstructed from them. However, such informational equivalence is not required. For instance, if the fourth binary outcome instead indicated receipt of remittances from the husband and were observable whenever he migrated, the same sequential subsystems could be constructed by disregarding information on remittances received by women who do not work outside the home. The key idea is that the subsystems need not retain all available information, but must collectively allow identification of all parameters entering the original likelihood function.

\subsection{Identification and strong consistency through sequential subsystems}
\label{sec:extensions_identification}

According to (\ref{eq:latent}), (\ref{eq:errors}) and (\ref{eq:subsystem_latent}), the regression and correlation coefficients of subsystem $l$ are as follows:
\begin{align}\label{eq:subsystem_parameters}
    \gamma_{t}^{(l)} &= d_{lt}\gamma_{j_{lt}},
    &t\in \{1, \ldots, n_{l}\}, \nonumber \\
    \rho_{ts}^{(l)}&=d_{lt}d_{ls}\rho_{j_{lt}j_{ls}},
    &1 \leq t < s\leq n_{l},
\end{align}
where $\rho_{jt} = \rho_{tj}$ whenever $j > t$.

Suppose that every binary equation is included in at least one subsystem. Consider the set of pairs of indices of binary equations jointly included in at least one subsystem:
\begin{align}\label{eq:subsystem_pairs}
    \mathcal{E} = \bigcup_{l = 1}^{K} \left\{(j,t): j, t\in\mathcal{J}_{l}, j < t\right\}.
\end{align}

Moreover, define the reduced parameter vector comprising all regression coefficients and the correlation coefficients associated with $\mathcal{E}$:
\begin{align}\label{eq:reduced_parameter}
    \theta_{R}
    = \left(\gamma_{1}^{T}, \ldots, \gamma_{n_Z}^{T},
    \left(\rho_{jt}\right)_{(j,t)\in\mathcal{E}}\right)^{T} 
    = P\theta,
\end{align}
where $P\in\mathbb{R}^{n_{\theta_R}\times n_\theta}$ is a matrix selecting the corresponding elements of $\theta$, and $n_{\theta_R}=n_Zn_W+|\mathcal{E}|$ is the dimension of $\theta_R$. Thus, $P$ collects all regression and correlation coefficients whose identification can be established through identification of the individual subsystems. The resulting parameter vector $\theta_R$ has true value $\theta_R^0=P\theta^0$ and parameter space $\Theta_R=P\Theta=\left\{P\theta:\theta\in\Theta\right\}$.

Suppose that the conditional distribution of $R_{i}$ given $W_{i} = w$ depends on $\theta$ only through $\theta_{R}$. That is, for any $\theta, \tilde{\theta}\in \mathcal{D}$, we have:
\begin{align}\label{eq:reduced_likelihood}
    P\theta = P\tilde{\theta}
    \implies
    \mathbb{P}_{\theta}\left(R_{i} = r\mid W_{i} = w\right)
    =\mathbb{P}_{\tilde{\theta}}\left(R_{i} = r\mid W_{i} = w\right), \forall r\in\mathcal{R}, w\in\mathbb{R}^{n_{W}}.
\end{align}
This condition allows us to exclude correlation coefficients on which the likelihood function does not depend and which, therefore, need not be identified or estimated.

According to (\ref{eq:subsystem_parameters}), the parameter vector of subsystem $l$ and its true value can be represented as follows:
\begin{align}\label{eq:subsystem_projection}
    \theta^{(l)}=P_l\theta_R,\qquad
    \theta^{(l),0}=P_l\theta_R^0,
\end{align}
where $P_l\in\mathbb{R}^{n_{\theta^{(l)}}\times n_{\theta_R}}$ is constructed from $P^T$ by selecting and reordering the rows corresponding to the parameters of subsystem $l$ and changing their signs according to (\ref{eq:subsystem_parameters}), with
$n_{\theta^{(l)}}=n_ln_W+n_l(n_l-1)/2$.

Denote by $q_{R,r}\left(\theta_R;w\right)$ the conditional probability of observing $R_i=r$ given $W_i=w$, expressed as a function of $\theta_R$ according to (\ref{eq:reduced_likelihood}). Define the maximum likelihood estimator, whenever it exists, by:
\begin{align}\label{eq:mle_subsystems}
    \hat{\theta}^{\text{ML}}_{R,n}
    \in\underset{\theta_R\in\Theta_R}{\arg\max}
    \frac{1}{n}\sum\limits_{i=1}^{n}
    \ln q_{R,R_i}\left(\theta_R;W_i\right).
\end{align}

Returning to the extended example involving husbands' migration and wives' labour force participation, recall that $\mathcal{J}_1=(1,2)$ and $\mathcal{J}_2=(1,3,4)$. Therefore, we have:
\begin{align}
    \mathcal{E}
    &=\left\{(1,2),(1,3),(1,4),(3,4)\right\},\\
    \theta_R
    &=\left(\gamma_1^T,\gamma_2^T,\gamma_3^T,\gamma_4^T,
    \rho_{12},\rho_{13},\rho_{14},\rho_{34}\right)^T.
\end{align}

In this case, $n_{\theta_R}=4n_W+4$, and the matrix $P$ excluding the correlation coefficients $\rho_{23}$ and $\rho_{24}$ from $\theta$ is as follows (the underbraces indicate the role of each column block):
\begin{align}
    P=
    \begin{pmatrix}
        \vphantom{\begin{matrix}
            I_{4n_W+3}\\
            0_{1\times(4n_W+3)}
        \end{matrix}}
        \smash[b]{
            \underbrace{
                \begin{matrix}
                    I_{4n_W+3}\\
                    0_{1\times(4n_W+3)}
                \end{matrix}
            }_{\substack{\text{Retains all }\gamma_j\\
                         \text{and }\rho_{12},\rho_{13},\rho_{14}}}
        }
        &
        \smash[b]{
            \underbrace{
                \begin{matrix}
                    0_{(4n_W+3)\times 2}\\
                    0_{1\times 2}
                \end{matrix}
            }_{\substack{\text{Excludes}\\
                         \rho_{23},\rho_{24}}}
        }
        &
        \smash[b]{
            \underbrace{
                \begin{matrix}
                    0_{(4n_W+3)\times 1}\\
                    1
                \end{matrix}
            }_{\substack{\text{Retains}\\
                         \rho_{34}}}
        }
    \end{pmatrix}
    \vphantom{
        \underbrace{
            \begin{matrix} I_{4n_W+3}\\0\end{matrix}
        }_{\substack{\text{Retains}\\\rho_{34}}}
    }.
\end{align}

The parameter vectors associated with the two subsystems are as follows:
\begin{align}
    \theta^{(1)}
    &=\left(-\gamma_1^T,\gamma_2^T,-\rho_{12}\right)^T,\\
    \theta^{(2)}
    &=\left(\gamma_1^T,\gamma_3^T,\gamma_4^T,
    \rho_{13},\rho_{14},\rho_{34}\right)^T.
\end{align}

To see why condition (\ref{eq:reduced_likelihood}) holds, notice that the probabilities of observing particular outcomes for women whose husbands did not migrate and those whose husbands migrated depend only on $\theta^{(1)}$ and $\theta^{(2)}$, respectively. For example:
\begin{align}
    q_{R,(0,1,-1,-1)}\left(\theta_R;w\right)
    &=\mathbb{P}_{\theta}\left(
    Z_{1i}^*=0,Z_{2i}^*=1\mid W_i=w
    \right),\\
    q_{R,(1,-1,1,1)}\left(\theta_R;w\right)
    &=\mathbb{P}_{\theta}\left(
    Z_{1i}^*=1,Z_{3i}^*=1,Z_{4i}^*=1\mid W_i=w
    \right).
\end{align}

Neither of these probabilities nor any other likelihood contribution depends on $\rho_{23}$ or $\rho_{24}$. Hence, identification of the parameters of both subsystems suffices for identification of all parameters entering the original likelihood function.

The following corollary formalizes the identification and strong consistency results for the proposed extension to the sequential multivariate probit model.

\begin{corollary}\label{cor:subsystems}
Suppose that conditions (\ref{eq:subsystem_refinement}) and (\ref{eq:reduced_likelihood}) hold and every binary equation is included in at least one subsystem. Suppose, additionally, that Assumption~\ref{ass:id} holds for each subsystem, taking into account the ordering of its binary equations and the regression coefficients defined by (\ref{eq:subsystem_parameters}). Then the following holds:
\begin{enumerate}
    \item The true reduced parameter vector $\theta_R^0$ is globally identified from the distribution of $\left(R_i,W_i\right)$.

    \item Under Assumption~\ref{ass:cons}, with $R_i$ and $\Theta_R$ substituting for $Z_i$ and $\Theta$, respectively, a measurable maximum likelihood estimator defined by (\ref{eq:mle_subsystems}) exists for every $n\geq 1$, and every sequence of such estimators is strongly consistent.
\end{enumerate}
\end{corollary}

\section{Proof outlines and Gaussian derivative bounds}\label{sec:aux}

In this section, we outline the main arguments underlying the preceding results and present bounds on derivatives of the multivariate normal (MVN) log-CDF that are of independent mathematical interest.

\subsection{Identification and directional derivatives}
\label{sec:proof_identification}

Combining real analyticity of the MVN CDF\footnote{Real analyticity of the MVN CDF appears to follow from Corollary~9 of \cite{Koyama2016} and Theorem~1(b) of \cite{IariaWang2025}. A direct proof, based on upper bounds on higher-order derivatives, is provided in the supplementary material.} with Condition~\ref{ass:support}, we extend equality (\ref{eq:prefixequal}) from $w^{(c)}$ such that $\left(w^{(c)},w^{(d)}\right)\in\operatorname{supp}(W_{i})$ to all $w^{(c)}\in\mathbb{R}^{1\times n_{W}^{(c)}}$ for a fixed $w^{(d)}$ satisfying Condition~\ref{ass:support}. The coefficient vector $\gamma_1^0$ is identified directly from $p_1\left(\cdot\right)$ by strict monotonicity of the univariate normal CDF and Condition~\ref{ass:span}. To identify the coefficient vectors $\gamma_k^0$ for $k\geq 2$, we exploit the following inequalities:
\begin{align}\label{eq:marginal_bounds}
    p_{k}\left(\theta;w\right)
    \leq\Phi_{1}\left(w\gamma_{k}; 1\right)
    \leq p_{k}\left(\theta; w\right) + 1 - p_{k-1}\left(\theta; w\right).
\end{align}

By (\ref{eq:prefixequal}), the marginal probabilities $\Phi_{1}\left(\cdot\right)$ at $\theta^0$ and $\tilde{\theta}$ have the same lower and upper bounds in (\ref{eq:marginal_bounds}) throughout the extended section. Evaluating these bounds at $\theta = \theta^{0}$, we use Condition~\ref{ass:single} to choose a direction $v$ such that, along the path $w_s=\left(w^{(c)}+sv,w^{(d)}\right)$, we have:
\begin{align}
    \lim_{s\to\infty}p_{k-1}\left(\theta^{0}; w_{s}\right)=1,
    \qquad w_{s}\gamma_{k}^{0} = w\gamma_{k}^{0}.
\end{align}
Thus, the difference between the common bounds converges to zero, while the marginal probability at $\theta^{0}$ remains constant at $\Phi_1\left(w\gamma_{k}^{0}; 1\right)$. Hence, recalling that $v\gamma_{k}^{(c), 0}=0$ by Condition~\ref{ass:single}, we obtain:
\begin{align}
    \lim_{s\to\infty}
    \Phi_{1}\left(w\tilde{\gamma}_{k} + s v\tilde{\gamma}_{k}^{(c)}; 1\right) = \Phi_{1}\left(w\gamma_{k}^{0}; 1\right)\in(0,1).
\end{align}
Since the limit is strictly between zero and one and $\Phi_1$ is strictly increasing, we obtain $v\tilde{\gamma}_k^{(c)}=0$ and $w\tilde{\gamma}_{k} = w\gamma_{k}^{0}$.

Further, we employ Condition~\ref{ass:pair} to isolate bivariate probabilities. Specifically, along the corresponding path $w_{s}$, for every $j < k$, we obtain:
\begin{align*}
    \lim_{s\to\infty}p_k\left(\theta^0;w_s\right)
    &=\mathbb{P}_{\theta^0}\left(
        Z_{ji}^*=1,Z_{ki}^*=1\mid W_i=w
    \right).
\end{align*}

Since the linear indices coincide throughout the extended section, the analogous equality holds at $\tilde{\theta}$. The remaining steps rely on standard arguments. Specifically, strict monotonicity of the bivariate normal CDF with respect to the correlation coefficient implies $\tilde{\rho}_{jk}=\rho_{jk}^0$. Strict monotonicity of the sequential probabilities with respect to their arguments, combined with Condition~\ref{ass:span}, allows us to identify the regression coefficients. Finally, Theorem~\ref{theorem:id} then follows from Lemma~\ref{lemma:prefix_injective} and standard properties of the expected log-likelihood.

The proof of Lemma~\ref{lemma:prefix_rank} employs the same directions of regressor variation and real analyticity arguments as the identification proof, but additionally exploits the rates of convergence of the MVN CDF derivatives. Denote by $h_{j}$ and $h_{jt}$ the components of $h$ corresponding to $\gamma_j$ and $\rho_{jt}$, respectively. Under Condition~\ref{ass:single}, the argument derivatives associated with $w_{s}\gamma_{l}^{0}\to \infty$ ($l < k$) are $o(s^{-1})$, thereby offsetting the potentially linear growth of the index perturbations $w_{s}h_{l}$. All correlation derivatives converge to zero, while the argument derivative associated with $w_{s}\gamma_{k}^{0} = w\gamma_{k}^{0}$ converges to $\phi_{1}\left(w\gamma_{k}^{0}; 1\right) > 0$. Since $D_{h} p_{k}\left(\theta^{0}; w_{s}\right) = 0$, we obtain $w_{s}h_{k}\to 0$ and hence $wh_{k} = 0$ for every $w^{(c)}$ and the fixed $w^{(d)}$. Having eliminated the index perturbations along the extended section, we exploit Condition~\ref{ass:pair} to isolate each correlation perturbation $h_{jk}$, whose coefficient converges to a positive bivariate normal density while all other correlation derivatives vanish, implying $h_{jk} = 0$. Finally, positivity of the argument derivatives of the MVN CDF and Condition~\ref{ass:span} imply $h = 0$.

\subsection{Derivative bounds for the multivariate normal log-CDF}
\label{sec:gaussian_bounds}

Let $F\left(x\right)$ denote the MVN CDF with mean $\mu$ and positive definite covariance matrix $\Sigma$. Differentiation with respect to $\Sigma_{ij}$ for $i\neq j$ means simultaneous variation of $\Sigma_{ij}$ and $\Sigma_{ji}$. The norm $\left\|\cdot\right\|_2$ denotes the Euclidean norm for vectors and the spectral norm for matrices.

\begin{lemma}\label{lemma:mvn_cdf_bounds}
For every $x\in\mathbb{R}^m$ and $i,j,k,t\in\{1,\ldots,m\}$, the following inequalities hold:
\begin{align}
    \left\|\nabla_x\ln F\left(x\right)\right\|_1
    &\leq C_m\left(\Sigma\right)
    \left(1+\left\|x-\mu\right\|_2\right),
    \label{eq:gradbound}\\
    \left\|\nabla_x^2\ln F\left(x\right)\right\|_2
    &\leq\left\|\Sigma^{-1}\right\|_2,
    \label{eq:hessbound}\\
    \left|\frac{\partial\ln F\left(x\right)}
    {\partial\Sigma_{ij}}\right|
    &\leq\breve C_m^{(i,j)}\left(\Sigma\right)
    \left(1+\left\|x-\mu\right\|_2\right)^2,
    \label{eq:sigmabound}\\
    \left|\frac{\partial^2\ln F\left(x\right)}
    {\partial x_k\partial\Sigma_{ij}}\right|
    &\leq\breve C_m^{(i,j,k)}\left(\Sigma\right)
    \left(1+\left\|x-\mu\right\|_2\right),
    \label{eq:mixedbound}\\
    \left|\frac{\partial^2\ln F\left(x\right)}
    {\partial\Sigma_{ij}\partial\Sigma_{kt}}\right|
    &\leq\breve C_m^{(i,j,k,t)}\left(\Sigma\right)
    \left(1+\left\|x-\mu\right\|_2\right)^2.
    \label{eq:covbound}
\end{align}
All constants on the right-hand sides depend only on $\Sigma$ (for fixed dimension and derivative indices) and are uniformly bounded on any compact set of positive definite covariance matrices\footnote{Explicit expressions for $C_m\left(\Sigma\right)$ and $\breve C_m^{(i,j)}\left(\Sigma\right)$ are provided in Theorems~1 and~4 of \cite{Potanin2026bounds}, respectively, whereas those for $\breve C_m^{(i,j,k)}\left(\Sigma\right)$ and $\breve C_m^{(i,j,k,t)}\left(\Sigma\right)$ are derived in the proof.} The orders of growth in (\ref{eq:mixedbound}) and (\ref{eq:covbound}) are sharp for off-diagonal covariance derivatives in the bivariate case.
\end{lemma}

Bounds (\ref{eq:gradbound}) and (\ref{eq:sigmabound}) follow from \citet{Potanin2026bounds}, while (\ref{eq:hessbound}) follows from the covariance structure of truncated normal distributions \citep{Manjunath2021} and log-concavity \citep{Prekopa1973}. Using the reduction formula of \citet{Plackett1954} and the conditional structure of the MVN, we express off-diagonal covariance derivatives of the log-CDF as products of first-order argument derivatives of log-CDFs in different dimensions. Differentiating these products and exploiting (\ref{eq:gradbound}) and (\ref{eq:hessbound}) yields (\ref{eq:mixedbound}) and subsequently (\ref{eq:covbound}). Finally, derivatives involving variances are reduced to argument and off-diagonal covariance derivatives.

\subsection{Maximum likelihood estimation and sequential subsystems}
\label{sec:proof_estimation}

Standard entropy inequalities imply that the expected log-likelihood at $\theta^0$ is bounded below by $-\ln(n_Z+1)$, while the positive part of the log-likelihood ratio is bounded by the negative log-likelihood contribution at $\theta^0$. Combined with global identification and Theorem~2.1 of \citet{ChafaiConcordet2007}, these properties yield strong consistency without moment restrictions on the regressors.

By the chain rule and Lemma~\ref{lemma:mvn_cdf_bounds}, for every nonempty compact set $\mathcal{K}\subseteq\mathcal{D}$, there exists a finite constant $C>0$ such that:
\begin{align*}
    \sup\limits_{\theta\in\mathcal{K}}
    \max\limits_{z\in\mathcal{Z}}
    \left\|\nabla_\theta^2\ln\text{L}\left(\theta;z,w\right)\right\|_2
    \leq C\left(1+\left\|w\right\|_2^2\right).
\end{align*}
Under finite second moments of the regressors, the conditional information identity yields square integrability of the score from integrability of the Hessian. If $h^{T}I\left(\theta^{0}\right)h = 0$, the representation of the conditional Fisher information matrix and continuity imply that the directional derivatives of all likelihood contributions along $h$ vanish on the regressor support. Hence, by (\ref{eq:prefix}) and Lemma~\ref{lemma:prefix_rank}, we have $h = 0$. The remaining assertions of Theorem~\ref{theorem:normal} follow from the Hessian envelope, the uniform strong law of large numbers \citep{Jennrich1969} and standard asymptotic arguments.

Finally, to establish Corollary~\ref{cor:subsystems}, we exploit the fact that observational equivalence of the original systems implies that of every reconstructed subsystem. Identification of their parameter vectors $P_{l}\theta_R$ therefore identifies $\theta_{R}$, since every retained parameter enters at least one subsystem. Under (\ref{eq:reduced_likelihood}), the reduced likelihood contributions inherit positivity and continuity from the original Gaussian probabilities. Then strong consistency follows from the same finite-outcome maximum likelihood arguments.

\section{Conclusion}\label{sec:conclusion}

We establish global identification of sequential multivariate probit models under conditions that require neither exclusion restrictions, full column rank of the continuous-regressor coefficient matrix nor unbounded regressor support, extending earlier identification arguments \citep{HeckmanNavarro2007, Freedman2010}. Under standard regularity conditions, maximum likelihood estimation requires no regressor moments for strong consistency and only finite second moments for asymptotic normality, without separately assuming positive definiteness of the Fisher information matrix. Through reconstructible sequential subsystems, identification and strong consistency extend to more general observation mechanisms, including endogenous switching in binary equations \citep{LokshinSajaia2011, Hasebe2022}. These results provide a rigorous theoretical basis for identification and maximum likelihood estimation of sequential multivariate probit models and their extensions under observation mechanisms commonly encountered in empirical research \citep{CappellariJenkins2006,Jenkins2006,Ferguson2008,Barrett2015,Maity2014}, thereby strengthening the theoretical foundations of estimation procedures implemented in statistical software \citep{Roodman2011,Potanin2026switchSelection}.

Of independent mathematical interest, we extend \citet{Potanin2026bounds} by establishing sharp linear and quadratic growth bounds for mixed argument--covariance derivatives and second covariance derivatives of the MVN log-CDF, respectively.

Promising directions for further research include establishing asymptotic normality under more general observation mechanisms and extending the proposed identification arguments and Gaussian derivative bounds to multivariate sample selection models with continuous outcomes \citep{Kossova2018,Rezaee2022}, including models with endogenous switching \citep{Dolgikh2026}. Another direction is to investigate identification and estimation under weaker functional form and distributional assumptions.

\section*{Statements and Declarations}

\textbf{Funding.}
This research was supported by the Basic Research Program at HSE University (HSE-BR-2026–003). 

\textbf{Competing interests.}
The authors declare no competing interests.

\textbf{AI Use Declaration.}
During the preparation of this manuscript, the authors used AI to improve the clarity and readability of the text and to assist in checking mathematical derivations. The authors reviewed and verified the AI-assisted content and take full responsibility for the accuracy and integrity of the manuscript.

\appendix

\section{Auxiliary theoretical results}\label{sec:auxiliary}

This section collects auxiliary theoretical results used in the proofs of the main results. Specifically, Section~\ref{sec:aux_mvn} establishes regularity properties, derivative bounds and limiting properties of multivariate normal probabilities. Section~\ref{sec:aux_mle} adapts classical maximum likelihood arguments to models with finite outcomes.

\subsection{Properties of multivariate normal probabilities}\label{sec:aux_mvn}

Consider an $m$-variate random row vector $X=(X_1,\ldots,X_m)$ following a multivariate normal distribution (MVN) with mean $\mu$ and positive definite covariance matrix $\Sigma$. Denote its cumulative distribution function (CDF) and probability density function (PDF) by $F\left(x\right)$ and $f\left(x\right)$, respectively, where $x=(x_1,\ldots,x_m)\in\mathbb{R}^m$. When necessary, we explicitly indicate their dependence on $\Sigma$, writing $F\left(x;\Sigma\right)$ and $f\left(x;\Sigma\right)$. For $\mu=(0,\ldots,0)$, we also use the notation $\Phi_m\left(x;\Sigma\right)$ and $\phi_m\left(x;\Sigma\right)$.

Throughout this subsection, differentiation with respect to an off-diagonal element $\Sigma_{ij}$ means simultaneous variation of $\Sigma_{ij}$ and $\Sigma_{ji}$, with all other distinct elements of $\Sigma$ held fixed. The norm $\left\|\cdot\right\|_2$ denotes the Euclidean norm for vectors and the spectral norm for matrices.

Real analyticity of the MVN CDF with respect to its arguments, which plays an important role in establishing identification under bounded regressor support, appears to follow from Corollary~9 of \cite{Koyama2016} and Theorem~1(b) of \cite{IariaWang2025}. For completeness, we provide a direct proof based on upper bounds on higher-order derivatives. We also establish joint smoothness of the MVN CDF and real analyticity in $x$ of its derivatives with respect to the arguments and off-diagonal covariance elements.

\begin{lemma}\label{lemma:mvn_cdf_analytic}
The following statements hold:
\begin{enumerate}
    \item\label{item:mvn_cdf_smoothness} The function $F\left(x;\Sigma\right)$ is jointly infinitely continuously differentiable with respect to $x$ and the distinct elements of $\Sigma$.

    \item\label{item:mvn_cdf_analyticity} The Taylor series of $F\left(x;\Sigma\right)$ with respect to $x$, centered at any $a\in\mathbb{R}^m$, converges absolutely to $F\left(x;\Sigma\right)$ on $\mathbb{R}^m$. The absolute convergence is uniform with respect to $a\in\mathbb{R}^m$, $\Sigma$ belonging to any compact set of positive definite covariance matrices and $x-a$ belonging to any bounded subset of $\mathbb{R}^m$. Hence, $F\left(x;\Sigma\right)$ is real analytic with respect to $x$.

    \item\label{item:mvn_cdf_derivative_bounds} For every $x\in\mathbb{R}^m$ and vector of nonnegative integers $d=(d_1,\ldots,d_m)$:
    \begin{align}
        \left|\frac{\partial^s f\left(x;\Sigma\right)}
        {\prod\limits_{i=1}^{m}\partial x_i^{d_i}}\right|
        &\leq\sqrt{s!}2^{m/2}\left(mM\right)^s
        f\left(x;2\Sigma\right),
        \label{eq:mvn_pdf_multigrad_upperbound}\\
        \left|\frac{\partial^s F\left(x;\Sigma\right)}
        {\prod\limits_{i=1}^{m}\partial x_i^{d_i}}\right|
        &\leq\sqrt{s!}2^{m/2}\left(mM\right)^s,
        \label{eq:mvn_cdf_multigrad_upperbound}
    \end{align}
    where:
    \begin{align*}
        s&=\sum\limits_{i=1}^{m}d_i,\qquad
        M=\max\limits_{i,j\in\{1,\ldots,m\}}
        \left|\left(\sqrt{\Sigma^{-1}}\right)_{ij}\right|,
    \end{align*}
    and $\sqrt{\Sigma^{-1}}$ denotes the symmetric positive definite square root of $\Sigma^{-1}$. Moreover, $M$ is uniformly bounded on any compact set of positive definite covariance matrices.

    \item\label{item:mvn_cdf_derivative_analyticity} All partial derivatives of $F\left(x;\Sigma\right)$ with respect to $x$ are real analytic with respect to $x$. Moreover, for every $i,j\in\{1,\ldots,m\}$ such that $i\ne j$, the following functions coincide and are real analytic with respect to $x$:
    \begin{align}\label{eq:mvn_cdf_plackett_identity}
        \frac{\partial F\left(x;\Sigma\right)}
        {\partial\Sigma_{ij}}
        =
        \frac{\partial^2 F\left(x;\Sigma\right)}
        {\partial x_i\partial x_j}.
    \end{align}
\end{enumerate}
\end{lemma}

To verify integrability conditions for Gaussian log-likelihood derivatives, we extend the bounds established in Lemma~\ref{lemma:mvn_cdf_bounds} to derivatives with respect to model parameters.

\begin{lemma}\label{lemma:gaussian_likelihood_bounds}
Consider a parameter vector $\theta\in\mathcal{D}$, where $\mathcal{D}$ is an open subset of $\mathbb{R}^{n_\theta}$, a row vector $w\in\mathbb{R}^{n_W}$ and the function:
\begin{align}
    L\left(\theta;w\right)
    =\Phi_m\left(x\left(\theta;w\right);S\left(\theta\right)\right),
\end{align}
where $S\left(\theta\right)$ is positive definite for every $\theta\in\mathcal{D}$ and:
\begin{align}\label{eq:gaussian_argument_representation}
    x\left(\theta;w\right)^T
    =A\left(\theta\right)w^T+a\left(\theta\right).
\end{align}
Suppose that the elements of $A\left(\theta\right)$, $a\left(\theta\right)$ and $S\left(\theta\right)$ are twice continuously differentiable on $\mathcal{D}$. Then:
\begin{enumerate}
    \item\label{item:gaussian_likelihood_regularity} The function $L\left(\theta;w\right)$ is strictly positive and jointly continuous with respect to $\theta$ and $w$. Both $L\left(\theta;w\right)$ and $\ln L\left(\theta;w\right)$ are twice continuously differentiable with respect to $\theta$, with their first and second derivatives jointly continuous with respect to $\theta$ and $w$.

    \item\label{item:gaussian_bounds_cdf} For every nonempty compact set $\mathcal{K}\subseteq\mathcal{D}$, there exist finite constants $C_1,C_2>0$ such that, for every $w\in\mathbb{R}^{n_W}$:
    \begin{align}
        \sup\limits_{\theta\in\mathcal{K}}
        \left\|\nabla_\theta\ln L\left(\theta;w\right)\right\|_2
        &\leq C_1\left(1+\left\|w\right\|_2^2\right),
        \label{eq:gaussian_likelihood_gradient_bound}\\
        \sup\limits_{\theta\in\mathcal{K}}
        \left\|\nabla_\theta^2\ln L\left(\theta;w\right)\right\|_2
        &\leq C_2\left(1+\left\|w\right\|_2^2\right).
        \label{eq:gaussian_likelihood_hessian_bound}
    \end{align}

    \item\label{item:gaussian_bounds_uniform} For any nonempty finite collection of functions $\left\{L_j\left(\theta;w\right):j\in\mathcal{J}\right\}$ satisfying the conditions of this lemma on the same set $\mathcal{D}$, possibly with different $m$, $A\left(\theta\right)$, $a\left(\theta\right)$ and $S\left(\theta\right)$, the constants $C_1$ and $C_2$ in Assertion~\ref{item:gaussian_bounds_cdf} may be chosen such that:
    \begin{align}
        \sup\limits_{\theta\in\mathcal{K}}
        \max\limits_{j\in\mathcal{J}}
        \left\|\nabla_\theta\ln L_j\left(\theta;w\right)\right\|_2
        &\leq C_1\left(1+\left\|w\right\|_2^2\right),
        \label{eq:gaussian_likelihood_uniform_gradient_bound}\\
        \sup\limits_{\theta\in\mathcal{K}}
        \max\limits_{j\in\mathcal{J}}
        \left\|\nabla_\theta^2\ln L_j\left(\theta;w\right)\right\|_2
        &\leq C_2\left(1+\left\|w\right\|_2^2\right).
        \label{eq:gaussian_likelihood_uniform_hessian_bound}
    \end{align}
    for every $w\in\mathbb{R}^{n_W}$.
\end{enumerate}
\end{lemma}

For any index set $K\subseteq\{1,\ldots,m\}$, denote by $x_K$ and $\Sigma_K$ the corresponding subvector and principal submatrix, with the original indices taken in increasing order. Derivatives with respect to their elements are indexed by the original indices. For example, if $K=\{2,4\}$, then:
\begin{align}
    \frac{\partial\Phi_2\left(x_K;\Sigma_K\right)}{\partial x_4}
    &=\frac{\partial\Phi_2\left(x_K;\Sigma_K\right)}
    {\partial\left(x_K\right)_2},\\
    \frac{\partial\Phi_2\left(x_K;\Sigma_K\right)}{\partial\Sigma_{24}}
    &=\frac{\partial\Phi_2\left(x_K;\Sigma_K\right)}
    {\partial\left(\Sigma_K\right)_{12}}.
\end{align}

The identification arguments rely on isolating marginal probabilities by letting some arguments of the MVN CDF tend to infinity. While the corresponding limit of the CDF follows from standard properties of probability measures, we additionally characterize the limits of its derivatives using conditional normal distributions and the reduction formula of \citet{Plackett1954}. In particular, derivatives associated with diverging arguments vanish faster than any inverse polynomial in the parameter determining movement along the considered direction, a property used to establish positive definiteness of the Fisher information matrix.

\begin{lemma}\label{lemma:gaussian_ray}
Consider a positive definite $m\times m$ covariance matrix $\Sigma$ and row vectors $x,d\in\mathbb{R}^m$ such that $d_l\geq 0$ for every $l\in\{1,\ldots,m\}$. For $s\geq 0$, define:
\begin{align}
    x(s)=x+sd
    =\left(x_1+sd_1,\ldots,x_m+sd_m\right).
\end{align}
Suppose that $K=\left\{l\in\{1,\ldots,m\}:d_l=0\right\}$ is nonempty. Hence, as $s\to\infty$, the arguments indexed by $K$ remain unchanged, whereas the remaining arguments diverge to infinity. Then:
\begin{enumerate}
    \item The MVN CDF satisfies:
    \begin{align}\label{eq:ray_probability}
        \lim_{s\to\infty}\Phi_m\left(x(s);\Sigma\right)
        =\Phi_{|K|}\left(x_K;\Sigma_K\right).
    \end{align}

    \item For every $i\in K$:
    \begin{align}\label{eq:ray_retained_x}
        \lim_{s\to\infty}
        \frac{\partial\Phi_m\left(x(s);\Sigma\right)}{\partial x_i}
        =\frac{\partial\Phi_{|K|}\left(x_K;\Sigma_K\right)}
        {\partial x_i}>0.
    \end{align}
    For every $i\in\{1,\ldots,m\}\setminus K$ and $r\geq 0$:
    \begin{align}\label{eq:ray_vanishing_x}
        \lim_{s\to\infty}\left(1+s\right)^r
        \frac{\partial\Phi_m\left(x(s);\Sigma\right)}
        {\partial x_i}=0.
    \end{align}

    \item For every $i,j\in K$ such that $i\ne j$:
    \begin{align}\label{eq:ray_retained}
        \lim_{s\to\infty}
        \frac{\partial\Phi_m\left(x(s);\Sigma\right)}
        {\partial\Sigma_{ij}}
        =\frac{\partial\Phi_{|K|}\left(x_K;\Sigma_K\right)}
        {\partial\Sigma_{ij}}>0.
    \end{align}
    For every distinct $i,j\in\{1,\ldots,m\}$ such that at least one of them does not belong to $K$, and every $r\geq 0$:
    \begin{align}\label{eq:ray_vanishing_sigma}
        \lim_{s\to\infty}\left(1+s\right)^r
        \frac{\partial\Phi_m\left(x(s);\Sigma\right)}
        {\partial\Sigma_{ij}}=0.
    \end{align}
\end{enumerate}
Here, derivatives with respect to the arguments of $\Phi_m$ are evaluated at $x(s)$ rather than taken with respect to $s$, and $|K|$ denotes the cardinality of $K$.
\end{lemma}

\subsection{Maximum likelihood estimation with finite outcomes}\label{sec:aux_mle}

The asymptotic properties of maximum likelihood estimators have been extensively investigated, including in the context of models with categorical dependent variables \citep{McFadden1984,EkvallBottai2023}. Below, we adapt classical results to models with finite outcomes, exploiting the structure of their likelihood functions to obtain convenient sufficient conditions for identification, consistency and asymptotic normality.

Consider observations $\left(Z_i,W_i\right)$, where $Z_i$ takes values in a finite set $\mathcal{Z}$ and $W_i\in\mathbb{R}^{n_W}$ is a row vector of regressors. Let $\theta\in\Theta\subseteq\mathbb{R}^{n_\theta}$ denote the column vector of parameters and $\theta^0\in\Theta$ its true value.

Suppose that the marginal distribution of $W_i$ does not depend on $\theta$ and, for every $z\in\mathcal{Z}$, the likelihood contribution:
\begin{align}
    \text{L}\left(\theta;z,w\right)
    =\mathbb{P}_\theta\left(Z_i=z\mid W_i=w\right)
\end{align}
is strictly positive and jointly continuous on $\Theta\times\mathbb{R}^{n_W}$. Throughout, we use versions of the conditional probabilities satisfying $\sum_{z\in\mathcal{Z}}\text{L}\left(\theta;z,w\right)=1$ for every $\theta\in\Theta$ and $w\in\mathbb{R}^{n_W}$.

Throughout this subsection, expectations are taken at $\theta=\theta^0$. As before, denote the normalized sample log-likelihood and the maximum likelihood estimator, whenever the latter exists, by:
\begin{align}
    Q_n\left(\theta\right)
    &=\frac{1}{n}\sum\limits_{i=1}^{n}
    \ln\text{L}\left(\theta;Z_i,W_i\right),\\
    \hat{\theta}^{\text{ML}}_n
    &\in\operatorname*{argmax}_{\theta\in\Theta}
    Q_n\left(\theta\right).
    \label{eq:finite_outcome_mle}
\end{align}

Whenever the corresponding derivatives exist, define the score vector, Hessian and conditional Fisher information matrix:
\begin{align}
    s_i\left(\theta\right)
    &=\nabla_\theta\ln\text{L}\left(\theta;Z_i,W_i\right),\\
    H_i\left(\theta\right)
    &=\nabla_\theta^2\ln\text{L}\left(\theta;Z_i,W_i\right),\\
    J\left(\theta;w\right)
    &=\sum\limits_{z\in\mathcal{Z}}
    \frac{
    \nabla_\theta\text{L}\left(\theta;z,w\right)
    \left[\nabla_\theta\text{L}\left(\theta;z,w\right)\right]^T
    }{\text{L}\left(\theta;z,w\right)}.
    \label{eq:finite_outcome_conditional_information_definition}
\end{align}
When the likelihood contributions admit differentiable extensions to an open set containing $\theta^0$, these derivatives are understood as derivatives of the corresponding extensions. Whenever $\mathbb{E}\left(\left\|s_i\left(\theta^0\right)\right\|_2^2\right)<\infty$, define the Fisher information matrix:
\begin{align}\label{eq:finite_outcome_information_definition}
    I\left(\theta^0\right)
    =\mathbb{E}\left(
    s_i\left(\theta^0\right)s_i\left(\theta^0\right)^T
    \right).
\end{align}
Moreover, $D_h$ denotes the directional derivative with respect to $\theta$ in direction $h\in\mathbb{R}^{n_\theta}$.

The following lemma combines classical results on identification \citep[Section~13.3]{Wooldridge2002}, measurable selection of extrema \citep[Lemma~2]{Jennrich1969} and strong consistency of asymptotic M-estimators \citep[Theorem~2.1]{ChafaiConcordet2007}. Exploiting the entropy bound for finite outcomes \citep[Theorem~2.6.4]{CoverThomas2006}, we establish strong consistency without moment restrictions on the regressors or finiteness of the expected log-likelihood throughout $\Theta$.

\begin{lemma}\label{lemma:finite_outcome_mle}
The following statements hold:
\begin{enumerate}
    \item\label{item:finite_outcome_identification} The expected log-likelihood at $\theta^0$ satisfies:
    \begin{align}\label{eq:finite_outcome_entropy}
        -\ln\left|\mathcal{Z}\right|
        \leq\mathbb{E}\left(
        \ln\text{L}\left(\theta^0;Z_i,W_i\right)\right)
        \leq 0.
    \end{align}
    Moreover, if the conditional distribution of $Z_i$ given $W_i$ uniquely determines $\theta^0$, i.e., for every $\theta\in\Theta$:
    \begin{align}\label{eq:finite_outcome_identification}
        \left[
        \text{L}\left(\theta;z,W_i\right)
        =\text{L}\left(\theta^0;z,W_i\right)
        \text{ almost surely }\forall z\in\mathcal{Z}
        \right]
        \quad\Longrightarrow\quad\theta=\theta^0,
    \end{align}
    then:
    \begin{align}\label{eq:finite_outcome_expected_maximum}
        \left\{\theta^0\right\}
        =\operatorname*{argmax}_{\theta\in\Theta}
        \mathbb{E}\left(
        \ln\text{L}\left(\theta;Z_i,W_i\right)\right).
    \end{align}
    The expected log-likelihood may equal $-\infty$ at other points of $\Theta$.

    \item\label{item:finite_outcome_consistency} Suppose that (\ref{eq:finite_outcome_identification}) holds, the observations $\left(Z_i,W_i\right)$ are independent and identically distributed and $\Theta$ is compact. Then a measurable maximum likelihood estimator exists for every $n\geq 1$, and every sequence of such estimators is strongly consistent:
    \begin{align}\label{eq:finite_outcome_consistency}
        \hat{\theta}^{\text{ML}}_n
        \xrightarrow{\text{a.s.}}\theta^0.
    \end{align}
    More generally, every sequence of $\Theta$-valued estimators $\hat{\theta}_n$ measurable with respect to the corresponding samples and satisfying:
    \begin{align}\label{eq:finite_outcome_approximate_maximum}
        \sup\limits_{\theta\in\Theta}Q_n\left(\theta\right)
        -Q_n\left(\hat{\theta}_n\right)
        \xrightarrow{\text{a.s.}}0
    \end{align}
    is strongly consistent:
    \begin{align}\label{eq:finite_outcome_approximate_consistency}
        \hat{\theta}_n\xrightarrow{\text{a.s.}}\theta^0.
    \end{align}
\end{enumerate}
\end{lemma}

The following lemma adapts classical information matrix equalities \citep[Section~13.5.1]{Wooldridge2002} to models with finite outcomes. In particular, we show that integrability of the Hessian at $\theta^0$ ensures finiteness of the Fisher information matrix and the information equality, and characterize positive definiteness of this matrix in terms of directional derivatives of the conditional probabilities.

\begin{lemma}\label{lemma:finite_outcome_information}
Suppose that, for every $z\in\mathcal{Z}$, the function $\text{L}\left(\theta;z,w\right)$ admits a strictly positive extension to $\mathcal{D}_0\times\mathbb{R}^{n_W}$, where $\mathcal{D}_0$ is an open neighborhood of $\theta^0$. Suppose that these extensions are jointly continuous with respect to $\theta$ and $w$, twice continuously differentiable with respect to $\theta$ and satisfy:
\begin{align}
    \sum\limits_{z\in\mathcal{Z}}
    \text{L}\left(\theta;z,w\right)=1,
    \qquad \theta\in\mathcal{D}_0,\quad
    w\in\mathbb{R}^{n_W}.
\end{align}
Then:
\begin{enumerate}
    \item For every $\theta\in\mathcal{D}_0$ and $w\in\mathbb{R}^{n_W}$, the matrix $J\left(\theta;w\right)$ is symmetric and positive semidefinite and:
    \begin{align}
        \sum\limits_{z\in\mathcal{Z}}
        \text{L}\left(\theta;z,w\right)
        \nabla_\theta\ln\text{L}\left(\theta;z,w\right)
        &=0,
        \label{eq:finite_outcome_pointwise_score}\\
        J\left(\theta;w\right)
        &=-\sum\limits_{z\in\mathcal{Z}}
        \text{L}\left(\theta;z,w\right)
        \nabla_\theta^2\ln\text{L}\left(\theta;z,w\right),
        \label{eq:finite_outcome_pointwise_information}\\
        \left\|J\left(\theta;w\right)\right\|_2
        &\leq\sum\limits_{z\in\mathcal{Z}}
        \text{L}\left(\theta;z,w\right)
        \left\|\nabla_\theta^2\ln\text{L}\left(\theta;z,w\right)\right\|_2.
        \label{eq:finite_outcome_conditional_information_bound}
    \end{align}

    \item If $\mathbb{E}\left(\left\|s_i\left(\theta^0\right)\right\|_2\right)<\infty$, then:
    \begin{align}\label{eq:finite_outcome_score_mean}
        \mathbb{E}\left(s_i\left(\theta^0\right)\right)=0.
    \end{align}
    If $\mathbb{E}\left(\left\|s_i\left(\theta^0\right)\right\|_2^2\right)<\infty$, then:
    \begin{align}\label{eq:finite_outcome_information_representation}
        I\left(\theta^0\right)
        =\mathbb{E}\left(J\left(\theta^0;W_i\right)\right).
    \end{align}
    Moreover, if $\mathbb{E}\left(\left\|H_i\left(\theta^0\right)\right\|_2\right)<\infty$, then:
    \begin{align}
        \mathbb{E}\left(\left\|s_i\left(\theta^0\right)\right\|_2^2\right)
        &\leq n_\theta
        \mathbb{E}\left(\left\|H_i\left(\theta^0\right)\right\|_2\right)<\infty,
        \label{eq:finite_outcome_score_moment_bound}\\
        I\left(\theta^0\right)
        &=-\mathbb{E}\left(H_i\left(\theta^0\right)\right).
        \label{eq:finite_outcome_information_identity}
    \end{align}

    \item Whenever $I\left(\theta^0\right)$ is finite, it is positive definite if and only if $h=0$ is the only vector $h\in\mathbb{R}^{n_\theta}$ satisfying:
    \begin{align}\label{eq:finite_outcome_rank_condition}
        D_h\text{L}\left(\theta^0;z,W_i\right)
        =0\quad\text{almost surely for every }z\in\mathcal{Z}.
    \end{align}
    If the first derivatives of $\text{L}\left(\theta;z,w\right)$ with respect to $\theta$, evaluated at $\theta^0$, are continuous with respect to $w$, then (\ref{eq:finite_outcome_rank_condition}) is equivalent to:
    \begin{align}\label{eq:finite_outcome_rank_support}
        D_h\text{L}\left(\theta^0;z,w\right)=0,
        \qquad z\in\mathcal{Z},\quad
        w\in\operatorname{supp}\left(W_i\right).
    \end{align}
\end{enumerate}
\end{lemma}

Finally, combining the preceding lemmas with classical asymptotic normality arguments \citep[Section~13.5]{Wooldridge2002}, we establish asymptotic normality and strong consistency of the estimator of the Fisher information matrix using a local integrable envelope for the Hessian, without imposing separate integrability conditions on the score vector or conditions justifying interchange of differentiation and integration in the conditional information equality.

\begin{lemma}\label{lemma:finite_outcome_normality}
Suppose that the conditions of Assertion~\ref{item:finite_outcome_consistency} of Lemma~\ref{lemma:finite_outcome_mle} and the conditions of Lemma~\ref{lemma:finite_outcome_information} hold. Suppose, additionally, that there exists a closed ball $B$ of positive radius centered at $\theta^0$ and contained in $\operatorname{int}\left(\Theta\right)\cap\mathcal{D}_0$ such that:
\begin{align}\label{eq:finite_outcome_hessian_envelope}
    \mathbb{E}\left(
    \sup\limits_{\theta\in B}
    \left\|H_i\left(\theta\right)\right\|_2\right)<\infty.
\end{align}
Then $I\left(\theta^0\right)$ is finite and, for every sequence of measurable maximum likelihood estimators:
\begin{align}\label{eq:finite_outcome_information_consistency}
    -\frac{1}{n}\sum\limits_{i=1}^{n}
    H_i\left(\hat{\theta}^{\text{ML}}_n\right)
    \xrightarrow{\text{a.s.}}I\left(\theta^0\right),
\end{align}
where the estimator of the Fisher information matrix may be defined according to any measurable convention whenever $\hat{\theta}^{\text{ML}}_n\notin\mathcal{D}_0$.

Moreover, if $I\left(\theta^0\right)$ is positive definite, then:
\begin{align}\label{eq:finite_outcome_normality}
    \sqrt{n}\left(\hat{\theta}^{\text{ML}}_n-\theta^0\right)
    \xrightarrow{d}\text{N}\left(0,I\left(\theta^0\right)^{-1}\right).
\end{align}
\end{lemma}

\section{Proof of Lemma~\ref{lemma:mvn_cdf_analytic}}\label{app:analytic}

Without loss of generality, suppose that the mean is zero, i.e., $\mu = \left(0, \ldots, 0\right)$. Otherwise, taking into account $F\left(x; \Sigma\right)=\Phi_m\left(x-\mu;\Sigma\right)$, we may simply replace $x$ by $x - \mu$ and apply the same arguments, since $\mu$ is held fixed.

The proof consists of four steps. First, using an inequality for Hermite polynomials established by \citet{Indritz1961}, we derive upper bounds on higher-order derivatives of the MVN PDF with respect to its arguments $x$. Second, by applying Lemma~3.2 of \cite{Olive2014}, we establish infinite continuous differentiability of the MVN CDF with respect to its arguments $x$ and the distinct elements of the covariance matrix $\Sigma$ and derive upper bounds on its higher-order derivatives with respect to its arguments $x$. Third, using these bounds, Theorem~2.68 and Corollary~2.75 of \cite{Folland2024}, we establish absolute convergence of the Taylor series of the MVN CDF to the function itself on the whole space $\mathbb{R}^{m}$ and investigate the uniformity of this convergence. Real analyticity of the MVN CDF then follows directly from Definition~2.2.1 of \cite{Krantz2002}. Finally, using analogous arguments and the reduction formula of \citet{Plackett1954}, we establish real analyticity of the derivatives of the MVN CDF with respect to its arguments and the off-diagonal elements of its covariance matrix.

\subsection{Upper bounds on higher-order derivatives of the MVN PDF}

Below, we establish the bound (\ref{eq:mvn_pdf_multigrad_upperbound}).

Consider an $m$-dimensional vector of nonnegative integers $d = \left(d_1, \ldots, d_m\right)$ and introduce the following notation:
\begin{align}
    s &= \sum\limits_{i=1}^{m} d_{i}, \label{eq:mvn_pdf_multigrad_upperbound_s}\\
    M &= \max\limits_{i, j\in\{1, \ldots, m\}} 
    \left|\left(\sqrt{\Sigma^{-1}}\right)_{ij}\right|, \label{eq:mvn_pdf_multigrad_upperbound_M} \\
    y &= x\sqrt{\Sigma^{-1}}=\left(y_{1}, \ldots, y_{m}\right),
\end{align}
where $\sqrt{\Sigma^{-1}}$ denotes the symmetric positive definite square root of the matrix $\Sigma^{-1}$.

Notice that the PDF of the MVN with zero mean may be represented as follows:
\begin{align}
    f\left(x; \Sigma\right) &= \frac{1}{\sqrt{\left(2\pi\right)^{m}\det\left(\Sigma\right)}} \exp\left(-\frac{1}{2} x \Sigma^{-1} x^{T}\right) = \nonumber \\
    &=\frac{1}{\sqrt{\left(2 \pi\right)^{m}\det\left(\Sigma\right)}}\exp\left(-\frac{1}{2}\sum\limits_{i=1}^{m} y_{i}^{2}\right) = \nonumber \\
    &=\frac{1}{\sqrt{\det\left(\Sigma\right)}}\prod\limits_{i=1}^{m}\phi\left(y_{i}\right) = g\left(y\right),
\end{align}
where $\phi\left(\cdot\right)$ denotes the PDF of the univariate standard normal distribution.

For $s=0$, the desired upper bound (\ref{eq:mvn_pdf_multigrad_upperbound}) follows directly from the definition of the MVN PDF. Hence, in the subsequent derivations, we assume that $s\geq 1$.

Notice that:
\begin{align}
    &\left|\frac{\partial^{s} g\left(y\right)}
    {\prod\limits_{i=1}^{m} \partial y_{i}^{d_{i}}}\right|
    = \frac{1}{\sqrt{\det\left(\Sigma\right)}}
    \prod\limits_{i=1}^{m}
    \left|\frac{\partial^{d_{i}} \phi\left(y_{i}\right)}
    {\partial y_{i}^{d_{i}}}\right| = \nonumber\\
    =&\frac{1}{\sqrt{\det\left(\Sigma\right)}}
    \prod\limits_{i=1}^{m} \frac{1}{\sqrt{2^{d_{i} + 1}\pi}}
    \left|H_{d_{i}}\left(\frac{y_{i}}{\sqrt{2}}\right)\right|
    e^{-y_{i}^{2} / 2}\leq \nonumber\\
    \leq&
    \frac{1}{\sqrt{\det\left(\Sigma\right)}} \prod\limits_{i=1}^{m}
    \frac{1}{\sqrt{2^{d_{i}+1}\pi}}
    \underbrace{\sqrt{2^{d_{i}}d_{i}!}e^{y_{i}^{2} / 4}}_{\text{Inequality of \cite{Indritz1961}}}
    e^{-y_{i}^{2} / 2}=\nonumber\\
    =&\frac{1}{\sqrt{\det\left(\Sigma\right)}}\prod\limits_{i=1}^{m} \sqrt{\frac{d_{i}!}{2\pi}}e^{-y_{i}^{2} / 4}\leq\nonumber\\
    \leq& \underbrace{\frac{\sqrt{s!}}{\sqrt{\det\left(\Sigma\right)\left(2\pi\right)^{m}}}
    e^{-\left\|y\right\|_{2}^{2} / 4}}_{\text{Since }\prod_{i=1}^{m}d_{i}!\leq s!},
    \label{eq:mvn_pdf_multigrad_upperbound_gbound}
\end{align}
where, in accordance with formula (1) of \cite{Indritz1961}, the Hermite polynomials $H_{n}\left(t\right)$ are defined as follows:
\begin{align}
    H_{n}\left(t\right) = \left(-1\right)^{n}e^{t^{2}} \frac{\partial^{n}}{\partial t^{n}}e^{-t^{2}}, \quad t\in\mathbb{R}.
\end{align}

Denote by $i_{1}, \ldots, i_{s}$ the elements of a sequence of indices in which each index $i\in\{1, \ldots, m\}$ occurs exactly $d_{i}$ times. Applying the chain rule, we obtain:
\begin{align}
    &\left|\frac{\partial^{s}f\left(x;\Sigma\right)}
    {\prod\limits_{i=1}^{m}\partial x_{i}^{d_{i}}}\right|
    =\left|\frac{\partial^{s}g\left(x\sqrt{\Sigma^{-1}}\right)}
    {\prod\limits_{i=1}^{m}\partial x_{i}^{d_{i}}}\right|= \nonumber \\
    =&\left|\sum\limits_{j_{1}=1}^{m}\cdots
    \sum\limits_{j_{s}=1}^{m}
    \left(\prod\limits_{t=1}^{s}
    \frac{\partial y_{j_{t}}}{\partial x_{i_{t}}}\right)
    \frac{\partial^{s}g\left(y\right)}
    {\partial y_{j_{1}}\cdots\partial y_{j_{s}}}\right|= \nonumber \\
    =&\left|\sum\limits_{j_{1}=1}^{m}\cdots
    \sum\limits_{j_{s}=1}^{m}
    \left(\prod\limits_{t=1}^{s}
    \left(\sqrt{\Sigma^{-1}}\right)_{i_{t}j_{t}}\right)
    \frac{\partial^{s}g\left(y\right)}
    {\partial y_{j_{1}}\cdots\partial y_{j_{s}}}\right|\leq \nonumber \\
    \leq&
    \sum\limits_{j_{1}=1}^{m}\cdots
    \sum\limits_{j_{s}=1}^{m}
    \underbrace{M^{s}}_{\text{Formula (\ref{eq:mvn_pdf_multigrad_upperbound_M})}}
    \left|\frac{\partial^{s}g\left(y\right)}
    {\partial y_{j_{1}}\cdots\partial y_{j_{s}}}\right|\leq \nonumber \\
    \leq&
    \underbrace{m^{s}}_{\text{Number of terms}}
    M^{s}
    \underbrace{\frac{\sqrt{s!}}
    {\sqrt{\det\left(\Sigma\right)\left(2\pi\right)^{m}}}
    e^{-\left\|y\right\|_{2}^{2}/4}}
    _{\text{Inequality (\ref{eq:mvn_pdf_multigrad_upperbound_gbound})}}= \nonumber \\
    =&\frac{\sqrt{s!}\left(mM\right)^{s}}
    {\sqrt{\det\left(\Sigma\right)\left(2\pi\right)^{m}}}
    e^{-x\Sigma^{-1}x^{T}/4}= \nonumber \\
    =&\frac{\sqrt{s!}2^{m/2}\left(mM\right)^{s}}
    {\sqrt{\det\left(2\Sigma\right)\left(2\pi\right)^{m}}}
    e^{-x\left(2\Sigma\right)^{-1}x^{T}/2}= \nonumber \\
    =&\sqrt{s!}2^{m/2}\left(mM\right)^{s}
    f\left(x;2\Sigma\right).
\end{align}

Therefore, we have established inequality (\ref{eq:mvn_pdf_multigrad_upperbound}) for any vector $d$ of nonnegative integers.

\subsection{Upper bounds on higher-order derivatives of the MVN CDF}

Below, we establish the bound (\ref{eq:mvn_cdf_multigrad_upperbound}).

For every  $i\in\{1, \ldots, m\}$ define the following variable:
\begin{align}
    u_{i}= v_{i} - x_{i}.
\end{align}

By applying the change of variable, we obtain following representation of the MVN CDF:
\begin{align}\label{eq:fixedregion}
    F\left(x;\Sigma\right) = \int\limits_{-\infty}^{x_{1}}\cdots
    \int\limits_{-\infty}^{x_{m}}
    f\left(v;\Sigma\right) dv = \int\limits_{-\infty}^{0}\cdots
    \int\limits_{-\infty}^{0}f\left(u + x;\Sigma\right) du.
\end{align}

Notice that the random vector $U=X-x$ follows the MVN with mean $-x$ and covariance matrix $\Sigma$. This distribution belongs to an exponential family with natural parameters represented by the vector $-x\Sigma^{-1}$ and the symmetric matrix $-\Sigma^{-1}/2$. Specifically, denoting the latter matrix by $A$, its distinct elements $A_{jj}$ and $A_{jt}$ for $j<t$ are associated with the sufficient statistics $u_j^2$ and $2u_ju_t$, respectively. The natural parameter space is open because the vector $-x\Sigma^{-1}$ is unrestricted and $A$ belongs to the set of symmetric negative definite matrices, which is open with respect to their distinct elements.

Since $F\left(x;\Sigma\right)=\mathbb{E}\left(\mathbb{I}\left(U\leq 0\right)\right)$ and $\mathbb{E}\left(\left|\mathbb{I}\left(U\leq 0\right)\right|\right)\leq 1$ for every admissible natural parameter vector, Lemma~3.2 of \cite{Olive2014} implies that $F\left(x;\Sigma\right)$ has derivatives of all orders with respect to the natural parameters\footnote{In the notation of Lemma~3.2 of \cite{Olive2014}, $Y$ corresponds to $U$, $g(y)$ corresponds to $\mathbb{I}\left(u\leq 0\right)$, and $\eta$ is the vector of natural parameters determined by $-x\Sigma^{-1}$ and $-\Sigma^{-1}/2$. Differentiation in the lemma is with respect to the elements of $\eta$.}. Moreover, these derivatives may be calculated by differentiating the density under the integral sign.

By repeated differentiation of the normal density with respect to the natural parameters, it follows that each of its derivatives is the product of the density and a polynomial in $u$ with coefficients that are continuous functions of the natural parameters. Since all absolute moments of the MVN distribution are finite, Lemma~3.2 of \cite{Olive2014}, applied to the indicator function multiplied by each monomial of this polynomial, also implies the continuity of the corresponding derivatives of $F\left(x;\Sigma\right)$.

Since the natural parameters are infinitely continuously differentiable functions of $x$ and the distinct elements of $\Sigma$, repeated application of the chain rule implies that $F\left(x;\Sigma\right)$ is infinitely continuously differentiable with respect to these variables. Moreover, its derivatives may be calculated by differentiating the integrand in (\ref{eq:fixedregion}). Thus, Assertion~\ref{item:mvn_cdf_smoothness} holds.

Differentiating both sides of (\ref{eq:fixedregion}) and using inequality (\ref{eq:mvn_pdf_multigrad_upperbound}), we obtain:
\begin{align}
    &\left|\frac{\partial^{s}F\left(x;\Sigma\right)}
    {\prod\limits_{i=1}^{m}\partial x_{i}^{d_{i}}}\right|
    =\left|\int\limits_{-\infty}^{0}\cdots
    \int\limits_{-\infty}^{0}
    \frac{\partial^{s}f\left(u+x;\Sigma\right)}
    {\prod\limits_{i=1}^{m}\partial x_{i}^{d_{i}}}du\right|
    \leq\nonumber\\
    \leq&
    \int\limits_{-\infty}^{0}\cdots
    \int\limits_{-\infty}^{0}
    \left|\frac{\partial^{s}f\left(u+x;\Sigma\right)}
    {\prod\limits_{i=1}^{m}\partial x_{i}^{d_{i}}}\right|du
    \leq\nonumber\\
    \leq&
    \underbrace{\sqrt{s!}2^{m/2}\left(mM\right)^{s}
    \int\limits_{-\infty}^{0}\cdots
    \int\limits_{-\infty}^{0}
    f\left(u+x;2\Sigma\right)du}_{\text{Inequality (\ref{eq:mvn_pdf_multigrad_upperbound})}}=\nonumber\\
    =&\sqrt{s!}2^{m/2}\left(mM\right)^{s}
    \underbrace{F\left(x;2\Sigma\right)}_{\leq 1}
    \leq\nonumber\\
    \leq&\sqrt{s!}2^{m/2}\left(mM\right)^{s}.
\end{align}

Therefore, we have established inequality (\ref{eq:mvn_cdf_multigrad_upperbound}), which holds for any vector $d$ of nonnegative integers and provides an upper bound that does not depend on $x$.

Moreover, taking into account the definition of $M$ in (\ref{eq:mvn_pdf_multigrad_upperbound_M}), we obtain:
\begin{align}
    M
    &\leq\left\|\sqrt{\Sigma^{-1}}\right\|_2
    =\sqrt{\left\|\Sigma^{-1}\right\|_2}
    =\frac{1}{\sqrt{\lambda_{\min}\left(\Sigma\right)}},
\end{align}
where $\lambda_{\min}$ denotes the smallest eigenvalue of a symmetric matrix. Since $\lambda_{\min}\left(\Sigma\right)$ is a continuous and strictly positive function on the set of positive definite covariance matrices, it attains a strictly positive minimum on any nonempty compact subset $\mathcal{K}$ of this set. Hence, we obtain:
\begin{align}\label{eq:mvn_analytic_uniform_M}
    \sup\limits_{\Sigma\in\mathcal{K}}M
    \leq
    \frac{1}{\sqrt{\min\limits_{\Sigma\in\mathcal{K}}
    \lambda_{\min}\left(\Sigma\right)}}<\infty.
\end{align}

Thus, $M$ is uniformly bounded on any compact set of positive definite covariance matrices, which completes the proof of Assertion~\ref{item:mvn_cdf_derivative_bounds}.

\subsection{Taylor expansion of the MVN CDF}

Below, we show that the Taylor series of $F\left(x;\Sigma\right)$ centered at any point $a\in\mathbb{R}^{m}$ converges absolutely to $F\left(x;\Sigma\right)$ on the whole space $\mathbb{R}^{m}$. Real analyticity of the MVN CDF with respect to its arguments $x$ will then follow directly from Definition~2.2.1 of \cite{Krantz2002}.

Since $F\left(x;\Sigma\right)$ is infinitely continuously differentiable with respect to $x$ on $\mathbb{R}^{m}$, which is an open convex set, according to Theorem~2.68 and equation (2.67) of \cite{Folland2024}, for any integer $k\geq 2$ and any $a,h\in\mathbb{R}^{m}$, we have:
\begin{align}
    F\left(a+h;\Sigma\right) = &\underbrace{R_{k-1}\left(h\right)}_{\text{Remainder}}+\underbrace{\sum\limits_{s=0}^{k-1}\frac{1}{s!}\sum\limits_{i_{1}=1}^{m}\cdots\sum\limits_{i_{s}=1}^{m}\left.\frac{\partial^{s}F\left(x;\Sigma\right)}{\prod\limits_{t=1}^{s}\partial x_{i_{t}}}\right|_{x=a}\prod\limits_{t=1}^{s}h_{i_{t}}}_{\text{Taylor polynomial of order }k-1},
    \label{eq:mvn_cdf_taylor}
\end{align}
where, for brevity, the dependence of the remainder $R_{k-1}\left(h\right)$ on $a$ and $\Sigma$ is omitted, and the term corresponding to $s=0$ is set equal to $F\left(a;\Sigma\right)$.

Since inequality (\ref{eq:mvn_cdf_multigrad_upperbound}) provides a uniform upper bound on the absolute values of all partial derivatives of order $k$ with respect to $x$, Corollary~2.75 of \cite{Folland2024} implies that:
\begin{align}
    \left|R_{k - 1}\left(h\right)\right| &\leq \frac{\sqrt{k!}2^{m / 2}\left(mM\right)^{k}}{k!}\left(\sum\limits_{i=1}^{m}\left|h_{i}\right|\right)^{k} = \frac{2^{m / 2}}{\sqrt{k!}}\left(m M\sum\limits_{i=1}^{m}\left|h_{i}\right|\right)^{k}.
    \label{eq:mvn_cdf_taylor_remainder}
\end{align}

Moreover, using inequality (\ref{eq:mvn_cdf_multigrad_upperbound}), we obtain:
\begin{align}
    &\sum\limits_{s=0}^{\infty}\frac{1}{s!}\sum\limits_{i_{1}=1}^{m}\cdots\sum\limits_{i_{s} = 1}^{m}\left|\left.\frac{\partial^{s}F\left(x; \Sigma\right)}{\prod\limits_{t = 1}^{s}\partial x_{i_{t}}}\right|_{x = a}\prod\limits_{t=1}^{s}h_{i_{t}}\right|\leq \nonumber \\
    \leq&\underbrace{\sum\limits_{s=0}^{\infty}\frac{\sqrt{s!} 2^{m / 2}\left(mM\right)^{s}}{s!}\sum\limits_{i_{1} = 1}^{m}\cdots\sum\limits_{i_{s}=1}^{m}\prod\limits_{t=1}^{s}\left|h_{i_{t}}\right|}_{\text{Inequality (\ref{eq:mvn_cdf_multigrad_upperbound})}}= \nonumber \\
    =&2^{m / 2}\sum\limits_{s=0}^{\infty}\frac{1}{\sqrt{s!}}\left(m M\sum\limits_{i=1}^{m}\left|h_{i}\right|\right)^{s}.
\end{align}

For brevity, denote the summands of the last series  as follows:
\begin{align}
    b_s=\frac{2^{m / 2}}{\sqrt{s!}}\left(m M\sum\limits_{i = 1}^{m}\left|h_{i}\right|\right)^{s}.
\end{align}
For $h=0$, convergence of this series is obvious. For $h\neq 0$, convergence follows from the ratio test, since:
\begin{align*}
    \lim\limits_{s\to\infty}\frac{b_{s+1}}{b_s}=\lim\limits_{s\to\infty}\frac{mM\sum\limits_{i=1}^{m}\left|h_i\right|}{\sqrt{s+1}}=0.
\end{align*}
Hence, the Taylor series converges absolutely. Moreover, convergence of the series implies that $b_k\to 0$ as $k\to\infty$. Since, according to inequality (\ref{eq:mvn_cdf_taylor_remainder}), we have $\left|R_{k-1}\left(h\right)\right|\leq b_k$, the remainder also tends to zero.

Thus, the MVN CDF $F\left(x;\Sigma\right)$ coincides with its absolutely convergent Taylor series centered at any point $a\in\mathbb{R}^{m}$ on the whole space $\mathbb{R}^{m}$ and, consequently, is real analytic with respect to its arguments $x$.

Finally, let $\mathcal{K}$ be any nonempty compact set of positive definite covariance matrices and suppose that $h$ belongs to a bounded subset of $\mathbb{R}^m$. Taking into account (\ref{eq:mvn_analytic_uniform_M}), there exist finite constants $\overline{M}>0$ and $H>0$ such that:
\begin{align}
    M&\leq\overline{M},\qquad \Sigma\in\mathcal{K},\\
    \sum\limits_{i=1}^{m}\left|h_i\right|&\leq H.
\end{align}

Hence, for every nonnegative integer $s$ we obtain:
\begin{align}
    b_s
    =\frac{2^{m/2}}{\sqrt{s!}}
    \left(mM\sum\limits_{i=1}^{m}\left|h_i\right|\right)^s
    \leq
    \underbrace{\frac{2^{m/2}}{\sqrt{s!}}
    \left(m\overline{M}H\right)^s}_{=\overline{b}_s}.
\end{align}

Since the series $\sum_{s=0}^{\infty}\overline{b}_s$ converges according to the ratio test and its summands do not depend on $a$, $h$ or $\Sigma$, the Taylor series converges absolutely and uniformly with respect to the considered values of these variables. Moreover, according to (\ref{eq:mvn_cdf_taylor_remainder}), we obtain:
\begin{align}
    \left|R_{k-1}\left(h\right)\right|
    \leq b_k\leq\overline{b}_k\xrightarrow[k\to\infty]{}0.
\end{align}

Hence, the remainder also tends to zero uniformly with respect to the considered values of $a$, $h$ and $\Sigma$.

This completes the proof of Assertion~\ref{item:mvn_cdf_analyticity}.

\subsection{Real analyticity of the derivatives of the MVN CDF}

First, let us establish real analyticity of the partial derivatives of the MVN CDF with respect to its arguments $x$. Consider an arbitrary $m$-dimensional vector of nonnegative integers $d=\left(d_1,\ldots,d_m\right)$ and introduce the following notation:
\begin{align}
    q&=\sum\limits_{i=1}^{m}d_i,\\
    G\left(x;\Sigma\right)
    &=\frac{\partial^qF\left(x;\Sigma\right)}
    {\prod\limits_{i=1}^{m}\partial x_i^{d_i}}.
\end{align}

Since, according to Assertion~\ref{item:mvn_cdf_smoothness}, the MVN CDF is infinitely continuously differentiable, the function $G\left(x;\Sigma\right)$ is also infinitely continuously differentiable and its derivatives of order $s$ with respect to $x$ are derivatives of $F\left(x;\Sigma\right)$ of order $s+q$.

Hence, applying inequality (\ref{eq:mvn_cdf_multigrad_upperbound}) and using the same arguments as in the previous subsection, for any $a,h\in\mathbb{R}^m$ we obtain:
\begin{align}
    &\sum\limits_{s=0}^{\infty}\frac{1}{s!}
    \sum\limits_{i_1=1}^{m}\cdots
    \sum\limits_{i_s=1}^{m}
    \left|
    \left.\frac{\partial^sG\left(x;\Sigma\right)}
    {\prod\limits_{t=1}^{s}\partial x_{i_t}}\right|_{x=a}
    \prod\limits_{t=1}^{s}h_{i_t}
    \right|\leq\nonumber\\
    \leq &2^{m / 2}\left(m M\right)^q
    \sum\limits_{ s= 0}^{\infty}
    \frac{\sqrt{\left(s + q\right)!}}{s!}
    \left(mM\sum\limits_{i = 1}^{m}\left|h_i\right|\right)^{s}.
\end{align}

Here, as in (\ref{eq:mvn_cdf_taylor}), the term corresponding to $s=0$ is interpreted as the zeroth-order term of the Taylor series, which in the considered expression equals $\left|G\left(a;\Sigma\right)\right|$.

For brevity, denote the summands of the last series as follows:
\begin{align}
    c_s=
    2^{m/2}\left(mM\right)^q
    \frac{\sqrt{\left(s+q\right)!}}{s!}
    \left(mM\sum\limits_{i=1}^{m}\left|h_i\right|\right)^s.
\end{align}
For $h=0$, convergence of this series is obvious. For $h\ne 0$, convergence follows from the ratio test, since:
\begin{align}
    \lim\limits_{s\to\infty}\frac{c_{s+1}}{c_s}
    =
    \lim\limits_{s\to\infty}
    \frac{\sqrt{s+q+1}}{s+1}
    mM\sum\limits_{i=1}^{m}\left|h_i\right|=0.
\end{align}

Hence, the Taylor series of $G\left(x;\Sigma\right)$ converges absolutely. Moreover, applying Corollary~2.75 of \cite{Folland2024} and inequality (\ref{eq:mvn_cdf_multigrad_upperbound}), the absolute value of the remainder of the Taylor expansion of $G\left(x;\Sigma\right)$ of order $k-1$ does not exceed:
\begin{align}
    \frac{\sqrt{\left(k+q\right)!}2^{m/2}
    \left(mM\right)^{k+q}}{k!}
    \left(\sum\limits_{i=1}^{m}\left|h_i\right|\right)^k
    =c_k.
\end{align}

Since convergence of the series implies that $c_k\to 0$ as $k\to\infty$, the remainder tends to zero. Consequently, $G\left(x;\Sigma\right)$ coincides with its absolutely convergent Taylor series centered at any point $a\in\mathbb{R}^m$ on the whole space $\mathbb{R}^m$ and is, therefore, real analytic with respect to $x$.

Next, consider any $i,j\in\{1,\ldots,m\}$ such that $i\ne j$ and denote $A=\{i,j\}$ and $A^c=\{1,\ldots,m\}\setminus A$. According to the reduction formula of \citet{Plackett1954}, we obtain:
\begin{align}
    \frac{\partial F\left(x;\Sigma\right)}
    {\partial\Sigma_{ij}}
    &=
    \int\limits_{-\infty}^{x_{A^c}}
    f\left(\widetilde{x};\Sigma\right)du_{A^c}=
    \frac{\partial^2F\left(x;\Sigma\right)}
    {\partial x_i\partial x_j},
\end{align}
where $\widetilde{x}$ is obtained from $x$ by replacing its elements indexed by $A^c$ with the corresponding elements of $u_{A^c}$ and, for $m=2$, the integral is interpreted as the MVN PDF itself. Thus, equality (\ref{eq:mvn_cdf_plackett_identity}) holds. Since the function on the right-hand side of this equality is a partial derivative of the MVN CDF with respect to its arguments $x$, it is real analytic with respect to $x$ according to the results established above. Hence, the function on the left-hand side is also real analytic with respect to $x$. Therefore, we have established Assertion~\ref{item:mvn_cdf_derivative_analyticity} of Lemma~\ref{lemma:mvn_cdf_analytic}.

\section{Proof of Lemma~\ref{lemma:mvn_cdf_bounds}}\label{app:bounds}
Without loss of generality, suppose that the mean is zero, i.e., $\mu=\left(0, \ldots, 0\right)$. Otherwise, we may simply replace $x$ by $x - \mu$ and the same proof applies, since $\mu$ is held fixed when differentiating with respect to the elements of $\Sigma$. Throughout the proof, the vectors $x$ and $y$, as well as gradients with respect to them, are row vectors. For brevity, introduce the following notation:
\begin{align}
    p_{i}\left(x; \Sigma\right) &= \frac{\partial}{\partial x_{i}}\ln F\left(x; \Sigma\right), \label{eq:p_definition} \\
    q_{ij}\left(x; \Sigma\right) &= \frac{\partial}{\partial \Sigma_{ij}}\ln F\left(x; \Sigma\right) \label{eq:q_definition}.
\end{align}

Throughout the proof, differentiation with respect to an off-diagonal element $\Sigma_{ij}$ of the covariance matrix means simultaneous variation of $\Sigma_{ij}$ and $\Sigma_{ji}$, with all other distinct elements of $\Sigma$ held fixed. Moreover, since $F\left(x;\Sigma\right)>0$ for any $x\in\mathbb{R}^{m}$ and any positive definite covariance matrix $\Sigma$, Lemma~\ref{lemma:mvn_cdf_analytic} implies that $\ln F\left(x;\Sigma\right)$ is infinitely continuously differentiable with respect to $x$ and the distinct elements of $\Sigma$. Hence, the order of partial differentiation may be interchanged throughout the proof.

\subsection{Previously established bounds}

Inequalities (\ref{eq:gradbound}) and (\ref{eq:sigmabound}) follow from Theorems 1 and 4 of \cite{Potanin2026bounds}, respectively. To establish inequality (\ref{eq:hessbound}), we apply formula (5) of \citet{Manjunath2021}, letting the lower truncation points tend to $-\infty$. By the monotone convergence theorem, the moment-generating function of the MVN truncated from above at $x$ can be represented as follows:
\begin{align}
    G\left(t\right) = \mathbb{E}\left(e^{t X^{T}}\mid X\leq x\right) = \exp\left(\frac{1}{2} t \Sigma t^{T}\right)\frac{F\left(x - t\Sigma; \Sigma\right)}{F\left(x; \Sigma\right)},\qquad t\in\mathbb{R}^{m}.
\end{align}

Since the Hessian of the cumulant-generating function $\ln G\left(t\right)$ evaluated at zero equals the covariance matrix\footnote{For example, this property is stated in Section~2.4, page 47, of \citealp{Davison2003}.}, applying the chain rule yields:
\begin{align}
    \operatorname{Cov}\left(X^{T}\mid X\leq x\right)=\left.\nabla_t^{2}\ln G\left(t\right)\right|_{t=0}=\Sigma + \Sigma\nabla_x^{2}\ln F\left(x; \Sigma\right) \Sigma.
\end{align}

Notice that, according to Theorem~6 of \citet{Prekopa1973}, the MVN CDF is log-concave with respect to $x$, since in (\ref{eq:fixedregion}) the jointly log-concave function $f\left(u+x;\Sigma\right)$ is integrated over the convex set $\left\{u\in\mathbb{R}^{m}:u\leq0\right\}$. Using the positive semidefiniteness of the conditional covariance matrix and this log-concavity to establish the lower and upper bounds, respectively, we obtain:
\begin{align*}
    -\Sigma^{-1}\preceq\nabla_x^{2}\ln F\left(x;\Sigma\right)=\Sigma^{-1}\operatorname{Cov}\left(X^{T}\mid X\leq x\right)\Sigma^{-1}-\Sigma^{-1}\preceq0,
\end{align*}
where $\preceq$ denotes the Loewner order. Hence, taking into account the symmetry and negative semidefiniteness of the Hessian, we obtain:
\begin{align*}
    \left\|\nabla_x^{2}\ln F\left(x;\Sigma\right)\right\|_2=\lambda_{\max}\left(-\nabla_x^{2}\ln F\left(x;\Sigma\right)\right)\leq\lambda_{\max}\left(\Sigma^{-1}\right)=\left\|\Sigma^{-1}\right\|_2,
\end{align*}
where $\lambda_{\max}$ denotes the largest eigenvalue of a symmetric matrix. Thus, inequality \eqref{eq:hessbound} holds.

In particular, Theorem~1 of \cite{Potanin2026bounds} and inequality (\ref{eq:hessbound}) imply, respectively:
\begin{align}
    0<p_{i}\left(x;\Sigma\right)&\leq c_{i}\left(1 + \left\|x\right\|_{2}\right),\label{eq:knownbounds}\\
    \left\|\nabla_{x} p_{i}\left(x;\Sigma\right)\right\|_{2}&\leq\left\|\nabla_{x}^{2} \ln F\left(x; \Sigma\right)\right\|_{2}\leq\left\|\Sigma^{-1}\right\|_{2},\label{eq:gradpbound}
\end{align}
where $c_{i}$ depends only on $\Sigma$ and is defined in Theorem~1 of \citet{Potanin2026bounds}. Moreover, since $c_{i}\leq C_{m}\left(\Sigma\right)$ according to formula (6) of that paper, Theorem~3 therein implies that $c_{i}$ is uniformly bounded on any compact set of positive definite covariance matrices.

\subsection{Bounds on the mixed derivatives}

\subsubsection{Case 1: \texorpdfstring{$i\ne j$}{i differs from j}}
Following the notation of \cite{Potanin2026bounds}, define:
\begin{align}\label{eq:conditionalparameters}
 B_{i} &= \frac{\Sigma_{-i, i}}{\Sigma_{ii}}, \\
 \Sigma_{c}^{(i)} &= \Sigma_{-i,-i}-\frac{\Sigma_{-i, i}\Sigma_{i, -i}}{\Sigma_{ii}}, \\
 y &= x_{-i}-x_iB_i^T,  \\
 l &= j - \mathbb{I}\left(j > i\right),
\end{align}
where $-i$ denotes the deletion of the $i$-th element, row or column, as appropriate. In particular, $\Sigma_c^{(i)}$ is the positive definite covariance matrix of $X_{-i}$ conditional on $X_i=x_i$. The formula for the derivative of the MVN CDF with respect to $x_i$ may be written as follows\footnote{See formula (1) of \citealp{Potanin2026bounds}, multiplied by the MVN CDF.}:
\begin{align}\label{eq:conditionalderivative}
 \frac{\partial F\left(x;\Sigma\right)}{\partial x_i}
 =f\left(x_i;\Sigma_{ii}\right)F\left(y;\Sigma_c^{(i)}\right),
\end{align}
where $f\left(x_i;\Sigma_{ii}\right)$ is the univariate marginal density, i.e., the density of $X_{i}$.

Since $i\ne j$, neither $f\left(x_{i}; \Sigma_{ii}\right)$ nor $\Sigma_c^{(i)}$ depends on $x_{j}$. Hence, using the reduction formula of \citet{Plackett1954}, we obtain:
\begin{align}\label{eq:factorization}
 q_{ij}\left(x; \Sigma\right)
 &=\frac{1}{F\left(x;\Sigma\right)}\frac{\partial F\left(x; \Sigma\right)}{\partial\Sigma_{ij}}=\nonumber\\
 &=\underbrace{\frac{1}{F\left(x; \Sigma\right)}\frac{\partial^{2} F\left(x;\Sigma\right)}{\partial x_j\partial x_i}}_{\text{Plackett's reduction formula}}=\nonumber\\
 &=\underbrace{\frac{1}{F\left(x;\Sigma\right)}\frac{\partial}{\partial x_j}\left[f\left(x_{i};\Sigma_{ii}\right)F\left(y;\Sigma_c^{(i)}\right)\right]}_{\text{Formula \eqref{eq:conditionalderivative}}}=\nonumber\\
 &=\frac{f\left(x_{i};\Sigma_{ii}\right)}{F\left(x;\Sigma\right)}
 \underbrace{\sum\limits_{a = 1}^{m - 1}\frac{\partial F\left(y;\Sigma_c^{(i)}\right)}{\partial y_{a}}\frac{\partial y_{a}}{\partial x_{j}}}_{\text{Chain rule}}=\nonumber\\
 &=\frac{f\left(x_i;\Sigma_{ii}\right)}{F\left(x; \Sigma\right)}
 \underbrace{\frac{\partial F\left(y;\Sigma_c^{(i)}\right)}{\partial y_{l}}}_{\partial y_{a}/\partial x_{j} = \mathbb{I}\left(a = l\right)}=\nonumber\\
 &=\underbrace{\frac{f\left(x_i;\Sigma_{ii}\right)F\left(y;\Sigma_c^{(i)}\right)}{F\left(x; \Sigma\right)}}_{p_i\left(x; \Sigma\right)}
 \underbrace{\frac{\partial\ln F\left(y; \Sigma_c^{(i)}\right)}{\partial y_l}}_{p_l\left(y;\Sigma_c^{(i)}\right)}.
\end{align}

Using the triangle inequality and taking into account that $y$ is a linear function of $x$ according to (\ref{eq:conditionalparameters}), we obtain the following bounds on $y$ and its partial derivatives:
\begin{align}\label{eq:ybound}
 \left\|y\right\|_2&\leq\left\|x_{-i}\right\|_2+\left|x_i\right|\left\|B_i\right\|_2\leq\left(1+\left\|B_i\right\|_2\right)\left\|x\right\|_2,\\
 \left\|\frac{\partial y}{\partial x_k}\right\|_2&\leq 1+\left\|B_i\right\|_2.\label{eq:dybound}
\end{align}

Hence, applying inequality \eqref{eq:gradbound}, we obtain:
\begin{align}\label{eq:conditionalgradientbound}
 \left|p_{l}\left(y;\Sigma_c^{(i)}\right)\right|
 &\leq C_{m-1}\left(\Sigma_c^{(i)}\right)\left(1+\left\|y\right\|_2\right)\leq\nonumber\\
 &\leq C_{m-1}\left(\Sigma_c^{(i)}\right)\left(1+\underbrace{\left(1+\left\|B_i\right\|_2\right)\left\|x\right\|_2}_{\text{Inequality \eqref{eq:ybound}}}\right)\leq\nonumber\\
 &\leq C_{m-1}\left(\Sigma_c^{(i)}\right)\left(1+\left\|B_i\right\|_2\right)\left(1+\left\|x\right\|_2\right).
\end{align}

Moreover, we have:
\begin{align}\label{eq:conditionalhessianbound}
 \left|\frac{\partial}{\partial x_k}p_l\left(y;\Sigma_c^{(i)}\right)\right|
 &=\underbrace{\left|\nabla_y p_l\left(y;\Sigma_c^{(i)}\right)\frac{\partial y^T}{\partial x_k}\right|}_{\text{Chain rule}}\leq\nonumber\\
 &\leq\underbrace{\left\|\nabla_y p_l\left(y;\Sigma_c^{(i)}\right)\right\|_2\left\|\frac{\partial y}{\partial x_k}\right\|_2}_{\text{Cauchy--Schwarz inequality}}\leq\nonumber\\
 &\leq\underbrace{\left\|\left(\Sigma_c^{(i)}\right)^{-1}\right\|_2}_{\text{Inequality \eqref{eq:gradpbound}}}
 \underbrace{\left(1+\left\|B_i\right\|_2\right)}_{\text{Inequality \eqref{eq:dybound}}}.
\end{align}

For brevity, introduce the following notation:
\begin{align}\label{eq:mixed_case1_A_definition}
A_i\left(\Sigma\right)=\left(1+\left\|B_i\right\|_2\right)\left(\left\|\Sigma^{-1}\right\|_2 C_{m-1}\left(\Sigma_c^{(i)}\right)+c_i\left\|\left(\Sigma_c^{(i)}\right)^{-1}\right\|_2\right).
\end{align}

Differentiating both sides of \eqref{eq:factorization} with respect to $x_{k}$, we obtain:
\begin{align}\label{eq:offdiagmixed}
 \left|\frac{\partial^{2}\ln F\left(x; \Sigma\right)}{\partial x_k\partial\Sigma_{ij}}\right|&=\underbrace{\left|\frac{\partial p_{i}\left(x;\Sigma\right)}{\partial x_k}p_l\left(y; \Sigma_c^{(i)}\right)
 +p_{i}\left(x; \Sigma\right)\frac{\partial p_{l}\left(y; \Sigma_c^{(i)}\right)}{\partial x_{k}}\right|}_{\text{Product rule}}\leq\nonumber\\
 &\leq  \underbrace{\left|\frac{\partial p_i\left(x;\Sigma\right)}{\partial x_{k}}\right|\left|p_{l}\left(y; \Sigma_c^{(i)}\right)\right|
 +\left|p_{i}\left(x; \Sigma\right)\right|\left|\frac{\partial p_{l}\left(y; \Sigma_c^{(i)}\right)}{\partial x_k}\right|}_{\text{Triangle inequality}}\leq\nonumber\\
 &\leq\underbrace{\left\|\Sigma^{-1}\right\|_{2}}_{\text{Inequality \eqref{eq:gradpbound}}}
 \underbrace{C_{m - 1}\left(\Sigma_c^{(i)}\right)
 \left(1 + \left\|B_i\right\|_{2}\right)\left(1 + \left\|x\right\|_{2}\right)}_{\text{Inequality \eqref{eq:conditionalgradientbound}}}+\nonumber\\
 &+\underbrace{c_{i}\left(1 + \left\|x\right\|_{2}\right)}_{\text{Inequality \eqref{eq:knownbounds}}}
\underbrace{\left\|\left(\Sigma_c^{(i)}\right)^{-1}\right\|_{2}\left(1 + \left\|B_{i}\right\|_{2}\right)}_{\text{Inequality \eqref{eq:conditionalhessianbound}}} = \nonumber\\
 &=\underbrace{A_i\left(\Sigma\right)}_{\text{Definition \eqref{eq:mixed_case1_A_definition}}}\left(1 + \left\|x\right\|_{2}\right).
\end{align}

Therefore, we may set $\breve C_m^{(i,j,k)}\left(\Sigma\right)=A_i\left(\Sigma\right)$ when $i\ne j$.

\subsubsection{Case 2: \texorpdfstring{$i=j$}{i = j}}

Consider the formula\footnote{This formula follows by dividing formula (71) of \citealp[Section~5.6]{mnorm} by $F\left(x;\Sigma\right)$, taking into account that $\mu=0$.} for the derivative of the log-CDF with respect to the variance $\Sigma_{ii}$:
\begin{align}\label{eq:diagq}
 q_{ii}\left(x; \Sigma\right)=\frac{\partial\ln F\left(x; \Sigma\right)}{\partial\Sigma_{ii}}=-\frac{1}{2\Sigma_{ii}}\left(x_ip_i\left(x; \Sigma\right) + \sum\limits_{a\ne i}\Sigma_{ia}q_{ia}\left(x; \Sigma\right)\right),
\end{align}
where $p_{i}\left(x; \Sigma\right)$ and $q_{ia}\left(x;\Sigma\right)$ are defined in \eqref{eq:p_definition} and \eqref{eq:q_definition}, respectively.

Differentiating both sides of \eqref{eq:diagq} with respect to $x_k$ and taking into account that $\mathbb{I}\left(i=k\right)\leq 1$ and $\left|x_i\right|\leq\left\|x\right\|_2\leq 1+\left\|x\right\|_2$, we obtain:
\begin{align}\label{eq:diagmixed}
 &\left|\frac{\partial^2\ln F\left(x; \Sigma\right)}{\partial x_k\partial\Sigma_{ii}}\right|
 =\underbrace{\left|\frac{\partial q_{ii}\left(x; \Sigma\right)}{\partial x_{k}}\right|}_{\text{Definition \eqref{eq:q_definition}}}=\nonumber\\
 =&\frac{1}{2\Sigma_{ii}}\underbrace{\left|\begin{aligned}
 &\mathbb{I}\left(i=k\right)p_i\left(x;\Sigma\right)+x_i\frac{\partial p_i\left(x;\Sigma\right)}{\partial x_k}+\\
 +&\sum\limits_{a\ne i}\Sigma_{ia}\frac{\partial q_{ia}\left(x;\Sigma\right)}{\partial x_k}\end{aligned}\right|}_{\text{Product rule}}\leq\nonumber\\
 \leq&\frac{1}{2\Sigma_{ii}}\underbrace{\left[\begin{aligned}
&\mathbb{I}\left(i=k\right)\left|p_i\left(x;\Sigma\right)\right|+\left|x_i\right|\left|\frac{\partial p_i\left(x;\Sigma\right)}{\partial x_k}\right|+\\
 +&\sum\limits_{a\ne i}\left|\Sigma_{ia}\right|\left|\frac{\partial q_{ia}\left(x; \Sigma\right)}{\partial x_k}\right|
 \end{aligned}\right]}_{\text{Triangle inequality}}\leq\nonumber\\
 \leq&\frac{1}{2\Sigma_{ii}}\left(
 \underbrace{c_i}_{\text{Inequality \eqref{eq:knownbounds}}}
 +\underbrace{\left\|\Sigma^{-1}\right\|_2}_{\text{Inequality \eqref{eq:gradpbound}}}
 +\sum\limits_{a\ne i}\left|\Sigma_{ia}\right|\underbrace{\breve C_m^{(i,a,k)}\left(\Sigma\right)}_{\text{Inequality \eqref{eq:offdiagmixed}}}
 \right)\left(1+\left\|x\right\|_2\right)=\nonumber\\
 =&\underbrace{\frac{1}{2\Sigma_{ii}}\left(c_i+\left\|\Sigma^{-1}\right\|_2+\sum\limits_{a\ne i}\left|\Sigma_{ia}\right|\breve C_m^{(i,a,k)}\left(\Sigma\right)\right)}_{\breve C_m^{(i,i,k)}\left(\Sigma\right)}\left(1+\left\|x\right\|_2\right).
\end{align}

For $m=1$, the sum over $a\ne i$ is empty and hence equals zero. Thus, inequality \eqref{eq:mixedbound} holds for any $m\geq 1$ and all $i,j,k\in\left\{1,\ldots,m\right\}$.

\subsection{Bounds on the second derivatives with respect to the elements of the covariance matrix}

First, using the definition \eqref{eq:p_definition}, the interchangeability of partial derivatives and inequality \eqref{eq:mixedbound}, we obtain the following bound, which holds for any $m\geq 1$ and all $i,k,t\in\{1,\ldots,m\}$:
\begin{align}\label{eq:piscov}
 \left|\frac{\partial p_i\left(x;\Sigma\right)}{\partial\Sigma_{kt}}\right|
 &=\left|\frac{\partial^2\ln F\left(x;\Sigma\right)}{\partial x_i\partial\Sigma_{kt}}\right|\leq
 \breve C_m^{(k,t,i)}\left(\Sigma\right)\left(1+\left\|x\right\|_2\right).
\end{align}

\subsubsection{Case 1: \texorpdfstring{$i\ne j$}{i differs from j}}

Differentiating both sides of \eqref{eq:factorization} with respect to $\Sigma_{kt}$, we obtain:
\begin{align}\label{eq:sigmastart}
 \left|\frac{\partial^2\ln F\left(x;\Sigma\right)}{\partial\Sigma_{kt}\partial\Sigma_{ij}}\right| &=\underbrace{\left|\frac{\partial p_i\left(x;\Sigma\right)}{\partial\Sigma_{kt}}p_l\left(y;\Sigma_c^{(i)}\right)
 +p_i\left(x;\Sigma\right)\frac{\partial p_l\left(y;\Sigma_c^{(i)}\right)}{\partial\Sigma_{kt}}\right|}_{\text{Product rule}}\leq\nonumber\\
 &\leq\underbrace{\left|\frac{\partial p_i\left(x;\Sigma\right)}{\partial\Sigma_{kt}}\right|\left|p_l\left(y;\Sigma_c^{(i)}\right)\right|
 +\left|p_i\left(x;\Sigma\right)\right|\left|\frac{\partial p_l\left(y;\Sigma_c^{(i)}\right)}{\partial\Sigma_{kt}}\right|}_{\text{Triangle inequality}}.
\end{align}

To bound the last factor on the right-hand side of \eqref{eq:sigmastart}, we apply the chain rule:
\begin{align}\label{eq:chainconditional}
 \frac{\partial p_{l}\left(y;\Sigma_c^{(i)}\right)}{\partial\Sigma_{kt}}
 &=\underbrace{\nabla_{y} p_{l}\left(y; \Sigma_c^{(i)}\right)\frac{\partial y^T}{\partial\Sigma_{kt}}}_{\text{Dependence through }y} + \underbrace{\sum\limits_{a = 1}^{m - 1}\sum\limits_{b = a}^{m - 1}\frac{\partial p_{l}\left(y; \Sigma_c^{(i)}\right)}{\partial\left(\Sigma_c^{(i)}\right)_{ab}}
 \frac{\partial \left(\Sigma_c^{(i)}\right)_{ab}}{\partial\Sigma_{kt}}}_{\text{Dependence through }\Sigma_c^{(i)}},
\end{align}
where the derivatives of $p_{l}\left(y; \Sigma_c^{(i)}\right)$ with respect to $y$ are calculated at fixed $\Sigma_c^{(i)}$ and vice versa, and each distinct element of the symmetric matrix $\Sigma_c^{(i)}$ is included only once.

Differentiating $y$ defined in \eqref{eq:conditionalparameters} with respect to $\Sigma_{kt}$, we obtain:
\begin{align}\label{eq:dycov}
 \left\|\frac{\partial y}{\partial\Sigma_{kt}}\right\|_2
 &=\left\|-x_i\frac{\partial B_{i}^{T}}{\partial\Sigma_{kt}}\right\|_{2}
 =\left|x_i\right|\left\|\frac{\partial B_{i}}{\partial\Sigma_{kt}}\right\|_{2} \leq\left\|\frac{\partial B_{i}}{\partial\Sigma_{kt}}\right\|_{2}
 \underbrace{\left(1 + \left\|x\right\|_{2}\right)}_{\left|x_{i}\right|\leq 1 + \left\|x\right\|_{2}}.
\end{align}

Hence, the first term on the right-hand side of \eqref{eq:chainconditional} can be bounded as follows:
\begin{align}\label{eq:chainfirst}
 \left|\nabla_y p_l\left(y;\Sigma_c^{(i)}\right)\frac{\partial y^T}{\partial\Sigma_{kt}}\right|
 &\leq\underbrace{\left\|\nabla_y p_l\left(y;\Sigma_c^{(i)}\right)\right\|_2
 \left\|\frac{\partial y}{\partial\Sigma_{kt}}\right\|_2}_{\text{Cauchy--Schwarz inequality}}\leq\nonumber\\
 &\leq\underbrace{\left\|\left(\Sigma_c^{(i)}\right)^{-1}\right\|_2}_{\text{Inequality \eqref{eq:gradpbound}}}
 \underbrace{\left\|\frac{\partial B_i}{\partial\Sigma_{kt}}\right\|_2\left(1+\left\|x\right\|_2\right)}_{\text{Inequality \eqref{eq:dycov}}}.
\end{align}

The second term on the right-hand side of \eqref{eq:chainconditional} can be bounded as follows:
\begin{align}\label{eq:chainsecond}
 &\left|\sum\limits_{a=1}^{m-1}\sum\limits_{b=a}^{m - 1}\frac{\partial p_{l}\left(y;\Sigma_c^{(i)}\right)}{\partial\left(\Sigma_c^{(i)}\right)_{ab}}\frac{\partial\left(\Sigma_c^{(i)}\right)_{ab}}{\partial\Sigma_{kt}}\right|\leq\nonumber\\
 \leq&\underbrace{\sum\limits_{a = 1}^{m - 1}\sum\limits_{b=a}^{m-1}\left|\frac{\partial p_l\left(y;\Sigma_c^{(i)}\right)}{\partial\left(\Sigma_c^{(i)}\right)_{ab}}\right|\left|\frac{\partial\left(\Sigma_c^{(i)}\right)_{ab}}{\partial\Sigma_{kt}}\right|}_{\text{Triangle inequality}}\leq\nonumber\\
\leq&\sum\limits_{a=1}^{m-1}\sum\limits_{b=a}^{m-1}\underbrace{\breve C_{m - 1}^{(a, b, l)}\left(\Sigma_c^{(i)}\right)\left(1 + \left\|y\right\|_{2}\right)}_{\text{Inequality \eqref{eq:piscov}}}\left|\frac{\partial\left(\Sigma_c^{(i)}\right)_{ab}}{\partial\Sigma_{kt}}\right|\leq \nonumber \\
 \leq&\underbrace{\left(1+\left\|B_i\right\|_2\right)\left(1+\left\|x\right\|_2\right)}_{\text{Inequality \eqref{eq:ybound}}}\sum\limits_{a=1}^{m-1}\sum\limits_{b=a}^{m-1}\breve C_{m-1}^{(a,b,l)}\left(\Sigma_c^{(i)}\right)\left|\frac{\partial\left(\Sigma_c^{(i)}\right)_{ab}}{\partial\Sigma_{kt}}\right|.
\end{align}

For brevity, introduce the following notation:
\begin{align}\label{eq:D_definition}
 D_m^{(i, j, k, t)}\left(\Sigma\right)
 &=\left\|\left(\Sigma_c^{(i)}\right)^{-1}\right\|_{2}\left\|\frac{\partial B_{i}}{\partial\Sigma_{kt}}\right\|_2 + \nonumber \\
 &+\left(1 + \left\|B_{i}\right\|_{2}\right)\sum\limits_{a=1}^{m-1}\sum\limits_{b = a}^{m - 1}\breve C_{m-1}^{(a, b, l)}\left(\Sigma_c^{(i)}\right)\left|\frac{\partial\left(\Sigma_c^{(i)}\right)_{ab}}{\partial\Sigma_{kt}}\right|.
\end{align}

Applying the triangle inequality to the right-hand side of \eqref{eq:chainconditional}, we obtain:
\begin{align}\label{eq:conditionalcovbound}
 &\left|\frac{\partial p_{l}\left(y; \Sigma_c^{(i)}\right)}{\partial\Sigma_{kt}}\right|\leq\nonumber\\
 \leq&\underbrace{\left\|\left(\Sigma_c^{(i)}\right)^{-1}\right\|_2\left\|\frac{\partial B_{i}}{\partial\Sigma_{kt}}\right\|_{2}\left(1+\left\|x\right\|_2\right)}_{\text{Inequality \eqref{eq:chainfirst}}}+\nonumber\\
+&\underbrace{\left(1+\left\|B_i\right\|_{2}\right)\left(1+\left\|x\right\|_2\right)\sum\limits_{a=1}^{m-1}\sum\limits_{b=a}^{m-1}\breve C_{m-1}^{(a,b,l)}\left(\Sigma_c^{(i)}\right)\left|\frac{\partial\left(\Sigma_c^{(i)}\right)_{ab}}{\partial\Sigma_{kt}}\right|}_{\text{Inequality \eqref{eq:chainsecond}}}=\nonumber\\
 =&\underbrace{D_m^{(i, j, k, t)}\left(\Sigma\right)}_{\text{Definition \eqref{eq:D_definition}}}\left(1+\left\|x\right\|_2\right).
\end{align}

For brevity, introduce the following notation:
\begin{align}\label{eq:offdiagcov_constant}
 \breve C_m^{(i,j,k,t)}\left(\Sigma\right)
 &=\breve C_m^{(k,t,i)}\left(\Sigma\right)C_{m-1}\left(\Sigma_c^{(i)}\right)\left(1+\left\|B_i\right\|_2\right) + c_{i}D_m^{(i,j,k,t)}\left(\Sigma\right),
\end{align}
where $c_{i}$ is defined in Theorem~1 of \citet{Potanin2026bounds}.

Substituting the established bounds into the right-hand side of \eqref{eq:sigmastart}, we obtain:
\begin{align}\label{eq:offdiagcov}
 &\left|\frac{\partial^{2}\ln F\left(x; \Sigma\right)}{\partial\Sigma_{kt}\partial\Sigma_{ij}}\right|\leq\nonumber\\
 \leq&\underbrace{\breve C_{m}^{(k, t, i)}\left(\Sigma\right)\left(1 + \left\|x\right\|_{2}\right)}_{\text{Inequality \eqref{eq:piscov}}}
 \underbrace{C_{m - 1}\left(\Sigma_c^{(i)}\right)\left(1 + \left\|B_{i}\right\|_{2}\right)\left(1 + \left\|x\right\|_{2}\right)}_{\text{Inequality \eqref{eq:conditionalgradientbound}}}+\nonumber\\
 +&\underbrace{c_{i} \left(1 + \left\|x\right\|_{2}\right)}_{\text{Inequality \eqref{eq:knownbounds}}}
 \underbrace{D_m^{(i,j,k,t)}\left(\Sigma\right)\left(1+\left\|x\right\|_2\right)}_{\text{Inequality \eqref{eq:conditionalcovbound}}}=\nonumber\\
 &=\underbrace{\breve C_m^{(i,j,k,t)}\left(\Sigma\right)}_{\text{Definition \eqref{eq:offdiagcov_constant}}}\left(1+\left\|x\right\|_2\right)^2.
\end{align}

Notice that inequality \eqref{eq:offdiagcov} has been established for $i\ne j$ and arbitrary $k$ and $t$, including $k=t$. Since the order of partial differentiation may be interchanged, the case $i=j$ and $k\ne t$ also follows from \eqref{eq:offdiagcov} by setting $\breve C_m^{(i,i,k,t)}\left(\Sigma\right)=\breve C_m^{(k,t,i,i)}\left(\Sigma\right)$. Hence, it remains to consider the case $i=j$ and $k=t$.

\subsubsection{Case 2: \texorpdfstring{$i=j$ and $k=t$}{i = j and k = t}}

Differentiating both sides of \eqref{eq:diagq} with respect to $\Sigma_{kk}$ and taking into account that $\partial\Sigma_{ii}/\partial\Sigma_{kk}=\mathbb{I}\left(i=k\right)$ and $\partial\Sigma_{ia}/\partial\Sigma_{kk}=0$ for $a\ne i$, we obtain:
\begin{align}\label{eq:diagcovderivative}
 \frac{\partial q_{ii}\left(x; \Sigma\right)}{\partial\Sigma_{kk}}
 &=\underbrace{\frac{\mathbb{I}\left(i=k\right)}{2\Sigma_{ii}^{2}}\left(x_{i} p_{i}\left(x; \Sigma\right)+\sum\limits_{a\ne i}\Sigma_{ia}q_{ia}\left(x;\Sigma\right)\right)}_{-\mathbb{I}\left(i=k\right)q_{ii}\left(x; \Sigma\right)/\Sigma_{ii}\text{ according to \eqref{eq:diagq}}}-\nonumber\\
 &-\frac{1}{2\Sigma_{ii}}\left(x_{i}\frac{\partial p_{i}\left(x;\Sigma\right)}{\partial\Sigma_{kk}}+\sum\limits_{a\ne i}\Sigma_{ia}\frac{\partial q_{ia}\left(x; \Sigma\right)}{\partial\Sigma_{kk}}\right).
\end{align}

For brevity, introduce the following notation:
\begin{align}\label{eq:diagcov_constant}
 \breve C_m^{(i,i,k,k)}\left(\Sigma\right)&=\frac{1}{2\Sigma_{ii}}\left(2\breve C_m^{(i,i)}\left(\Sigma\right)+\breve C_m^{(k,k,i)}\left(\Sigma\right)+\sum\limits_{a\ne i}\left|\Sigma_{ia}\right|\breve C_m^{(i,a,k,k)}\left(\Sigma\right)\right).
\end{align}

Taking into account that $\mathbb{I}\left(i=k\right)\leq 1$ and $\left|x_i\right|\leq 1+\left\|x\right\|_2$, we obtain:
\begin{align}\label{eq:diagcov}
 \left|\frac{\partial^2\ln F\left(x;\Sigma\right)}{\partial\Sigma_{kk}\partial \Sigma_{ii}}\right|
 &=\underbrace{\left|\frac{\partial q_{ii}\left(x;\Sigma\right)}{\partial\Sigma_{kk}}\right|}_{\text{Definition \eqref{eq:q_definition}}}\leq\nonumber\\
 &\leq\frac{1}{2\Sigma_{ii}}\underbrace{\left[\begin{aligned}
 &2\left|q_{ii}\left(x; \Sigma\right)\right|+\left|x_{i}\right|\left|\frac{\partial p_{i}\left(x; \Sigma\right)}{\partial\Sigma_{kk}}\right| + \\
 &+\sum\limits_{a\ne i}\left|\Sigma_{ia}\right|\left|\frac{\partial q_{ia}\left(x;\Sigma\right)}{\partial\Sigma_{kk}}\right|
 \end{aligned}\right]}_{\text{Triangle inequality applied to \eqref{eq:diagcovderivative} and }\mathbb{I}\left(i=k\right)\leq 1}\leq\nonumber\\
 &\leq\frac{1}{2\Sigma_{ii}}\left(\underbrace{2\breve C_{m}^{(i,i)}\left(\Sigma\right)}_{\text{Inequality \eqref{eq:sigmabound}}}+\underbrace{\breve C_{m}^{(k,k,i)}\left(\Sigma\right)}_{\text{Inequality \eqref{eq:piscov}}} + \sum\limits_{a\ne i}\left|\Sigma_{ia}\right|\underbrace{\breve C_{m}^{(i,a,k,k)}\left(\Sigma\right)}_{\text{Inequality \eqref{eq:offdiagcov}}}\right)\times \nonumber \\
 &\times \left(1 + \left\|x\right\|_{2}\right)^{2} = \underbrace{\breve C_{m}^{(i, i, k, k)}\left(\Sigma\right)}_{\text{Definition \eqref{eq:diagcov_constant}}}\left(1+\left\|x\right\|_{2}\right)^{2}.
\end{align}

For $m = 1$, the sum over $a\ne i$ is empty and hence equals zero. Thus, inequality \eqref{eq:covbound} holds for any $m\geq 1$ and all $i,j,k,t\in\{1,\ldots,m\}$.

\subsection{Uniform boundedness of the constants}

Let $\Theta_m$ be an arbitrary compact set of positive definite covariance matrices of size $m\times m$. Recall that the constants $c_i$, $C_m\left(\Sigma\right)$ and $\breve C_m^{(i,j)}\left(\Sigma\right)$ appearing in inequalities \eqref{eq:knownbounds}, \eqref{eq:gradbound} and \eqref{eq:sigmabound}, respectively, are uniformly bounded on $\Theta_m$ according to Theorems~3 and~4 of \cite{Potanin2026bounds}, taking into account that $c_i\leq C_m\left(\Sigma\right)$ according to formula (6) of that paper.

Notice that the mappings $\Sigma\mapsto\left\|\Sigma^{-1}\right\|_{2}$, $\Sigma\mapsto 1 / \Sigma_{ii}$ and $\Sigma\mapsto\left|\Sigma_{ij}\right|$ are continuous on the set of positive definite covariance matrices. Hence, by the compactness of $\Theta_{m}$, the following quantities are uniformly bounded on $\Theta_{m}$:
\begin{align}
    \left\|\Sigma^{-1}\right\|_2,\qquad \frac{1}{\Sigma_{ii}},\qquad \left|\Sigma_{ij}\right|.
\end{align}
For $m\geq 2$, the mappings $\Sigma\mapsto B_i$ and $\Sigma\mapsto\Sigma_c^{(i)}$ are also continuous, as follows directly from their definitions in \eqref{eq:conditionalparameters}. Moreover, since $\Sigma_c^{(i)}$ is positive definite for any positive definite $\Sigma$, the set $\Theta_{m-1}^{(i)}=\left\{\Sigma_c^{(i)}:\Sigma\in\Theta_m\right\}$ is a compact set of positive definite covariance matrices of size $(m-1)\times(m-1)$. Consequently, the following quantities are uniformly bounded on $\Theta_m$:
\begin{align}
    \left\|B_i\right\|_2,\qquad \left\|\left(\Sigma_c^{(i)}\right)^{-1}\right\|_2,\qquad C_{m-1}\left(\Sigma_c^{(i)}\right).
\end{align}

For $m\geq 2$, taking into account the established uniform bounds and the definition \eqref{eq:mixed_case1_A_definition}, we conclude that $A_i\left(\Sigma\right)$ and, consequently, $\breve C_m^{(i,j,k)}\left(\Sigma\right)$ for $i\ne j$ are uniformly bounded on $\Theta_m$. The expression for $\breve C_m^{(i,i,k)}\left(\Sigma\right)$ in \eqref{eq:diagmixed} implies the same conclusion for $i=j$. For $m=1$, the uniform boundedness follows directly from \eqref{eq:diagmixed}, since the sum over $a\ne i$ is empty. Thus, the constants $\breve C_m^{(i,j,k)}\left(\Sigma\right)$ are uniformly bounded on any compact set of positive definite covariance matrices of any dimension.

Furthermore, for $m\geq 2$, the mappings $\Sigma\mapsto B_i$ and $\Sigma\mapsto\Sigma_c^{(i)}$ are continuously differentiable with respect to the distinct elements of $\Sigma$, as follows directly from their definitions in \eqref{eq:conditionalparameters} and the fact that $\Sigma_{ii}>0$. Hence, by the compactness of $\Theta_m$, the following quantities are uniformly bounded on $\Theta_m$:
\begin{align}
    \left\|\frac{\partial B_i}{\partial\Sigma_{kt}}\right\|_2,\qquad \left|\frac{\partial\left(\Sigma_c^{(i)}\right)_{ab}}{\partial\Sigma_{kt}}\right|.
\end{align}
Moreover, by the uniform boundedness of the constants in inequality \eqref{eq:mixedbound} established above and the compactness of $\Theta_{m-1}^{(i)}$, the constants $\breve C_{m-1}^{(a,b,l)}\left(\Sigma_c^{(i)}\right)$ are uniformly bounded on $\Theta_m$.

Therefore, for $m\geq 2$, according to definitions \eqref{eq:D_definition} and \eqref{eq:offdiagcov_constant}, the constants $D_m^{(i,j,k,t)}\left(\Sigma\right)$ and $\breve C_m^{(i,j,k,t)}\left(\Sigma\right)$ for $i\ne j$ are uniformly bounded on $\Theta_m$. The same conclusion holds for $i=j$ and $k\ne t$, since in this case $\breve C_m^{(i,i,k,t)}\left(\Sigma\right)=\breve C_m^{(k,t,i,i)}\left(\Sigma\right)$. Finally, for any $m\geq 1$, definition \eqref{eq:diagcov_constant} implies the uniform boundedness of $\breve C_m^{(i,i,k,k)}\left(\Sigma\right)$, since all the quantities appearing on its right-hand side are uniformly bounded on $\Theta_m$ and the sum over $a\ne i$ is empty for $m=1$.

Thus, all the constants appearing in the inequalities of the lemma are uniformly bounded on any compact set of positive definite covariance matrices of the corresponding dimension.

\subsection{Sharpness of the orders of growth}

Consider the bivariate normal distribution with zero
mean vector and the following covariance matrix:
\begin{align}
    \Sigma=
    \begin{bmatrix}
        1&\rho\\
        \rho&1
    \end{bmatrix}.
\end{align}
For brevity, denote:
\begin{align}
    F\left(x,y;\rho\right)
    &=\Phi_2\left(x,y;\Sigma\right),\\
    r\left(x\right)
    &=\frac{\phi_1\left(x;1\right)}
    {\Phi_1\left(x;1\right)}.
\end{align}

According to the reduction formula of \citet{Plackett1954}, the derivative of the bivariate normal CDF with respect to $\rho$ equals the corresponding PDF. Direct differentiation of the latter and independence at $\rho=0$ yield:
\begin{align}
    \left.
    \frac{\partial F\left(x,y;\rho\right)}
    {\partial\rho}
    \right|_{\rho=0}
    &=
    \phi_1\left(x;1\right)\phi_1\left(y;1\right),\\
    \left.
    \frac{\partial^2F\left(x,y;\rho\right)}
    {\partial\rho^2}
    \right|_{\rho=0}
    &=
    xy\phi_1\left(x;1\right)\phi_1\left(y;1\right).
\end{align}

Hence, we have:
\begin{align}
    \left.
    \frac{\partial^2\ln F\left(x,y;\rho\right)}
    {\partial x\partial\rho}
    \right|_{\rho=0}
    &=
    r'\left(x\right)r\left(y\right),\\
    \left.
    \frac{\partial^2\ln F\left(x,y;\rho\right)}
    {\partial\rho^2}
    \right|_{\rho=0}
    &=
    xy r\left(x\right)r\left(y\right)
    -r^2\left(x\right)r^2\left(y\right).
\end{align}

Integrating by parts twice, for $s>0$ we obtain:
\begin{align*}
    \Phi_1\left(-s;1\right)
    =\phi_1\left(s;1\right)\left(s^{-1}-s^{-3}\right)
    +3\int\limits_s^\infty u^{-4}\phi_1\left(u;1\right)du.
\end{align*}
Since the remainder does not exceed
$3s^{-4}\Phi_1\left(-s;1\right)\leq3s^{-5}\phi_1\left(s;1\right)$, we obtain:
\begin{align}
    r\left(-s\right)
    &=s+\frac{1}{s}+O\left(s^{-3}\right),\\
    r'\left(-s\right)
    &=-r\left(-s\right)
    \left(-s+r\left(-s\right)\right)
    =-1+O\left(s^{-2}\right)
\end{align}
as $s\to\infty$. Consequently, we have:
\begin{align}
    &\lim\limits_{s\to\infty}
    \frac{1}{s}
    \left.
    \frac{\partial^2\ln F\left(x,y;\rho\right)}
    {\partial x\partial\rho}
    \right|_{x=y=-s,\,\rho=0} =
    \lim\limits_{s\to\infty}
    \underbrace{r'\left(-s\right)}_{\to-1}
    \underbrace{\frac{r\left(-s\right)}{s}}_{\to1}
    =-1.
\end{align}

Similarly, we obtain:
\begin{align}
    &\lim\limits_{s\to\infty}
    \frac{1}{s^2}
    \left.
    \frac{\partial^2\ln F\left(x,y;\rho\right)}
    {\partial\rho^2}
    \right|_{x=y=-s,\,\rho=0}
    =
    \lim\limits_{s\to\infty}
    \underbrace{
        \frac{r^2\left(-s\right)}{s^2}
    }_{\to1}
    \underbrace{
        \left(s^2-r^2\left(-s\right)\right)
    }_{\to-2}
    =-2.
\end{align}
Since $\left\|\left(-s,-s\right)\right\|_2
=\sqrt{2}s$, the orders of growth in
(\ref{eq:mixedbound}) and (\ref{eq:covbound})
cannot in general be reduced.

\section{Proof of Lemma~\ref{lemma:gaussian_likelihood_bounds}}\label{app:gaussian_likelihood_bounds}

\subsection{Regularity properties and preliminary bounds}\label{app:gaussian_likelihood_preliminary}

First, let us establish Assertion~\ref{item:gaussian_likelihood_regularity}. Since covariance matrix $S\left(\theta\right)$ is positive definite for every $\theta\in\mathcal{D}$, the corresponding MVN CDF is strictly positive for every possible argument $x\in\mathbb{R}^m$. Moreover, according to Lemma~\ref{lemma:mvn_cdf_analytic}, the MVN CDF is infinitely continuously differentiable with respect to its arguments and the distinct elements of its covariance matrix. Taking into account representation (\ref{eq:gaussian_argument_representation}) and twice continuous differentiability of the elements of $A\left(\theta\right)$ and $a\left(\theta\right)$, the vector $x\left(\theta;w\right)$ and its first and second derivatives with respect to $\theta$ are jointly continuous with respect to parameters $\theta$ and realizations $w$. Consequently, taking into account twice continuous differentiability of the elements of $S\left(\theta\right)$ and applying the chain rule, we conclude that $L\left(\theta;w\right)$ and its first and second derivatives with respect to $\theta$ are jointly continuous with respect to $\theta$ and $w$. Moreover, since $L\left(\theta;w\right)>0$ for every $\theta\in\mathcal{D}$ and $w\in\mathbb{R}^{n_W}$ and the logarithm is infinitely continuously differentiable on $\left(0,\infty\right)$, applying the chain rule, we conclude that $\ln L\left(\theta;w\right)$ and its first and second derivatives with respect to $\theta$ are also jointly continuous with respect to $\theta$ and $w$. Thus, Assertion~\ref{item:gaussian_likelihood_regularity} holds.

Before establishing other assertions of the lemma, let us derive several auxiliary inequalities. Throughout the subsequent derivations, consider an arbitrary nonempty compact set $\mathcal{K}\subseteq\mathcal{D}$. For convenience, introduce the following notation:
\begin{align}
    \sigma\left(\theta\right)
    &=\operatorname{vech}\left(S\left(\theta\right)\right),\\
    G\left(x;\sigma\right)
    &=\ln\Phi_m\left(x;S\right),
\end{align}
where $\operatorname{vech}\left(S\right)$ denotes a column vector comprising the distinct elements of the symmetric matrix $S$ in an arbitrary but fixed order. Moreover, for every $k,t\in\{1,\ldots,n_\theta\}$, denote:
\begin{align}
    x_k^{(1)}\left(\theta;w\right)
    &=\frac{\partial x\left(\theta;w\right)}{\partial\theta_k},&
    x_{kt}^{(2)}\left(\theta;w\right)
    &=\frac{\partial^2 x\left(\theta;w\right)}
    {\partial\theta_k\partial\theta_t},\\
    \sigma_k^{(1)}\left(\theta\right)
    &=\frac{\partial\sigma\left(\theta\right)}{\partial\theta_k},&
    \sigma_{kt}^{(2)}\left(\theta\right)
    &=\frac{\partial^2\sigma\left(\theta\right)}
    {\partial\theta_k\partial\theta_t}.
\end{align}

Using (\ref{eq:gaussian_argument_representation}), we obtain:
\begin{align}
    \left[x_k^{(1)}\left(\theta;w\right)\right]^T
    &=\frac{\partial A\left(\theta\right)}{\partial\theta_k}w^T
    +\frac{\partial a\left(\theta\right)}{\partial\theta_k},\\
    \left[x_{kt}^{(2)}\left(\theta;w\right)\right]^T
    &=\frac{\partial^2 A\left(\theta\right)}
    {\partial\theta_k\partial\theta_t}w^T
    +\frac{\partial^2 a\left(\theta\right)}
    {\partial\theta_k\partial\theta_t}.
\end{align}
Since the elements of $A\left(\theta\right)$ and $a\left(\theta\right)$ and their first and second derivatives with respect to $\theta$ are continuous on the compact set $\mathcal{K}$, the corresponding norms are uniformly bounded on $\mathcal{K}$. Hence, applying the triangle inequality and taking into account (\ref{eq:gaussian_argument_representation}), we obtain:
\begin{align}
    1+\left\|x\left(\theta;w\right)\right\|_2
    &\leq 1+\left\|A\left(\theta\right)\right\|_2
    \left\|w\right\|_2+\left\|a\left(\theta\right)\right\|_2\leq\nonumber\\
    &\leq\underbrace{\left(1+\left\|A\left(\theta\right)\right\|_2
    +\left\|a\left(\theta\right)\right\|_2\right)}
    _{=C_x^{(0)}\left(\theta\right)}
    \left(1+\left\|w\right\|_2\right),
    \label{eq:gaussian_index_bound}\\
    \left\|x_k^{(1)}\left(\theta;w\right)\right\|_2
    &\leq\left\|\frac{\partial A\left(\theta\right)}
    {\partial\theta_k}\right\|_2\left\|w\right\|_2
    +\left\|\frac{\partial a\left(\theta\right)}
    {\partial\theta_k}\right\|_2\leq\nonumber\\
    &\leq\underbrace{\left(
    \left\|\frac{\partial A\left(\theta\right)}
    {\partial\theta_k}\right\|_2
    +\left\|\frac{\partial a\left(\theta\right)}
    {\partial\theta_k}\right\|_2\right)}
    _{=C_{x,k}^{(1)}\left(\theta\right)}
    \left(1+\left\|w\right\|_2\right),
    \label{eq:gaussian_index_first_derivative_bound}\\
    \left\|x_{kt}^{(2)}\left(\theta;w\right)\right\|_2
    &\leq\left\|\frac{\partial^2 A\left(\theta\right)}
    {\partial\theta_k\partial\theta_t}\right\|_2
    \left\|w\right\|_2
    +\left\|\frac{\partial^2 a\left(\theta\right)}
    {\partial\theta_k\partial\theta_t}\right\|_2\leq\nonumber\\
    &\leq\underbrace{\left(
    \left\|\frac{\partial^2 A\left(\theta\right)}
    {\partial\theta_k\partial\theta_t}\right\|_2
    +\left\|\frac{\partial^2 a\left(\theta\right)}
    {\partial\theta_k\partial\theta_t}\right\|_2\right)}
    _{=C_{x,kt}^{(2)}\left(\theta\right)}
    \left(1+\left\|w\right\|_2\right).
    \label{eq:gaussian_index_second_derivative_bound}
\end{align}

Since the functions $C_x^{(0)}\left(\theta\right)$, $C_{x,k}^{(1)}\left(\theta\right)$ and $C_{x,kt}^{(2)}\left(\theta\right)$ are continuous on the compact set $\mathcal{K}$, each of them attains its maximum on this set. Hence, the following constant is finite:
\begin{align}\label{eq:gaussian_index_bound_constant}
    C_x=\max\limits_{\theta\in\mathcal{K}}
    \max\left\{
    C_x^{(0)}\left(\theta\right),
    \max\limits_{1\leq k\leq n_\theta}C_{x,k}^{(1)}\left(\theta\right),
    \max\limits_{1\leq k,t\leq n_\theta}C_{x,kt}^{(2)}\left(\theta\right)
    \right\}<\infty.
\end{align}

Consequently, applying the upper bound $C_x$ established in (\ref{eq:gaussian_index_bound_constant}) to inequalities (\ref{eq:gaussian_index_bound})--(\ref{eq:gaussian_index_second_derivative_bound}), for every $w\in\mathbb{R}^{n_W}$ and $k,t\in\{1,\ldots,n_\theta\}$ we obtain:
\begin{align}\label{eq:gaussian_index_derivative_bounds}
    \max\limits_{\theta\in\mathcal{K}}
    \max\left\{
    1+\left\|x\left(\theta;w\right)\right\|_2,
    \left\|x_k^{(1)}\left(\theta;w\right)\right\|_2,
    \left\|x_{kt}^{(2)}\left(\theta;w\right)\right\|_2
    \right\}
    \leq C_x\left(1+\left\|w\right\|_2\right).
\end{align}

Similarly, since the elements of $S\left(\theta\right)$ are twice continuously differentiable with respect to $\theta$, the functions $\left\|\sigma_k^{(1)}\left(\theta\right)\right\|_2$ and $\left\|\sigma_{kt}^{(2)}\left(\theta\right)\right\|_2$ are continuous on the compact set $\mathcal{K}$ and, therefore, attain their maxima on this set. Hence, the following constant is finite:
\begin{align}\label{eq:gaussian_covariance_bound_constant}
    C_S=\max\limits_{\theta\in\mathcal{K}}
    \max\left\{
    \max\limits_{1\leq k\leq n_\theta}
    \left\|\sigma_k^{(1)}\left(\theta\right)\right\|_2,
    \max\limits_{1\leq k,t\leq n_\theta}
    \left\|\sigma_{kt}^{(2)}\left(\theta\right)\right\|_2
    \right\}<\infty.
\end{align}

Hence, for every $k,t\in\{1,\ldots,n_\theta\}$ we obtain:
\begin{align}\label{eq:gaussian_covariance_derivative_bounds}
    \max\limits_{\theta\in\mathcal{K}}
    \max\left\{
    \left\|\sigma_k^{(1)}\left(\theta\right)\right\|_2,
    \left\|\sigma_{kt}^{(2)}\left(\theta\right)\right\|_2
    \right\}
    \leq C_S.
\end{align}

Notice that the constants $C_x$ and $C_S$ do not depend on $\theta$, $w$, $k$ or $t$. Moreover, since $S\left(\theta\right)$ is a continuous function of $\theta$, the following set is compact as the continuous image of a compact set:
\begin{align}
    \mathcal{S}=\left\{S\left(\theta\right):\theta\in\mathcal{K}\right\}.
\end{align}

Since $\mathcal{S}$ is a compact set of positive definite covariance matrices, the constants appearing in inequalities (\ref{eq:gradbound})--(\ref{eq:covbound}) of Lemma~\ref{lemma:mvn_cdf_bounds} are uniformly bounded on $\mathcal{S}$. Moreover, due to continuity of matrix inversion and the spectral norm, $\left\|S^{-1}\right\|_2$ attains its maximum on $\mathcal{S}$.

Denote by $n_\sigma=m\left(m+1\right)/2$ the dimension of $\sigma$. Throughout the remaining part of the proof, $\nabla_x G\left(x;\sigma\right)$ and $\nabla_\sigma G\left(x;\sigma\right)$ are column vectors, whereas the $\left(j,s\right)$-th element of $\nabla_{x,\sigma}^2 G\left(x;\sigma\right)$ is the mixed derivative of $G\left(x;\sigma\right)$ with respect to $x_j$ and $\sigma_s$.

Taking into account that the Euclidean norm of a vector does not exceed its $L_1$ norm, according to (\ref{eq:gradbound}) for every $x\in\mathbb{R}^m$ and $S\in\mathcal{S}$ we obtain:
\begin{align}\label{eq:gaussian_bound_x}
    \left\|\nabla_x G\left(x;\sigma\right)\right\|_2
    &\leq\left\|\nabla_x G\left(x;\sigma\right)\right\|_1\leq C_m\left(S\right)\left(1+\left\|x\right\|_2\right)\leq\underbrace{\sup\limits_{S\in\mathcal{S}}C_m\left(S\right)}
    _{=c_1<\infty}\left(1+\left\|x\right\|_2\right).
\end{align}
Similarly, according to (\ref{eq:sigmabound}), taking into account the definition of the Euclidean norm, we obtain:
\begin{align}\label{eq:gaussian_bound_sigma}
    \left\|\nabla_\sigma G\left(x;\sigma\right)\right\|_2
    &\leq\sqrt{n_\sigma}
    \max\limits_{1\leq i,j\leq m}
    \left|\frac{\partial\ln\Phi_m\left(x;S\right)}
    {\partial S_{ij}}\right|\leq\nonumber\\
    &\leq\underbrace{\sqrt{n_\sigma}
    \sup\limits_{S\in\mathcal{S}}
    \max\limits_{1\leq i,j\leq m}
    \breve{C}_m^{(i,j)}\left(S\right)}
    _{=c_2<\infty}
    \left(1+\left\|x\right\|_2\right)^2.
\end{align}
Moreover, according to (\ref{eq:hessbound}), we obtain:
\begin{align}\label{eq:gaussian_bound_xx}
    \left\|\nabla_x^2 G\left(x;\sigma\right)\right\|_2
    \leq\left\|S^{-1}\right\|_2
    \leq\underbrace{\max\limits_{S\in\mathcal{S}}
    \left\|S^{-1}\right\|_2}_{=c_3<\infty}.
\end{align}
Taking into account that the spectral norm of a matrix does not exceed its Frobenius norm, according to (\ref{eq:mixedbound}) we obtain:
\begin{align}\label{eq:gaussian_bound_xsigma}
    \left\|\nabla_{x,\sigma}^2 G\left(x;\sigma\right)\right\|_2
    &\leq\left\|\nabla_{x,\sigma}^2 G\left(x;\sigma\right)\right\|_F\leq\nonumber\\
    &\leq\sqrt{mn_\sigma}
    \max\limits_{1\leq i,j,k\leq m}
    \left|\frac{\partial^2\ln\Phi_m\left(x;S\right)}
    {\partial x_k\partial S_{ij}}\right|\leq\nonumber\\
    &\leq\underbrace{\sqrt{mn_\sigma}
    \sup\limits_{S\in\mathcal{S}}
    \max\limits_{1\leq i,j,k\leq m}
    \breve{C}_m^{(i,j,k)}\left(S\right)}
    _{=c_4<\infty}
    \left(1+\left\|x\right\|_2\right).
\end{align}
Finally, similarly to (\ref{eq:gaussian_bound_xsigma}), according to (\ref{eq:covbound}) we obtain:
\begin{align}\label{eq:gaussian_bound_sigmasigma}
    \left\|\nabla_\sigma^2 G\left(x;\sigma\right)\right\|_2
    &\leq\left\|\nabla_\sigma^2 G\left(x;\sigma\right)\right\|_F\leq\nonumber\\
    &\leq n_\sigma
    \max\limits_{1\leq i,j,k,t\leq m}
    \left|\frac{\partial^2\ln\Phi_m\left(x;S\right)}
    {\partial S_{ij}\partial S_{kt}}\right|\leq\nonumber\\
    &\leq\underbrace{n_\sigma
    \sup\limits_{S\in\mathcal{S}}
    \max\limits_{1\leq i,j,k,t\leq m}
    \breve{C}_m^{(i,j,k,t)}\left(S\right)}
    _{=c_5<\infty}
    \left(1+\left\|x\right\|_2\right)^2.
\end{align}

Notice that the constants $c_1,\ldots,c_5$ do not depend on $x$ or $S\in\mathcal{S}$. Below, we combine inequalities (\ref{eq:gaussian_bound_x})--(\ref{eq:gaussian_bound_sigmasigma}) with inequalities (\ref{eq:gaussian_index_derivative_bounds}) and (\ref{eq:gaussian_covariance_derivative_bounds}) to derive upper bounds on the derivatives of $\ln L\left(\theta;w\right)$ with respect to $\theta$.

\subsection{An upper bound on the gradient of the log-likelihood}\label{app:gaussian_likelihood_gradient}

Below, for brevity, we omit the dependence of $x$, $\sigma$ and their derivatives on $\theta$ and $w$ whenever this does not lead to ambiguity. Using the chain rule, we obtain:
\begin{align}\label{eq:gaussian_likelihood_gradient}
    \frac{\partial\ln L\left(\theta;w\right)}{\partial\theta_k}
    &=x_k^{(1)}\nabla_x G\left(x;\sigma\right)
    +\left[\sigma_k^{(1)}\right]^T
    \nabla_\sigma G\left(x;\sigma\right).
\end{align}

Hence, applying the triangle and Cauchy--Schwarz inequalities, for every $\theta\in\mathcal{K}$ we obtain:
\begin{align}
    \left|\frac{\partial\ln L\left(\theta;w\right)}
    {\partial\theta_k}\right|&\leq \left\|x_k^{(1)}\right\|_2
    \underbrace{\left\|\nabla_x G\left(x;\sigma\right)\right\|_2}
    _{\substack{\leq c_1\left(1+\left\|x\right\|_2\right)\\
    \text{by }(\ref{eq:gaussian_bound_x})}}
    +\left\|\sigma_k^{(1)}\right\|_2
    \underbrace{\left\|\nabla_\sigma G\left(x;\sigma\right)\right\|_2}
    _{\substack{\leq c_2\left(1+\left\|x\right\|_2\right)^2\\
    \text{by }(\ref{eq:gaussian_bound_sigma})}}\leq\nonumber\\
    &\leq c_1
    \underbrace{\left\|x_k^{(1)}\right\|_2}
    _{\substack{\leq C_x\left(1+\left\|w\right\|_2\right)\\
    \text{by }(\ref{eq:gaussian_index_derivative_bounds})}}
    \underbrace{\left(1+\left\|x\right\|_2\right)}
    _{\substack{\leq C_x\left(1+\left\|w\right\|_2\right)\\
    \text{by }(\ref{eq:gaussian_index_derivative_bounds})}}+\nonumber\\
    &+ c_2
    \underbrace{\left\|\sigma_k^{(1)}\right\|_2}
    _{\substack{\leq C_S\\
    \text{by }(\ref{eq:gaussian_covariance_derivative_bounds})}}
    \underbrace{\left(1+\left\|x\right\|_2\right)^2}
    _{\substack{\leq C_x^2\left(1+\left\|w\right\|_2\right)^2\\
    \text{by }(\ref{eq:gaussian_index_derivative_bounds})}}\leq\nonumber\\
    &\leq \underbrace{C_x^2\left(c_1+c_2C_S\right)}_{=\bar{C}_1}
    \underbrace{\left(1+\left\|w\right\|_2\right)^2}
    _{\leq 2\left(1+\left\|w\right\|_2^2\right)}\leq\nonumber\\
    &\leq 2\bar{C}_1\left(1+\left\|w\right\|_2^2\right).
\end{align}

Since this inequality holds for every $\theta\in\mathcal{K}$ and $k\in\{1,\ldots,n_\theta\}$, we obtain:
\begin{align}
    &\sup\limits_{\theta\in\mathcal{K}}
    \left\|\nabla_\theta\ln L\left(\theta;w\right)\right\|_2
    =\sup\limits_{\theta\in\mathcal{K}}
    \sqrt{\sum\limits_{k=1}^{n_\theta}
    \underbrace{\left(
    \frac{\partial\ln L\left(\theta;w\right)}{\partial\theta_k}
    \right)^2}
    _{\leq 4\bar{C}_1^2\left(1+\left\|w\right\|_2^2\right)^2}}
    \leq \underbrace{\max\left\{1,2\sqrt{n_\theta}\bar{C}_1\right\}}_{=C_1}
    \left(1+\left\|w\right\|_2^2\right).
\end{align}

Notice that $C_1$ is a finite positive constant not depending on $w$. Consequently, inequality (\ref{eq:gaussian_likelihood_gradient_bound}) is satisfied.

\subsection{An upper bound on the Hessian of the log-likelihood}\label{app:gaussian_likelihood_hessian}

Differentiating (\ref{eq:gaussian_likelihood_gradient}) with respect to $\theta_t$ and applying the product and chain rules, we obtain:
\begin{align}\label{eq:gaussian_likelihood_hessian}
    \frac{\partial^2\ln L\left(\theta;w\right)}
    {\partial\theta_k\partial\theta_t}&=\underbrace{\frac{\partial x_k^{(1)}}{\partial\theta_t}}
    _{=x_{kt}^{(2)}}
    \nabla_xG\left(x;\sigma\right)
    +x_k^{(1)}
    \frac{\partial\nabla_xG\left(x;\sigma\right)}{\partial\theta_t}+\nonumber\\
    &+\underbrace{\frac{\partial\left[\sigma_k^{(1)}\right]^T}
    {\partial\theta_t}}_{=\left[\sigma_{kt}^{(2)}\right]^T}
    \nabla_\sigma G\left(x;\sigma\right)
    +\left[\sigma_k^{(1)}\right]^T
    \frac{\partial\nabla_\sigma G\left(x;\sigma\right)}{\partial\theta_t}=\nonumber\\
    &=x_{kt}^{(2)}\nabla_xG\left(x;\sigma\right)
    +x_k^{(1)}
    \underbrace{\left(
    \nabla_x^2G\left(x;\sigma\right)\left[x_t^{(1)}\right]^T
    +\nabla_{x,\sigma}^2G\left(x;\sigma\right)\sigma_t^{(1)}
    \right)}
    _{=\frac{\partial\nabla_xG\left(x;\sigma\right)}{\partial\theta_t}}+\nonumber\\
    &+\left[\sigma_{kt}^{(2)}\right]^T\nabla_\sigma G\left(x;\sigma\right)
    + \nonumber \\
    &+\left[\sigma_k^{(1)}\right]^T
    \underbrace{\left(
    \left[\nabla_{x,\sigma}^2G\left(x;\sigma\right)\right]^T
    \left[x_t^{(1)}\right]^T
    +\nabla_\sigma^2G\left(x;\sigma\right)\sigma_t^{(1)}
    \right)}
    _{=\frac{\partial\nabla_\sigma G\left(x;\sigma\right)}{\partial\theta_t}}=\nonumber\\
    &=x_k^{(1)}\nabla_x^2G\left(x;\sigma\right)
    \left[x_t^{(1)}\right]^T+x_k^{(1)}\nabla_{x,\sigma}^2G\left(x;\sigma\right)
    \sigma_t^{(1)}
    + \nonumber \\
    &+x_t^{(1)}\nabla_{x,\sigma}^2G\left(x;\sigma\right)
    \sigma_k^{(1)} + 
    \left[\sigma_k^{(1)}\right]^T
    \nabla_\sigma^2G\left(x;\sigma\right)\sigma_t^{(1)}+ x_{kt}^{(2)}\nabla_xG\left(x;\sigma\right) + \nonumber \\
    &+\left[\sigma_{kt}^{(2)}\right]^T
    \nabla_\sigma G\left(x;\sigma\right),
\end{align}
where we have taken into account symmetry of the mixed derivatives of $G\left(x;\sigma\right)$ and the fact that transposition of a scalar does not change its value.

Hence, using the triangle and Cauchy--Schwarz inequalities and taking into account submultiplicativity of the spectral norm, for every $\theta\in\mathcal{K}$ we obtain:
\begin{align}
    \left|\frac{\partial^2\ln L\left(\theta;w\right)}
    {\partial\theta_k\partial\theta_t}\right|&\leq \left\|x_k^{(1)}\right\|_2
    \underbrace{\left\|\nabla_x^2G\left(x;\sigma\right)\right\|_2}
    _{\substack{\leq c_3\\
    \text{by }(\ref{eq:gaussian_bound_xx})}}
    \left\|x_t^{(1)}\right\|_2+\nonumber\\
    &+\underbrace{\left\|\nabla_{x,\sigma}^2G\left(x;\sigma\right)\right\|_2}
    _{\substack{\leq c_4\left(1+\left\|x\right\|_2\right)\\
    \text{by }(\ref{eq:gaussian_bound_xsigma})}}
    \left(
    \left\|x_k^{(1)}\right\|_2\left\|\sigma_t^{(1)}\right\|_2
    +\left\|x_t^{(1)}\right\|_2\left\|\sigma_k^{(1)}\right\|_2
    \right)+\nonumber\\
    &+\left\|\sigma_k^{(1)}\right\|_2
    \underbrace{\left\|\nabla_\sigma^2G\left(x;\sigma\right)\right\|_2}
    _{\substack{\leq c_5\left(1+\left\|x\right\|_2\right)^2\\
    \text{by }(\ref{eq:gaussian_bound_sigmasigma})}}
    \left\|\sigma_t^{(1)}\right\|_2+\nonumber\\
    &+\left\|x_{kt}^{(2)}\right\|_2
    \underbrace{\left\|\nabla_xG\left(x;\sigma\right)\right\|_2}
    _{\substack{\leq c_1\left(1+\left\|x\right\|_2\right)\\
    \text{by }(\ref{eq:gaussian_bound_x})}}
    +\left\|\sigma_{kt}^{(2)}\right\|_2
    \underbrace{\left\|\nabla_\sigma G\left(x;\sigma\right)\right\|_2}
    _{\substack{\leq c_2\left(1+\left\|x\right\|_2\right)^2\\
    \text{by }(\ref{eq:gaussian_bound_sigma})}}\leq\nonumber\\
    &\leq c_3
    \underbrace{\left\|x_k^{(1)}\right\|_2\left\|x_t^{(1)}\right\|_2}
    _{\substack{\leq C_x^2\left(1+\left\|w\right\|_2\right)^2\\
    \text{by }(\ref{eq:gaussian_index_derivative_bounds})}}+\nonumber\\
    &+ c_4
    \underbrace{\left(1+\left\|x\right\|_2\right)}
    _{\substack{\leq C_x\left(1+\left\|w\right\|_2\right)\\
    \text{by }(\ref{eq:gaussian_index_derivative_bounds})}}
    \underbrace{\left(
    \left\|x_k^{(1)}\right\|_2\left\|\sigma_t^{(1)}\right\|_2
    +\left\|x_t^{(1)}\right\|_2\left\|\sigma_k^{(1)}\right\|_2
    \right)}
    _{\substack{\leq 2C_xC_S\left(1+\left\|w\right\|_2\right)\\
    \text{by }(\ref{eq:gaussian_index_derivative_bounds})
    \text{ and }(\ref{eq:gaussian_covariance_derivative_bounds})}}+\nonumber\\
    &+ c_5
    \underbrace{\left(1+\left\|x\right\|_2\right)^2}
    _{\substack{\leq C_x^2\left(1+\left\|w\right\|_2\right)^2\\
    \text{by }(\ref{eq:gaussian_index_derivative_bounds})}}
    \underbrace{\left\|\sigma_k^{(1)}\right\|_2
    \left\|\sigma_t^{(1)}\right\|_2}
    _{\substack{\leq C_S^2\\
    \text{by }(\ref{eq:gaussian_covariance_derivative_bounds})}}+\nonumber\\
    &+ c_1
    \underbrace{\left(1+\left\|x\right\|_2\right)
    \left\|x_{kt}^{(2)}\right\|_2}
    _{\substack{\leq C_x^2\left(1+\left\|w\right\|_2\right)^2\\
    \text{by }(\ref{eq:gaussian_index_derivative_bounds})}}+\nonumber\\
    &+ c_2
    \underbrace{\left(1+\left\|x\right\|_2\right)^2}
    _{\substack{\leq C_x^2\left(1+\left\|w\right\|_2\right)^2\\
    \text{by }(\ref{eq:gaussian_index_derivative_bounds})}}
    \underbrace{\left\|\sigma_{kt}^{(2)}\right\|_2}
    _{\substack{\leq C_S\\
    \text{by }(\ref{eq:gaussian_covariance_derivative_bounds})}}\leq\nonumber\\
    &\leq \left[
    C_x^2\left(c_3+2c_4C_S+c_5C_S^2\right)
    +\underbrace{C_x^2\left(c_1+c_2C_S\right)}_{=\bar{C}_1}
    \right]\left(1+\left\|w\right\|_2\right)^2=\nonumber\\
    &= \underbrace{\left[
    C_x^2\left(c_3+2c_4C_S+c_5C_S^2\right)+\bar{C}_1
    \right]}_{=\bar{C}_2}
    \underbrace{\left(1+\left\|w\right\|_2\right)^2}
    _{\leq 2\left(1+\left\|w\right\|_2^2\right)}\leq\nonumber\\
    &\leq 2\bar{C}_2\left(1+\left\|w\right\|_2^2\right).
\end{align}

Since the spectral norm of a matrix does not exceed its Frobenius norm, we obtain:
\begin{align}
    \left\|\nabla_\theta^2\ln L\left(\theta;w\right)\right\|_2
    &\leq\underbrace{\left\|\nabla_\theta^2\ln L\left(\theta;w\right)\right\|_F}
    _{\text{Frobenius norm}}=\sqrt{\sum\limits_{k=1}^{n_\theta}\sum\limits_{t=1}^{n_\theta}
    \underbrace{
    \left(\frac{\partial^2\ln L\left(\theta;w\right)}
    {\partial\theta_k\partial\theta_t}\right)^2}
    _{\leq 4\bar{C}_2^2\left(1+\left\|w\right\|_2^2\right)^2}}
    \leq\nonumber\\
    &\leq\underbrace{\max\left\{1,2n_\theta\bar{C}_2\right\}}_{=C_2}
    \left(1+\left\|w\right\|_2^2\right).
\end{align}

Since this inequality holds for every $\theta\in\mathcal{K}$ and $C_2$ is a finite positive constant not depending on $w$, inequality (\ref{eq:gaussian_likelihood_hessian_bound}) is satisfied. Consequently, Assertion~\ref{item:gaussian_bounds_cdf} holds.

\subsection{Uniform upper bounds for finite collections of functions}\label{app:gaussian_likelihood_uniform}

Finally, let us establish Assertion~\ref{item:gaussian_bounds_uniform}. Consider any nonempty finite collection of functions $\left\{L_j\left(\theta;w\right):j\in\mathcal{J}\right\}$ satisfying the conditions of the lemma on the same set $\mathcal{D}$ and any nonempty compact set $\mathcal{K}\subseteq\mathcal{D}$. Denote by $C_{1,j}$ and $C_{2,j}$ the finite positive constants appearing in inequalities (\ref{eq:gaussian_likelihood_gradient_bound}) and (\ref{eq:gaussian_likelihood_hessian_bound}), respectively, when applied to $L_j\left(\theta;w\right)$ on $\mathcal{K}$. Since $\mathcal{J}$ is finite, the following constants are also finite and positive:
\begin{align}
    C_1=\max\limits_{j\in\mathcal{J}}C_{1,j},
    \qquad
    C_2=\max\limits_{j\in\mathcal{J}}C_{2,j}.
\end{align}

Hence, according to inequalities (\ref{eq:gaussian_likelihood_gradient_bound}) and (\ref{eq:gaussian_likelihood_hessian_bound}), for every $w\in\mathbb{R}^{n_W}$ we obtain:
\begin{align*}
    \sup\limits_{\theta\in\mathcal{K}}
    \max\limits_{j\in\mathcal{J}}
    \left\|\nabla_\theta\ln L_j\left(\theta;w\right)\right\|_2
    &\leq\max\limits_{j\in\mathcal{J}}
    C_{1,j}\left(1+\left\|w\right\|_2^2\right)=
    C_1\left(1+\left\|w\right\|_2^2\right),\\
    \sup\limits_{\theta\in\mathcal{K}}
    \max\limits_{j\in\mathcal{J}}
    \left\|\nabla_\theta^2\ln L_j\left(\theta;w\right)\right\|_2
    &\leq\max\limits_{j\in\mathcal{J}}
    C_{2,j}\left(1+\left\|w\right\|_2^2\right)=
    C_2\left(1+\left\|w\right\|_2^2\right).
\end{align*}

Therefore, inequalities (\ref{eq:gaussian_likelihood_uniform_gradient_bound}) and (\ref{eq:gaussian_likelihood_uniform_hessian_bound}) are satisfied.

\section{Proof of Lemma~\ref{lemma:gaussian_ray}}\label{app:gaussian_ray}

Consider an $m$-variate random row vector $X=\left(X_{1},\ldots,X_{m}\right)$ which follows the MVN with zero mean and covariance matrix $\Sigma$. For any index set $A\subseteq\{1,\ldots,m\}$, denote by $A^{c}=\{1,\ldots,m\}\setminus A$ its complement and by $X_A$ the corresponding subvector of $X$. Throughout the proof, inequalities involving subvectors with no elements are assumed to hold automatically. Whenever conditioning on a nonempty subvector is involved, we use the usual conditional Gaussian distribution, defined for every realization of the conditioning subvector.

\subsection{Limit of the MVN CDF}

To establish equality (\ref{eq:ray_probability}), notice that $x_l(s)=x_l$ for every $l\in K$ and $x_l(s)\to\infty$ as $s\to\infty$ for every $l\in K^c$. Moreover, since $d_l>0$ for every $l\in K^c$, the events $\left\{X_K\leq x_K,X_{K^c}\leq x_{K^c}(s)\right\}$ increase to the event $\left\{X_K\leq x_K\right\}$ as $s\to\infty$. Hence, according to continuity of probability measures from below, we have:
\begin{align}
    \lim\limits_{s\to\infty}\Phi_m\left(x(s);\Sigma\right)
    &=\lim\limits_{s\to\infty}
    \mathbb{P}\left(X_K\leq x_K,X_{K^c}\leq x_{K^c}(s)\right)=\nonumber\\
    &=\mathbb{P}\left(X_K\leq x_K\right)
    =\underbrace{\Phi_{|K|}\left(x_K;\Sigma_K\right)}
    _{\text{Marginalization property}}.
\end{align}

\subsection{Limits of the derivatives with respect to the arguments of the MVN CDF}

Below, we establish equalities (\ref{eq:ray_retained_x}) and (\ref{eq:ray_vanishing_x}) by considering cases $i\in K$ and $i\notin K$, respectively.

First, consider any nonempty index set $A\subseteq K$. Since $x_A(s)=x_A$, the conditional distribution of $X_{A^c}$ given $X_A=x_A(s)$ does not depend on $s$. Moreover, since $A\subseteq K$, the events $\left\{X_{A^c}\leq x_{A^c}(s)\right\}$ increase to the event $\left\{X_{K\setminus A}\leq x_{K\setminus A}\right\}$ as $s\to\infty$. Hence, applying continuity of probability measures from below to the conditional distribution of $X_{A^c}$ given $X_A=x_A$, we obtain the following equality:
\begin{align}\label{eq:ray_conditional_probability}
    \lim\limits_{s\to\infty}\mathbb{P}\left(X_{A^{c}}\leq x_{A^{c}}(s)\mid X_{A}=x_{A}(s)\right)
    =\mathbb{P}\left(X_{K\setminus A}\leq x_{K\setminus A}\mid X_{A}=x_{A}\right).
\end{align}

For every $i\in\{1, \ldots, m\}$, differentiating the MVN CDF with respect to its $i$-th argument using the fundamental theorem of calculus and representing the joint density as the product of the marginal and conditional densities, we obtain\footnote{See also formula (1) of \citealp{Potanin2026bounds}, multiplied by the MVN CDF.}:
\begin{align}\label{eq:threshold}
    \frac{\partial\Phi_{m}\left(x;\Sigma\right)}{\partial x_{i}}
    =\phi_{1}\left(x_{i};\Sigma_{ii}\right)
    \mathbb{P}\left(X_{-i}\leq x_{-i}\mid X_{i}=x_{i}\right)>0,
\end{align}
where $-i$ denotes the deletion of the $i$-th element from the corresponding vector.

\subsubsection{Case 1: \texorpdfstring{$i\in K$}{i belongs to K}}

Since $x_{i}(s)=x_{i}$ for every $s\geq 0$, we obtain:
\begin{align}
    \lim\limits_{s\to\infty}\frac{\partial\Phi_{m}\left(x(s);\Sigma\right)}{\partial x_{i}}&= \underbrace{\phi_{1}\left(x_{i};\Sigma_{ii}\right)
    \lim\limits_{s\to\infty}\mathbb{P}\left(X_{-i}\leq x_{-i}(s)\mid X_{i}=x_{i}\right)}_{\text{Formula (\ref{eq:threshold})}}=\nonumber\\
    &=\phi_{1}\left(x_{i};\Sigma_{ii}\right)
    \underbrace{\mathbb{P}\left(X_{K\setminus\{i\}}\leq x_{K\setminus\{i\}}\mid X_{i}=x_{i}\right)}
    _{\text{Equality (\ref{eq:ray_conditional_probability})}}=\nonumber\\
    &=\underbrace{\frac{\partial\Phi_{|K|}\left(x_{K};\Sigma_{K}\right)}{\partial x_{i}}}
    _{\text{Formula (\ref{eq:threshold}) applied to }X_{K}}>0.
\end{align}

Thus, equality (\ref{eq:ray_retained_x}) holds.

\subsubsection{Case 2: \texorpdfstring{$i\notin K$}{i does not belong to K}}

Since $i\notin K$, we have $d_i>0$. Hence, for any $r\geq 0$ we obtain:
\begin{align}
    0<&\left(1+s\right)^r
    \frac{\partial\Phi_m\left(x(s);\Sigma\right)}
    {\partial x_i}=\nonumber\\
    =&\underbrace{\left(1+s\right)^r
    \phi_1\left(x_i+sd_i;\Sigma_{ii}\right)
    \mathbb{P}\left(X_{-i}\leq x_{-i}(s)
    \mid X_i=x_i+sd_i\right)}
    _{\text{Formula (\ref{eq:threshold})}}
    \leq\nonumber\\
    \leq&\left(1+s\right)^r
    \phi_1\left(x_i+sd_i;\Sigma_{ii}\right)
    \xrightarrow[s\to\infty]{}0,
\end{align}

To justify the convergence in the last line, notice that for every $s\geq 2\left|x_i\right|/d_i$ we have:
\begin{align}
    \left|x_i+sd_i\right|
    \geq sd_i-\left|x_i\right|
    \geq\frac{sd_i}{2}.
\end{align}

Consequently, taking into account the definition of the univariate normal PDF, we obtain:
\begin{align}
    \left(1+s\right)^r
    \phi_1\left(x_i+sd_i;\Sigma_{ii}\right)
    &=
    \frac{\left(1+s\right)^r}
    {\sqrt{2\pi\Sigma_{ii}}}
    \exp\left(-\frac{\left(x_i+sd_i\right)^2}
    {2\Sigma_{ii}}\right)\leq\nonumber\\
    &\leq
    \frac{\left(1+s\right)^r}
    {\sqrt{2\pi\Sigma_{ii}}}
    \exp\left(-\frac{s^2d_i^2}{8\Sigma_{ii}}\right)
    \xrightarrow[s\to\infty]{}0,
\end{align}
where the convergence follows from $\Sigma_{ii}>0$, $d_i>0$ and the fact that exponential decay dominates polynomial growth. Thus, equality (\ref{eq:ray_vanishing_x}) holds.

\subsection{Limits of the derivatives with respect to the off-diagonal elements of the covariance matrix}

Below, we establish equalities (\ref{eq:ray_retained}) and (\ref{eq:ray_vanishing_sigma}) by considering the cases where both indices $i$ and $j$ belong to $K$ and where at least one of them does not belong to $K$, respectively.

For every $i,j\in\{1,\ldots,m\}$ such that $i\ne j$, define $A=\{i,j\}$. According to the reduction formula of \citet{Plackett1954}, we have:
\begin{align}\label{eq:plackett}
    \frac{\partial\Phi_{m}\left(x;\Sigma\right)}{\partial\Sigma_{ij}}
    =\phi_{2}\left(x_{A};\Sigma_{A}\right)
    \mathbb{P}\left(X_{A^{c}}\leq x_{A^{c}}\mid X_{A}=x_{A}\right)>0.
\end{align}

\subsubsection{Case 1: \texorpdfstring{$i,j\in K$}{both indices belong to K}}

Since $A\subseteq K$, we have $x_{A}(s)=x_{A}$ for every $s\geq 0$. Hence, we obtain:
\begin{align}
    &\lim\limits_{s\to\infty}\frac{\partial\Phi_{m}\left(x(s); \Sigma\right)}{\partial\Sigma_{ij}}=\nonumber\\
    =&\underbrace{\phi_{2}\left(x_{A}; \Sigma_{A}\right)
    \lim\limits_{s\to\infty}\mathbb{P}\left(X_{A^{c}}\leq x_{A^{c}}(s)\mid X_{A}=x_{A}\right)}
    _{\text{Formula (\ref{eq:plackett})}}=\nonumber\\
    =&\phi_{2}\left(x_{A}; \Sigma_{A}\right)
    \underbrace{\mathbb{P}\left(X_{K\setminus A}\leq x_{K\setminus A}\mid X_{A}=x_{A}\right)}
    _{\text{Equality (\ref{eq:ray_conditional_probability})}}=\nonumber\\
    =&\underbrace{\frac{\partial\Phi_{|K|}\left(x_{K}; \Sigma_{K}\right)}{\partial\Sigma_{ij}}}
    _{\text{Formula (\ref{eq:plackett}) applied to }X_{K}}>0.
\end{align}

Thus, equality (\ref{eq:ray_retained}) holds.

\subsubsection{Case 2: \texorpdfstring{$i\notin K$ or $j\notin K$}{At least one index does not belong to K}}

Without loss of generality, suppose that $i\notin K$. Recall that $A=\{i,j\}$. According to the reduction formula (\ref{eq:plackett}), for any $r\geq 0$ we obtain:
\begin{align}
    0<&\left(1+s\right)^r
    \frac{\partial\Phi_m\left(x(s);\Sigma\right)}
    {\partial\Sigma_{ij}}=\nonumber\\
    =&\left(1+s\right)^r
    \phi_2\left(x_A(s);\Sigma_A\right)
    \underbrace{\mathbb{P}\left(X_{A^c}\leq x_{A^c}(s)
    \mid X_A=x_A(s)\right)}_{\leq 1}\leq\nonumber\\
    \leq&\left(1+s\right)^r
    \phi_2\left(x_A(s);\Sigma_A\right).
\end{align}

Since $\Sigma_A$ is a principal submatrix of the positive definite covariance matrix $\Sigma$, it is also positive definite. Consequently, we have:
\begin{align}
    x_A(s)\Sigma_A^{-1}x_A(s)^T
    &\geq\lambda_{\min}\left(\Sigma_A^{-1}\right)
    \left\|x_A(s)\right\|_2^2\geq \lambda_{\min}\left(\Sigma_A^{-1}\right)
    \left(x_i+sd_i\right)^2,
\end{align}
where $\lambda_{\min}$ denotes the smallest eigenvalue of a symmetric matrix.

Since $i\notin K$, we have $d_i>0$. Consequently, for every $s\geq 2\left|x_i\right|/d_i$ we obtain:
\begin{align}
    \left|x_i+sd_i\right|
    \geq sd_i-\left|x_i\right|
    \geq\frac{sd_i}{2}.
\end{align}
Taking into account the definition of the bivariate normal PDF and the inequalities established above, we obtain:
\begin{align}
    \left(1+s\right)^r
    \phi_2\left(x_A(s);\Sigma_A\right)&=\frac{\left(1+s\right)^r}
    {2\pi\sqrt{\det\left(\Sigma_A\right)}}
    \exp\left(-\frac{1}{2}
    x_A(s)\Sigma_A^{-1}x_A(s)^T\right)\leq\nonumber\\
    &\leq\frac{\left(1+s\right)^r}
    {2\pi\sqrt{\det\left(\Sigma_A\right)}}
    \exp\left(-\frac{\lambda_{\min}\left(\Sigma_A^{-1}\right)}
    {2}\left(x_i+sd_i\right)^2\right)\leq\nonumber\\
    &\leq\frac{\left(1+s\right)^r}
    {2\pi\sqrt{\det\left(\Sigma_A\right)}}
    \exp\left(-\frac{\lambda_{\min}\left(\Sigma_A^{-1}\right)
    d_i^2s^2}{8}\right)
    \xrightarrow[s\to\infty]{}0,
\end{align}
where the convergence follows from $\lambda_{\min}\left(\Sigma_A^{-1}\right)>0$, $d_i>0$ and the fact that exponential decay dominates polynomial growth. Thus, equality (\ref{eq:ray_vanishing_sigma}) holds, which completes the proof of Lemma~\ref{lemma:gaussian_ray}.

\section{Proof of Lemma~\ref{lemma:finite_outcome_mle}}\label{app:finite_outcome_mle}

\subsection{Properties of the expected log-likelihood}

Throughout the proofs of Lemmas~\ref{lemma:finite_outcome_mle}, \ref{lemma:finite_outcome_information} and~\ref{lemma:finite_outcome_normality}, conditional expectations given $W_i=w$ are evaluated with respect to the conditional distribution of $Z_i$ given $W_i=w$ at $\theta=\theta^0$. Since $Z_i$ takes values in a finite set, the conditional expectation of any finite-valued measurable function of $\left(Z_i,W_i\right)$ is understood as a finite sum for every fixed $w$. When applying the law of iterated expectations to functions that are not necessarily integrable, we verify integrability of at least one of their positive and negative parts.

First, using Jensen's inequality, for every $w\in\mathbb{R}^{n_W}$ we obtain:
\begin{align}
    0&\leq-\mathbb{E}\left(
    \ln\text{L}\left(\theta^0;Z_i,W_i\right)\mid W_i=w\right)= \nonumber \\
    &=\underbrace{\sum\limits_{z\in\mathcal{Z}}
    \text{L}\left(\theta^0;z,w\right)
    \ln\left(\frac{1}{\text{L}\left(\theta^0;z,w\right)}\right)}
    _{\substack{\text{Well defined and finite since }\mathcal{Z}\text{ is finite}\\
    \text{and }\text{L}\left(\theta^0;z,w\right)>0
    \text{ for every }z\in\mathcal{Z}}}
    \leq \nonumber \\
    &\leq \ln\left(
    \sum\limits_{z\in\mathcal{Z}}
    \underbrace{\text{L}\left(\theta^0;z,w\right)
    \frac{1}{\text{L}\left(\theta^0;z,w\right)}}_{1}\right)
    =\ln\left|\mathcal{Z}\right|.
\end{align}

Hence, applying the law of iterated expectations, we obtain that the expectation of the log-likelihood is finite:
\begin{align}
    0\leq-\mathbb{E}\left(
    \ln\text{L}\left(\theta^0;Z_i,W_i\right)\right)
    \leq\ln\left|\mathcal{Z}\right|<\infty.
\end{align}

Therefore, we have established (\ref{eq:finite_outcome_entropy}).

Next, consider arbitrary $\theta\in\Theta$ and notice that:
\begin{align}\label{eq:finite_outcome_conditional_contrast}
    \mathbb{E}\left(\left.
    \ln\left(\frac{\text{L}\left(\theta;Z_i,W_i\right)}
    {\text{L}\left(\theta^0;Z_i,W_i\right)}\right)
    \right|W_i=w\right) &= \sum\limits_{z\in\mathcal{Z}}
    \text{L}\left(\theta^0;z,w\right)
    \ln\left(\frac{\text{L}\left(\theta;z,w\right)}
    {\text{L}\left(\theta^0;z,w\right)}\right)\leq\nonumber\\
    &\leq\underbrace{\sum\limits_{z\in\mathcal{Z}}
    \text{L}\left(\theta^0;z,w\right)
    \left(\frac{\text{L}\left(\theta;z,w\right)}
    {\text{L}\left(\theta^0;z,w\right)}-1\right)}
    _{\substack{\text{Since }\ln(t)\leq t-1\text{ for every }t>0,\\
    \text{with equality if and only if }t=1}}
    =\nonumber\\
    &= \underbrace{\sum\limits_{z\in\mathcal{Z}}
    \text{L}\left(\theta;z,w\right)}_{=1}
    -\underbrace{\sum\limits_{z\in\mathcal{Z}}
    \text{L}\left(\theta^0;z,w\right)}_{=1}=0.
\end{align}

Since $\text{L}\left(\theta^0;z,w\right)>0$ for every $z\in\mathcal{Z}$, equality in (\ref{eq:finite_outcome_conditional_contrast}) holds if and only if for every $z\in\mathcal{Z}$ we have:
\begin{align}
    \underbrace{\frac{\text{L}\left(\theta; z, w\right)}{\text{L}\left(\theta^{0}; z, w\right)}=1}_{t = 1}
\end{align}

Therefore, for every $w\in\mathbb{R}^{n_W}$ we obtain:
\begin{align}\label{eq:finite_outcome_conditional_contrast_equality}
    \mathbb{E}\left(\left.
    \ln\left(\frac{\text{L}\left(\theta;Z_i,W_i\right)}
    {\text{L}\left(\theta^0;Z_i,W_i\right)}\right)
    \right|W_i=w\right)=0 
    \iff \text{L}\left(\theta;z,w\right)
    =\text{L}\left(\theta^0;z,w\right),
    \forall z\in\mathcal{Z}.
\end{align}

Moreover, the positive part of the log-likelihood ratio is integrable, since:
\begin{align}
    0&\leq\max\left\{0,
    \ln\left(\frac{\text{L}\left(\theta;Z_i,W_i\right)}
    {\text{L}\left(\theta^0;Z_i,W_i\right)}\right)\right\}\leq - \ln\text{L}\left(\theta^{0}; Z_i,W_i\right),
\end{align}
where the last inequality follows from $\text{L}\left(\theta;Z_i,W_i\right)\leq 1$ and the random variable on the right-hand side is integrable according to (\ref{eq:finite_outcome_entropy}). Consequently, since the positive part of the log-likelihood ratio has a finite expectation, the expectation of the log-likelihood ratio is well defined, possibly equal to $-\infty$, and the law of iterated expectations is applicable.

Hence, applying the law of iterated expectations, we obtain:
\begin{align}\label{eq:finite_outcome_expected_contrast}
    \mathbb{E}\left(
    \ln\left(\frac{\text{L}\left(\theta;Z_i,W_i\right)}
    {\text{L}\left(\theta^0;Z_i,W_i\right)}\right)\right) =\mathbb{E}\left(
    \underbrace{\mathbb{E}\left(\left.
    \ln\left(\frac{\text{L}\left(\theta;Z_i,W_i\right)}
    {\text{L}\left(\theta^0;Z_i,W_i\right)}\right)
    \right|W_i\right)}
    _{\leq 0
    \text{ by }(\ref{eq:finite_outcome_conditional_contrast})}
    \right)\leq 0.
\end{align}

Since the conditional expectation in (\ref{eq:finite_outcome_expected_contrast}) is not positive, equality in (\ref{eq:finite_outcome_expected_contrast}) holds if and only if this conditional expectation equals zero almost surely. According to (\ref{eq:finite_outcome_conditional_contrast_equality}), this is equivalent to:
\begin{align}\label{eq:finite_outcome_likelihood_equality}
    \text{L}\left(\theta;z,W_i\right)
    =\text{L}\left(\theta^0;z,W_i\right)
    \quad\text{almost surely for every }z\in\mathcal{Z}.
\end{align}

Moreover, under identification condition (\ref{eq:finite_outcome_identification}), equalities (\ref{eq:finite_outcome_likelihood_equality}) imply that $\theta=\theta^0$. Hence, $\theta^0$ is the unique maximizer of the expected log-likelihood, which establishes (\ref{eq:finite_outcome_expected_maximum}).

\subsection{Existence and strong consistency of the maximum likelihood estimator}

Suppose that the conditions of Assertion~\ref{item:finite_outcome_consistency} hold. To establish existence of a measurable maximum likelihood estimator, we apply Lemma~2 of \citet{Jennrich1969}, which provides sufficient conditions for existence of a measurable minimizer of a real-valued function. Since maximizing the sample log-likelihood is equivalent to minimizing its negative, we apply this lemma to the negative sample log-likelihood\footnote{In the notation of \citet{Jennrich1969}, we have $Y=\left(\mathcal{Z}\times\mathbb{R}^{n_W}\right)^n$, $y=\left(\left(z_1,w_1\right),\ldots,\left(z_n,w_n\right)\right)$ and $Q\left(\theta,y\right)=-n^{-1}\sum_{i=1}^{n}\ln\text{L}\left(\theta;z_i,w_i\right)$.}. To verify the conditions of this lemma, notice that, by assumption, $\Theta$ is a compact subset of a finite-dimensional Euclidean space. Moreover, strict positivity and joint continuity of the conditional probabilities $\text{L}\left(\theta;z,w\right)$ ensure that the negative sample log-likelihood is real-valued, Borel measurable with respect to the observations for every $\theta\in\Theta$ and continuous with respect to $\theta$ for every realization of the sample. Consequently, according to Lemma~2 of \citet{Jennrich1969}, there exists a measurable function $\hat{\theta}^{\text{ML}}_n$ of the observations such that:
\begin{align}
    -\frac{1}{n}\sum\limits_{i=1}^{n}
    \ln\text{L}\left(\hat{\theta}^{\text{ML}}_n;Z_i,W_i\right)
    &=\underbrace{\inf\limits_{\theta\in\Theta}
    \left(-\frac{1}{n}\sum\limits_{i=1}^{n}
    \ln\text{L}\left(\theta;Z_i,W_i\right)\right)}
    _{\substack{\text{The infimum is attained due to continuity}\\
    \text{with respect to }\theta\text{ and compactness of }\Theta}}= \nonumber \\
    &=-\max\limits_{\theta\in\Theta}
    \frac{1}{n}\sum\limits_{i=1}^{n}
    \ln\text{L}\left(\theta;Z_i,W_i\right).
\end{align}

Therefore, $\hat{\theta}^{\text{ML}}_n$ satisfies (\ref{eq:finite_outcome_mle}), which establishes existence of a measurable maximum likelihood estimator.

To establish strong consistency, we apply Theorem~2.1 of \citet{ChafaiConcordet2007}. Specifically\footnote{In the notation of \citet{ChafaiConcordet2007}, we have  $\mathcal{X}=\mathcal{Z}\times\mathbb{R}^{n_W}$, $X_i=\left(Z_i,W_i\right)$, $\theta^*=\theta^0$, $P_\theta$ is the distribution of $\left(Z_i,W_i\right)$ at parameter vector $\theta$, $P^*=P_{\theta^0}$ is its true distribution, and $P_n$ is the empirical measure. The empirical contrast $M_n\left(\theta\right)=P_nm_\theta$ corresponds to the average sample log-likelihood, whereas the population contrast $M^*\left(\theta\right)=P^*m_\theta$ corresponds to its expectation. The notation $L_1^+\left(\mathcal{X},P^*\right)$ denotes the set of measurable real-valued functions whose positive parts are integrable with respect to $P^*$, i.e., functions $g$ satisfying $\mathbb{E}\left(\max\left\{g\left(Z_i,W_i\right),0\right\}\right)<\infty$. Similarly, $L_1^-\left(\mathcal{X},P^*\right)$ denotes the set of functions whose negative parts are integrable. In Condition (A2) of their theorem, $V$ denotes a neighborhood of the considered parameter vector $\theta$ in $\Theta$. In our application, we simply take $V=\Theta$.}, consider the following contrast function and continuous mapping from $\Theta$ to $\Theta$:
\begin{align}
    m_\theta\left(z,w\right)
    &=\ln\text{L}\left(\theta;z,w\right), \\
    a^*\left(\theta\right)&=\theta^0.
\end{align}

The parameter space $\Theta$ is a compact separable Hausdorff topological space with a countable base, and the observations are independent and identically distributed. Moreover, Condition (A1) of Theorem~2.1 of \citet{ChafaiConcordet2007} is satisfied since $m_\theta\left(z,w\right)$ is continuous with respect to $\theta$.

To verify the first part of Condition (A2) of their theorem, taking into account (\ref{eq:finite_outcome_entropy}) and the nonpositivity of the log-likelihood, we obtain\footnote{In the notation of \citet{ChafaiConcordet2007}, the following inequalities establish that $\sup_{\Theta}\left(m-m_{a^*}\right)\in L_1^+\left(\mathcal{X},P^*\right)$, so that the integrability requirement of Condition (A2) holds with $V=\Theta$ for every $\theta\in\Theta\setminus\{\theta^0\}$.}:
\begin{align}\label{eq:finite_outcome_contrast_integrability}
    &\mathbb{E}\left(\max\left\{0,
    \underbrace{\sup\limits_{\theta\in\Theta}
    \left[m_\theta\left(Z_i,W_i\right)
    -m_{a^*\left(\theta\right)}\left(Z_i,W_i\right)\right]}
    _{\substack{\geq 0\text{ since the expression inside the supremum}\\
    \text{equals zero at }\theta=\theta^0\text{ by the definition of }a^*(\theta)}}
    \right\}\right)=\nonumber\\
    =&\mathbb{E}\left(
    \underbrace{\sup\limits_{\theta\in\Theta}
    \ln\text{L}\left(\theta;Z_i,W_i\right)}
    _{\leq 0\text{ since }\text{L}\left(\theta;Z_i,W_i\right)\leq 1}
    -\underbrace{\ln\text{L}\left(\theta^0;Z_i,W_i\right)}
    _{\substack{=m_{a^*\left(\theta\right)}\left(Z_i,W_i\right)\\
    \text{since }a^*\left(\theta\right)=\theta^0, \forall \theta\in\Theta}}
    \right)\leq\nonumber\\
    \leq&\underbrace{-\mathbb{E}\left(
    \ln\text{L}\left(\theta^0;Z_i,W_i\right)\right)}
    _{\leq\ln\left|\mathcal{Z}\right|\text{ by }(\ref{eq:finite_outcome_entropy})}
    \leq\ln\left|\mathcal{Z}\right|<\infty,
\end{align}

The supremum in the first line of (\ref{eq:finite_outcome_contrast_integrability}) is a measurable function of $\left(Z_i,W_i\right)$. Indeed, by continuity of the contrast differences with respect to $\theta$ and separability of $\Theta$, this supremum coincides with the supremum over a countable dense subset of $\Theta$ and is, therefore, a supremum of countably many measurable functions of $\left(Z_i,W_i\right)$. Consequently, (\ref{eq:finite_outcome_contrast_integrability}) establishes that the integrability requirement of Condition (A2) holds with $V=\Theta$.

To verify the second part of Condition (A2) of their theorem, we need\footnote{In the notation of \citet{ChafaiConcordet2007}, this requirement is formulated as $P^*\left(m_\theta-m_{a^*\left(\theta\right)}\right)<0$ for every $\theta\in\Theta\setminus\{\theta^0\}$.} to establish that the expected contrast difference is strictly negative for every $\theta\in\Theta\setminus\{\theta^0\}$. Indeed, according to (\ref{eq:finite_outcome_expected_maximum}), for every $\theta\ne\theta^0$ we obtain:
\begin{align}
    &\mathbb{E}\left(
    m_\theta\left(Z_i,W_i\right)
    -m_{a^*\left(\theta\right)}\left(Z_i,W_i\right)\right)=\nonumber\\
    =&\mathbb{E}\left(\ln\text{L}\left(\theta;Z_i,W_i\right)\right)
    -\mathbb{E}\left(\ln\text{L}\left(\theta^0;Z_i,W_i\right)\right)<0.
\end{align}

Therefore, all the requirements of Condition (A2) of Theorem~2.1 of \citet{ChafaiConcordet2007} are satisfied with $V=\Theta$.

Finally, to apply Theorem~2.1 of \citet{ChafaiConcordet2007}, notice that condition (\ref{eq:finite_outcome_approximate_maximum}) is equivalent to the condition in the definition of a sequence of asymptotic M-estimators given in equation (2) of their paper\footnote{In the notation of \citet{ChafaiConcordet2007}, this condition is formulated as $\limsup_{n\to\infty}\left(\sup_{\theta\in\Theta}M_n\left(\theta\right)-M_n\left(\hat{\theta}_n\right)\right)=0$ almost surely, where $M_n\left(\theta\right)=n^{-1}\sum_{i=1}^{n}m_\theta\left(Z_i,W_i\right)$. Since $M_n\left(\hat{\theta}_n\right)\leq\sup_{\theta\in\Theta}M_n\left(\theta\right)$ for every $n\geq 1$, this condition is equivalent to (\ref{eq:finite_outcome_approximate_maximum}).}. Consequently, since all the conditions of Theorem~2.1 of \citet{ChafaiConcordet2007} have been verified, applying this theorem to any sequence of measurable $\Theta$-valued estimators $\hat{\theta}_n$ satisfying (\ref{eq:finite_outcome_approximate_maximum}), we obtain:
\begin{align}
    \hat{\theta}_n\xrightarrow{\text{a.s.}}\theta^0.
\end{align}
Thus, condition (\ref{eq:finite_outcome_approximate_consistency}) holds.

In particular, according to the definition of the maximum likelihood estimator in (\ref{eq:finite_outcome_mle}), for every $n\geq 1$ and every realization of the sample we have:
\begin{align}
    \sup\limits_{\theta\in\Theta}Q_n\left(\theta\right)
    -Q_n\left(\hat{\theta}^{\text{ML}}_n\right)=0.
\end{align}

Hence, every sequence of measurable maximum likelihood estimators satisfies condition (\ref{eq:finite_outcome_approximate_maximum}) and, therefore, is strongly consistent according to (\ref{eq:finite_outcome_approximate_consistency}):
\begin{align}
    \hat{\theta}^{\text{ML}}_n
    \xrightarrow{\text{a.s.}}\theta^0.
\end{align}

Therefore, we have established (\ref{eq:finite_outcome_consistency}) and completed the proof of Assertion~\ref{item:finite_outcome_consistency}.

\section{Proof of Lemma~\ref{lemma:finite_outcome_information}}\label{app:finite_outcome_information}

\subsection{Properties of the conditional Fisher information matrix}

Suppose that the conditions of Lemma~\ref{lemma:finite_outcome_information} hold. First, to ensure measurability of the random variables involved in the definition of the Fisher information matrix, notice that the first and second derivatives of $\text{L}\left(\theta;z,w\right)$ with respect to $\theta$ are Borel measurable on $\mathcal{D}_0\times\mathbb{R}^{n_W}$ for every $z\in\mathcal{Z}$, since they can be obtained as pointwise limits of Borel measurable difference quotients\footnote{Since $\mathcal{D}_0$ is open, for every $\theta\in\mathcal{D}_0$ the difference quotients are well defined for all sufficiently small increments. For the purpose of establishing measurability, each difference quotient may be set equal to zero wherever the corresponding increment leads outside $\mathcal{D}_0$.}. Consequently, the score vector $s_i\left(\theta\right)$ and Hessian $H_i\left(\theta\right)$ are Borel measurable functions of the observations for every $\theta\in\mathcal{D}_0$. Moreover, taking into account strict positivity of the conditional probabilities and finiteness of $\mathcal{Z}$, according to (\ref{eq:finite_outcome_conditional_information_definition}), the elements of the conditional Fisher information matrix $J\left(\theta;w\right)$ are Borel measurable functions of $\left(\theta,w\right)$ on $\mathcal{D}_0\times\mathbb{R}^{n_W}$.

First, let us investigate the properties of the conditional Fisher information matrix $J\left(\theta;w\right)$ and establish the corresponding equalities for every $\theta\in\mathcal{D}_0$ and $w\in\mathbb{R}^{n_W}$. This allows us to exploit finiteness of $\mathcal{Z}$ without imposing integrability conditions on the score vector and Hessian at this stage of the proof. Subsequently, we use these equalities evaluated at $\theta=\theta^0$ to establish the corresponding unconditional equalities under appropriate integrability conditions.

Differentiating the equality $\sum_{z\in\mathcal{Z}}\text{L}\left(\theta;z,w\right)=1$ with respect to $\theta$, for every $\theta\in\mathcal{D}_0$ and $w\in\mathbb{R}^{n_W}$ we obtain:
\begin{align}\label{eq:finite_outcome_score_sum}
    \sum\limits_{z\in\mathcal{Z}}
    \text{L}\left(\theta;z,w\right)
    \underbrace{\nabla_\theta\ln\text{L}\left(\theta;z,w\right)}
    _{=\frac{\nabla_\theta\text{L}\left(\theta;z,w\right)}
    {\text{L}\left(\theta;z,w\right)}}
    &=\nabla_\theta
    \underbrace{\sum\limits_{z\in\mathcal{Z}}
    \text{L}\left(\theta;z,w\right)}_{=1}
    =0.
\end{align}
Moreover, applying the chain rule, we obtain:
\begin{align}\label{eq:finite_outcome_log_hessian}
    &\text{L}\left(\theta;z,w\right)
    \nabla_\theta^2\ln\text{L}\left(\theta;z,w\right)=\nonumber\\
    =&\nabla_\theta^2\text{L}\left(\theta;z,w\right)
    -\text{L}\left(\theta;z,w\right)
    \left[\nabla_\theta\ln\text{L}\left(\theta;z,w\right)\right]
    \left[\nabla_\theta\ln\text{L}\left(\theta;z,w\right)\right]^T.
\end{align}
Consequently, summing both sides of (\ref{eq:finite_outcome_log_hessian}) over $z\in\mathcal{Z}$ and rearranging the terms, we obtain:
\begin{align}\label{eq:finite_outcome_information_sum}
    &\sum\limits_{z\in\mathcal{Z}}
    \text{L}\left(\theta;z,w\right)
    \left[\nabla_\theta\ln\text{L}\left(\theta;z,w\right)\right]
    \left[\nabla_\theta\ln\text{L}\left(\theta;z,w\right)\right]^T=\nonumber\\
    =&\nabla_\theta^2
    \underbrace{\sum\limits_{z\in\mathcal{Z}}
    \text{L}\left(\theta;z,w\right)}_{=1}
    -\sum\limits_{z\in\mathcal{Z}}
    \text{L}\left(\theta;z,w\right)
    \nabla_\theta^2\ln\text{L}\left(\theta;z,w\right)=\nonumber\\
    =&-\sum\limits_{z\in\mathcal{Z}}
    \text{L}\left(\theta;z,w\right)
    \nabla_\theta^2\ln\text{L}\left(\theta;z,w\right).
\end{align}

Notice that, taking into account the definition of the conditional Fisher information matrix in (\ref{eq:finite_outcome_conditional_information_definition}) and applying the chain rule, we obtain:
\begin{align}\label{eq:finite_outcome_conditional_information_outer_product}
    J\left(\theta;w\right)
    &=
    \sum\limits_{z\in\mathcal{Z}}
    \frac{
    \nabla_\theta\text{L}\left(\theta;z,w\right)
    \left[\nabla_\theta\text{L}\left(\theta;z,w\right)\right]^T
    }{\text{L}\left(\theta;z,w\right)}=\nonumber\\
    &=
    \sum\limits_{z\in\mathcal{Z}}
    \text{L}\left(\theta;z,w\right)
    \left[\nabla_\theta\ln\text{L}\left(\theta;z,w\right)\right]
    \left[\nabla_\theta\ln\text{L}\left(\theta;z,w\right)\right]^T.
\end{align}
Hence, since $\text{L}\left(\theta;z,w\right)>0$ for every $z\in\mathcal{Z}$, the matrix $J\left(\theta;w\right)$ is symmetric and positive semidefinite as a sum of symmetric positive semidefinite matrices.

Consequently, equality (\ref{eq:finite_outcome_pointwise_score}) follows directly from (\ref{eq:finite_outcome_score_sum}), whereas equality (\ref{eq:finite_outcome_pointwise_information}) follows from (\ref{eq:finite_outcome_information_sum}) and (\ref{eq:finite_outcome_conditional_information_outer_product}). Moreover, according to (\ref{eq:finite_outcome_pointwise_information}), applying the triangle inequality and taking into account positivity of $\text{L}\left(\theta;z,w\right)$, we finally obtain:
\begin{align}
    \left\|J\left(\theta; w\right)\right\|_{2}
    &=
    \left\|
    \sum\limits_{z\in\mathcal{Z}}
    \text{L}\left(\theta; z, w\right)
    \nabla_\theta^{2}\ln\text{L}\left(\theta; z, w\right)
    \right\|_{2} \leq \nonumber \\
    &\leq
    \sum\limits_{z\in\mathcal{Z}}
    \text{L}\left(\theta;z , w\right)
    \left\|\nabla_\theta^{2}
    \ln\text{L}\left(\theta; z, w\right)\right\|_{2}.
\end{align}

Therefore, inequality (\ref{eq:finite_outcome_conditional_information_bound}) holds.

\subsection{Properties of the Fisher information matrix}

Evaluating (\ref{eq:finite_outcome_pointwise_score}), (\ref{eq:finite_outcome_pointwise_information}) and (\ref{eq:finite_outcome_conditional_information_outer_product}) at $\theta=\theta^0$ and taking into account the definitions of $s_i\left(\theta\right)$ and $H_i\left(\theta\right)$, for every $w\in\mathbb{R}^{n_W}$ we obtain:
\begin{align}
    \mathbb{E}\left(s_i\left(\theta^0\right)\mid W_i=w\right)
    &=0,\label{eq:finite_outcome_conditional_score}\\
    \mathbb{E}\left(
    s_i\left(\theta^0\right)s_i\left(\theta^0\right)^T
    \mid W_i=w\right)
    &=J\left(\theta^0;w\right) = -\mathbb{E}\left(H_i\left(\theta^0\right)\mid W_i=w\right).
    \label{eq:finite_outcome_conditional_information}
\end{align}

Notice that the conditional expectations in (\ref{eq:finite_outcome_conditional_score}) and (\ref{eq:finite_outcome_conditional_information}) are well defined and finite for every $w$, since they are evaluated as finite sums with respect to the conditional distribution of $Z_i$ given $W_i=w$.

To establish equality (\ref{eq:finite_outcome_score_mean}), suppose that $\mathbb{E}\left(\left\|s_i\left(\theta^0\right)\right\|_2\right)<\infty$. Since the absolute value of each element of the score vector does not exceed its Euclidean norm, all elements of the score vector are integrable. Consequently, applying the law of iterated expectations to (\ref{eq:finite_outcome_conditional_score}), we obtain:
\begin{align}
    \mathbb{E}\left(s_i\left(\theta^0\right)\right)
    &=\mathbb{E}\left(
    \underbrace{\mathbb{E}\left(
    s_i\left(\theta^0\right)\mid W_i\right)}
    _{=0\text{ by }(\ref{eq:finite_outcome_conditional_score})}
    \right)=0.
\end{align}
Thus, equality (\ref{eq:finite_outcome_score_mean}) holds without requiring integrability of the Hessian.

Next, suppose that $\mathbb{E}\left(\left\|s_i\left(\theta^0\right)\right\|_2^2\right)<\infty$. Using the Cauchy--Schwarz inequality, we obtain:
\begin{align}
    \mathbb{E}\left(\left\|s_i\left(\theta^0\right)\right\|_2\right)
    &\leq
    \sqrt{\mathbb{E}\left(
    \left\|s_i\left(\theta^0\right)\right\|_2^2\right)}
    <\infty.
\end{align}
Hence, equality (\ref{eq:finite_outcome_score_mean}) holds whenever the Fisher information matrix $I\left(\theta^0\right)$ is finite.

Moreover, since the absolute value of each element of the matrix $s_i\left(\theta^0\right)s_i\left(\theta^0\right)^T$ does not exceed $\left\|s_i\left(\theta^0\right)\right\|_2^2$, all elements of this matrix are integrable. Consequently, taking into account the definition of the Fisher information matrix in (\ref{eq:finite_outcome_information_definition}) and applying the law of iterated expectations, we obtain:
\begin{align}
    I\left(\theta^0\right)
    &=\mathbb{E}\left(
    s_i\left(\theta^0\right)s_i\left(\theta^0\right)^T
    \right) = \mathbb{E}\left(
    \underbrace{\mathbb{E}\left(
    s_i\left(\theta^0\right)s_i\left(\theta^0\right)^T
    \mid W_i\right)}
    _{=J\left(\theta^0;W_i\right)
    \text{ by }(\ref{eq:finite_outcome_conditional_information})}
    \right)=\nonumber\\
    &=\mathbb{E}\left(J\left(\theta^0;W_i\right)\right).
\end{align}
Thus, representation (\ref{eq:finite_outcome_information_representation}) holds whenever the Fisher information matrix $I\left(\theta^0\right)$ is finite.

Next, we show that integrability of the Hessian at the true parameter vector is sufficient for finiteness of the second moments of the score vector and the information equality (\ref{eq:finite_outcome_information_identity}). Specifically, suppose that $\mathbb{E}\left(\left\|H_i\left(\theta^0\right)\right\|_2\right)<\infty$. This condition ensures integrability of all elements of $H_i\left(\theta^0\right)$ and its trace, because:
\begin{align}
    \left|\operatorname{tr}\left(H_i\left(\theta^0\right)\right)\right|
    \leq n_\theta\left\|H_i\left(\theta^0\right)\right\|_2.
\end{align}

To establish finiteness of the second moments of the score vector, taking the trace of both sides of (\ref{eq:finite_outcome_conditional_information}) and applying the law of iterated expectations to the nonnegative random variable $\left\|s_i\left(\theta^0\right)\right\|_2^2$, we obtain:
\begin{align}\label{eq:finite_outcome_score_finite}
    \mathbb{E}\left(\left\|s_i\left(\theta^0\right)\right\|_2^2\right)
    &=\mathbb{E}\left(
    \underbrace{\mathbb{E}\left(
    \left\|s_{i}\left(\theta^0\right)\right\|_{2}^{2}
    \mid W_{i}\right)}
    _{\substack{=-\operatorname{tr}\left(
    \mathbb{E}\left(H_i\left(\theta^0\right)\mid W_i\right)\right)\\
    \text{by }(\ref{eq:finite_outcome_conditional_information})}}
    \right)=\nonumber\\
    &=-\mathbb{E}\left(
    \operatorname{tr}\left(H_i\left(\theta^{0}\right)\right)\right)
    \leq n_\theta
    \underbrace{\mathbb{E}\left(
    \left\|H_i\left(\theta^{0}\right)\right\|_2\right)}
    _{<\infty\text{ by assumption}}<\infty,
\end{align}
where the first equality follows from the law of iterated expectations, which is applicable since $\left\|s_i\left(\theta^0\right)\right\|_2^2$ is a nonnegative random variable, regardless of whether its expectation is finite. The second equality follows from linearity of the trace and the law of iterated expectations, which is applicable since $\operatorname{tr}\left(H_i\left(\theta^0\right)\right)$ is integrable.

Thus, inequality (\ref{eq:finite_outcome_score_moment_bound}) holds, which establishes finiteness of the second moments of the score vector and, therefore, finiteness of the Fisher information matrix $I\left(\theta^{0}\right)$.

Since the Fisher information matrix $I\left(\theta^0\right)$ is finite, equality (\ref{eq:finite_outcome_score_mean}) and representation (\ref{eq:finite_outcome_information_representation}) hold according to the results established above. Moreover, since all elements of $H_{i}\left(\theta^{0}\right)$ are integrable, taking into account representation (\ref{eq:finite_outcome_information_representation}) and applying the law of iterated expectations to (\ref{eq:finite_outcome_conditional_information}), we finally obtain:
\begin{align}
    I\left(\theta^0\right)
    &=\mathbb{E}\left(J\left(\theta^0;W_i\right)\right)=-\mathbb{E}\left(
    \underbrace{\mathbb{E}\left(
    H_i\left(\theta^0\right)\mid W_i\right)}
    _{=-J\left(\theta^0;W_i\right)
    \text{ by }(\ref{eq:finite_outcome_conditional_information})}
    \right)=-\mathbb{E}\left(H_i\left(\theta^0\right)\right),
\end{align}
which establishes the information equality (\ref{eq:finite_outcome_information_identity}).

\subsection{Positive definiteness of the Fisher information matrix}

To establish a necessary and sufficient condition for positive definiteness of information matrix $I\left(\theta^0\right)$, we express its quadratic form in terms of directional derivatives of the conditional probabilities. Since the following arguments rely on representation (\ref{eq:finite_outcome_information_representation}) rather than the information equality (\ref{eq:finite_outcome_information_identity}), we only suppose that information matrix $I\left(\theta^0\right)$ is finite, without requiring integrability of $H_{i}\left(\theta^0\right)$. Taking into account the definition of the conditional Fisher information matrix in (\ref{eq:finite_outcome_conditional_information_definition}) and representation (\ref{eq:finite_outcome_information_representation}), we obtain:
\begin{align}\label{eq:finite_outcome_information_quadratic_form}
    h^{T}I\left(\theta^{0}\right)h
    &= \mathbb{E}\left(
    h^{T}J\left(\theta^{0};W_{i}\right)h\right)=\nonumber\\
    &=\mathbb{E}\left(
    \sum\limits_{z\in\mathcal{Z}}
    \frac{
    \left[\underbrace{
    h^T\nabla_\theta\text{L}\left(\theta^0;z,W_i\right)
    }_{=D_h\text{L}\left(\theta^0;z,W_i\right)}\right]^2
    }{\text{L}\left(\theta^0;z,W_i\right)}
    \right)=\mathbb{E}\left(
    \sum\limits_{z\in\mathcal{Z}}
    \underbrace{
    \frac{\left[D_h\text{L}\left(\theta^0;z,W_i\right)\right]^2}
    {\text{L}\left(\theta^0;z,W_i\right)}
    }_{\geq 0\text{ since }\text{L}\left(\theta^0;z,W_i\right)>0}
    \right)\geq 0.
\end{align}

Since a nonnegative random variable has zero expectation if and only if it equals zero almost surely, and a finite sum of nonnegative terms equals zero if and only if each of its terms equals zero, according to (\ref{eq:finite_outcome_information_quadratic_form}) we obtain:
\begin{align}\label{eq:finite_outcome_information_zero}
    h^{T}I\left(\theta^{0}\right)h = 0
    \quad\iff \quad
    D_{h}\text{L}\left(\theta^0;z,W_i\right)=0
    \quad\text{almost surely for every }z\in\mathcal{Z}.
\end{align}

Hence, since $I\left(\theta^{0}\right)$ is symmetric and positive semidefinite by its definition, (\ref{eq:finite_outcome_information_zero}) implies that $I\left(\theta^0\right)\succ 0$ if and only if there is no nonzero column vector $h$ satisfying (\ref{eq:finite_outcome_rank_condition}).

Finally, to establish that condition (\ref{eq:finite_outcome_rank_condition}) may equivalently be formulated in terms of the support of $W_{i}$, suppose that the first derivatives of $\text{L}\left(\theta; z, w\right)$ with respect to $\theta$, evaluated at $\theta^{0}$, are continuous with respect to $w$. Consequently, for every $h\in\mathbb{R}^{n_{\theta}}$ and $z\in \mathcal{Z}$, the directional derivative $D_{h}\text{L}\left(\theta^{0}; z, w\right)$ is also continuous with respect to $w$.

Suppose that (\ref{eq:finite_outcome_rank_condition}) holds for some vector $h$, but there exist $z\in\mathcal{Z}$ and $w\in\operatorname{supp}\left(W_i\right)$ such that $D_{h}\text{L}\left(\theta^{0};z , w\right)\ne 0$. By continuity, there exists an open neighborhood $\mathcal{U}$ of $w$ such that $D_h\text{L}\left(\theta^{0}; z, v\right)\ne 0$ for every $v\in \mathcal{U}$. Hence, we have:
\begin{align}
    \mathbb{P}\left(D_h\text{L}\left(\theta^0;z,W_i\right)\ne 0\right)
    \geq
    \underbrace{\mathbb{P}\left(W_i\in\mathcal{U}\right)}
    _{>0\text{ since }w\in\operatorname{supp}\left(W_i\right)}
    >0,
\end{align}

The last inequality contradicts (\ref{eq:finite_outcome_rank_condition}). Consequently, (\ref{eq:finite_outcome_rank_condition}) implies (\ref{eq:finite_outcome_rank_support}). Conversely, since $W_{i}\in \operatorname{supp}\left(W_{i}\right)$ almost surely, (\ref{eq:finite_outcome_rank_support}) immediately implies (\ref{eq:finite_outcome_rank_condition}). This establishes the equivalence of these two conditions and completes the proof of Lemma~\ref{lemma:finite_outcome_information}.

\section{Proof of Lemma~\ref{lemma:finite_outcome_normality}}\label{app:finite_outcome_normality}

\subsection{Uniform convergence of the Hessian of the normalized sample log-likelihood}

Suppose that the conditions of Lemma~\ref{lemma:finite_outcome_normality} hold. The supremum in (\ref{eq:finite_outcome_hessian_envelope}) is measurable since $B$ is separable, $H_i\left(\theta\right)$ is measurable with respect to the observations and continuous with respect to $\theta$. Taking into account (\ref{eq:finite_outcome_hessian_envelope}), we obtain:
\begin{align}
    \mathbb{E}\left(\left\|H_i\left(\theta^0\right)\right\|_2\right)
    \leq\mathbb{E}\left(\sup\limits_{\theta\in B}
    \left\|H_i\left(\theta\right)\right\|_2\right)<\infty.
\end{align}
Consequently, according to Lemma~\ref{lemma:finite_outcome_information}, the Fisher information matrix $I\left(\theta^0\right)$ is finite and equalities (\ref{eq:finite_outcome_score_mean}) and (\ref{eq:finite_outcome_information_identity}) hold.

For convenience, introduce the following function:
\begin{align}
    G\left(\theta\right)
    &=\mathbb{E}\left(H_i\left(\theta\right)\right),
    \qquad \theta\in B.
\end{align}

First, according to (\ref{eq:finite_outcome_hessian_envelope}), for every $\theta\in B$ and every $j,t\in\{1,\ldots,n_\theta\}$ we obtain:
\begin{align}
    \mathbb{E}\left(\left|\left[H_i\left(\theta\right)\right]_{jt}\right|\right)
    &\leq\mathbb{E}\left(\left\|H_i\left(\theta\right)\right\|_2\right) \leq\mathbb{E}\left(
    \sup\limits_{\tilde{\theta}\in B}
    \left\|H_i\left(\tilde{\theta}\right)\right\|_2\right)<\infty.
\end{align}
Consequently, $G\left(\theta\right)$ is well defined on $B$.

Moreover, since $H_i\left(\theta\right)$ is continuous with respect to $\theta$ and every element of this matrix is bounded in absolute value by the integrable random variable $\sup_{\tilde{\theta}\in B}\left\|H_i\left(\tilde{\theta}\right)\right\|_2$, applying the dominated convergence theorem (Theorem~2.24 of \citealp{Folland1999}) to each element of $H_i\left(\theta\right)$, we obtain that $G\left(\theta\right)$ is continuous on $B$.

Next, recall that the observations are independent and identically distributed, the set $B$ is compact and each element of $H_i\left(\theta\right)$ is measurable with respect to the observations, continuous with respect to $\theta$ and bounded in absolute value by the aforementioned integrable random variable. Since $\mathcal{Z}$ is finite, the observations may be represented as elements of a finite-dimensional Euclidean space, extending the functions under consideration by zero outside the resulting observation space if necessary. Consequently, applying the uniform strong law of large numbers formulated in Theorem~2 of \citet{Jennrich1969} to each element of $H_i\left(\theta\right)$, for every $j,t\in\{1,\ldots,n_\theta\}$ we obtain:
\begin{align}
    \sup\limits_{\theta\in B}
    \left|\frac{1}{n}\sum\limits_{i=1}^{n}
    \left[H_i\left(\theta\right)\right]_{jt}
    -\left[G\left(\theta\right)\right]_{jt}\right|
    \xrightarrow{\text{a.s.}}0.
\end{align}
Consequently, taking into account finiteness of the number of elements of the Hessian and the fact that the spectral norm of an $n_\theta\times n_\theta$ matrix does not exceed $n_\theta$ times the maximum absolute value of its elements, we finally obtain:
\begin{align}\label{eq:finite_outcome_hessian_ulln}
    &\sup\limits_{\theta\in B}
    \left\|\nabla_\theta^{2}Q_{n}\left(\theta\right)
    -G\left(\theta\right)\right\|_2\leq n_{\theta}\max\limits_{1\leq j, t\leq n_{\theta}}
    \sup\limits_{\theta\in B}
    \left|\frac{1}{n}\sum\limits_{i=1}^{n}
    \left[H_i\left(\theta\right)\right]_{jt}
    -\left[G\left(\theta\right)\right]_{jt}\right|
    \xrightarrow{\text{a.s.}}0.
\end{align}

\subsection{Asymptotic normality of the maximum likelihood estimator}

To establish (\ref{eq:finite_outcome_normality}), suppose that $I\left(\theta^0\right)$ is positive definite. Taking into account (\ref{eq:finite_outcome_score_mean}), finiteness of $I\left(\theta^0\right)$ and independence and identical distribution of the observations, and applying the multivariate central limit theorem, we obtain:
\begin{align}\label{eq:finite_outcome_score_clt}
    \sqrt{n}\nabla_\theta Q_n\left(\theta^0\right)
    &=\frac{1}{\sqrt{n}}\sum\limits_{i=1}^{n}
    s_i\left(\theta^0\right)
    \xrightarrow{d}\text{N}\left(0,I\left(\theta^0\right)\right).
\end{align}

Next, recall that $B$ is a closed ball of positive radius centered at $\theta^0$ and contained in the interior of $\Theta$. Consequently, according to (\ref{eq:finite_outcome_consistency}), almost surely we have $\hat{\theta}^{\text{ML}}_n\in B$ for all sufficiently large $n$. For such $n$, according to the first-order necessary condition for a local maximum (Proposition~2.78 of \citealp{Folland2024}), we obtain:
\begin{align}
    \nabla_\theta Q_n\left(\hat{\theta}^{\text{ML}}_n\right)=0.
\end{align}

For every $t\in[0,1]$, denote:
\begin{align}
    \theta_n(t)
    =\theta^0+t\left(\hat{\theta}^{\text{ML}}_n-\theta^0\right).
\end{align}
Since $B$ is convex, whenever $\hat{\theta}^{\text{ML}}_n\in B$, we have $\theta_n(t)\in B$ for every $t\in[0,1]$. Consequently, applying Taylor's theorem with integral remainder, as formulated in Theorem~2.55 of \citealp{Folland2024} with $k=0$, to each element of $\nabla_\theta Q_n\left(\theta_n(t)\right)$, we obtain the following equality:
\begin{align}\label{eq:finite_outcome_score_taylor}
    0&=\nabla_\theta Q_n\left(\theta^0\right)
    +\int\limits_0^1
    \underbrace{\frac{d\nabla_\theta Q_n\left(\theta_n(t)\right)}{dt}}
    _{=\nabla_\theta^2Q_n\left(\theta_n(t)\right)
    \left(\hat{\theta}^{\text{ML}}_n-\theta^0\right)}dt=\nonumber\\
    &=\nabla_\theta Q_n\left(\theta^0\right)
    +\underbrace{\int\limits_0^1
    \nabla_\theta^2Q_n\left(\theta_n(t)\right)dt}
    _{=\overline{H}_n}
    \left(\hat{\theta}^{\text{ML}}_n-\theta^0\right).
\end{align}
For those $n$ for which $\hat{\theta}^{\text{ML}}_n\notin B$, define $\overline{H}_n$ to be the identity matrix of dimension $n_\theta$. This does not affect its asymptotic behavior since, almost surely, there are only finitely many such $n$. Notice that $\overline{H}_n$ is measurable with respect to the observations since, whenever $\hat{\theta}^{\text{ML}}_n\in B$, each element of the integral in (\ref{eq:finite_outcome_score_taylor}) is a limit of measurable Riemann sums.

Taking into account strong consistency of the maximum likelihood estimator, we obtain:
\begin{align}
    \sup\limits_{t\in[0,1]}
    \left\|\theta_n(t)-\theta^0\right\|_2
    &=\underbrace{\sup\limits_{t\in[0,1]}t}_{=1}
    \left\|\hat{\theta}^{\text{ML}}_n-\theta^0\right\|_2
    \xrightarrow{\text{a.s.}}0.
\end{align}

Consequently, by continuity of $G\left(\theta\right)$ at $\theta^0$, on the event on which the estimates are strongly consistent we obtain:
\begin{align}\label{eq:finite_outcome_expected_hessian_segment}
    \sup\limits_{t\in[0,1]}
    \left\|G\left(\theta_n(t)\right)
    -G\left(\theta^0\right)\right\|_2
    \xrightarrow{\text{a.s.}}0,
\end{align}
where the supremum is defined as zero whenever $\hat{\theta}^{\text{ML}}_n\notin B$.

Hence, taking into account (\ref{eq:finite_outcome_hessian_ulln}) and (\ref{eq:finite_outcome_expected_hessian_segment}), almost surely for all sufficiently large $n$ we obtain:
\begin{align}
    &\left\|\overline{H}_n-G\left(\theta^0\right)\right\|_2\leq \int\limits_0^1
    \left\|\nabla_\theta^2Q_n\left(\theta_n(t)\right)
    -G\left(\theta^0\right)\right\|_2dt\leq\nonumber\\
    \leq&\underbrace{\sup\limits_{\theta\in B}
    \left\|\nabla_\theta^2Q_n\left(\theta\right)
    -G\left(\theta\right)\right\|_2}
    _{\xrightarrow{\text{a.s.}}0}
    +\underbrace{\sup\limits_{t\in[0,1]}
    \left\|G\left(\theta_n(t)\right)
    -G\left(\theta^0\right)\right\|_2}
    _{\xrightarrow{\text{a.s.}}0}
    \xrightarrow{\text{a.s.}}0.
\end{align}

Therefore, taking into account (\ref{eq:finite_outcome_information_identity}), we obtain:
\begin{align}
    \overline{H}_n
    \xrightarrow{\text{a.s.}}
    \underbrace{G\left(\theta^0\right)}_{=-I\left(\theta^0\right)}.
\end{align}

Since inormation matrix $I\left(\theta^0\right)$ is positive definite, it is nonsingular. Consequently, almost surely $\overline{H}_n$ is nonsingular for all sufficiently large $n$ and, by continuity of matrix inversion on the set of nonsingular matrices, we obtain:
\begin{align}
    -\overline{H}_n^{-1}
    \xrightarrow{\text{a.s.}}I\left(\theta^0\right)^{-1},
\end{align}
where $\overline{H}_n^{-1}$ is defined as the zero matrix whenever $\overline{H}_n$ is singular.

Consequently, taking into account (\ref{eq:finite_outcome_score_taylor}) and (\ref{eq:finite_outcome_score_clt}) and applying Slutsky's theorem, we finally obtain:
\begin{align}
    \sqrt{n}\left(\hat{\theta}^{\text{ML}}_n-\theta^0\right)
    &=-\underbrace{\overline{H}_n^{-1}}
    _{\xrightarrow{\text{a.s.}}-I\left(\theta^0\right)^{-1}}
    \underbrace{\sqrt{n}\nabla_\theta Q_n\left(\theta^0\right)}
    _{\xrightarrow{d}\text{N}\left(0,I\left(\theta^0\right)\right)}
    \xrightarrow{d} \nonumber \\
    &\xrightarrow{d}\text{N}\left(\left(0, \ldots, 0\right)^{T},
    \underbrace{I\left(\theta^0\right)^{-1}
    I\left(\theta^0\right)I\left(\theta^0\right)^{-1}}
    _{=I\left(\theta^0\right)^{-1}}\right).
\end{align}
Here, the equality holds almost surely for all sufficiently large $n$. This establishes (\ref{eq:finite_outcome_normality}).

\subsection{Strong consistency of the estimator of the Fisher information matrix}

Finally, we establish strong consistency of the estimator of the Fisher information matrix without imposing positive definiteness of $I\left(\theta^0\right)$. Taking into account (\ref{eq:finite_outcome_information_identity}), (\ref{eq:finite_outcome_hessian_ulln}), continuity of $G\left(\theta\right)$ at $\theta^0$ and strong consistency of the maximum likelihood estimator, almost surely for all sufficiently large $n$ we obtain:
\begin{align}
    &\left\|-\frac{1}{n}\sum\limits_{i=1}^{n}
    H_i\left(\hat{\theta}^{\text{ML}}_n\right)
    -I\left(\theta^0\right)\right\|_2 = \left\|
    \nabla_\theta^2Q_n\left(\hat{\theta}^{\text{ML}}_n\right)
    -G\left(\theta^0\right)\right\|_2\leq\nonumber\\
    \leq&\underbrace{\sup\limits_{\theta\in B}
    \left\|\nabla_\theta^2Q_n\left(\theta\right)
    -G\left(\theta\right)\right\|_2}
    _{\xrightarrow{\text{a.s.}}0}
    +\underbrace{\left\|G\left(\hat{\theta}^{\text{ML}}_n\right)
    -G\left(\theta^0\right)\right\|_2}
    _{\xrightarrow{\text{a.s.}}0}
    \xrightarrow{\text{a.s.}}0.
\end{align}
Consequently, defining the estimator of the Fisher information matrix according to any measurable convention whenever $\hat{\theta}^{\text{ML}}_n\notin\mathcal{D}_0$ does not affect its asymptotic behavior, since almost surely $\hat{\theta}^{\text{ML}}_n\in B\subseteq\mathcal{D}_0$ for all sufficiently large $n$. This establishes (\ref{eq:finite_outcome_information_consistency}) and completes the proof of Lemma~\ref{lemma:finite_outcome_normality}.

\section{Verification of Example~\ref{ex:four}}\label{app:geometry}

\subsection{Verification of condition~\ref{ass:single}}

For every $k\in\{2, \ldots, n_{Z}\}$, consider the following row vector:
\begin{align}
    v = \left(t_{k}, -1, 0, 0\right).
\end{align}

Notice that for every $l\in\{1, \ldots, k\}$, we obtain:
\begin{align}
    v\gamma_l^{(c),0} &= \left(t_{k}, -1, 0, 0\right)
    \begin{bmatrix}
        1 \\ t_{l} \\ t_{l}^{2} \\ t_{l}^{3}
    \end{bmatrix}
    = t_{k} - t_{l}
    \begin{cases}
        =0,\text{ if }l = k,\\
        >0,\text{ if }l < k,
    \end{cases},
\end{align}
where the strict inequality follows from the fact that $t_{1} < \cdots < t_{n_Z}$. Thus, condition~\ref{ass:single} holds.

\subsection{Verification of condition~\ref{ass:pair}}

For every $k\in\{2, \ldots, n_{Z}\}$ and $j < k$, consider the following row vector:
\begin{align}
    v = \left(t_{j}^{2} t_{k}, -2t_{j} t_{k} - t_{j}^{2},t_{k} + 2t_{j}, -1\right).
\end{align}

Noticet that for every $l\in\{1,\ldots,k\}$, we obtain:
\begin{align}
    v\gamma_l^{(c),0}
    &=\left(t_{j}^{2}t_{k}, -2t_{j} t_{k} - t_{j}^{2}, t_{k} + 2t_{j}, -1\right)
    \begin{bmatrix}
        1 \\ t_{l} \\t_{l}^{2} \\ t_{l}^{3}
    \end{bmatrix}=\nonumber\\
    &=t_{j}^{2} t_{k} - \left(2t_{j} t_{k} + t_{j}^{2}\right)t_{l} 
    + \left(t_{k} + 2t_{j}\right)t_{l}^{2} - t_{l}^{3} = \nonumber \\
    &=\underbrace{\left(t_{l} - t_{j}\right)^{2}}_{\geq 0}
    \underbrace{\left(t_{k} - t_{l}\right)}_{\geq 0}
    \begin{cases}
        =0,\text{ if }l\in\{j, k\},\\
        >0,\text{ if }l<k\text{ and }l\ne j.
    \end{cases}
\end{align}

Thus, condition~\ref{ass:pair} holds.

\subsection{Robustness to perturbations of the regression coefficients}

Let $\widetilde{\gamma}_1^{(c), 0}, \ldots, 
\widetilde{\gamma}_{n_Z}^{(c), 0}$ denote perturbed coefficient vectors. Below we show that Conditions~\ref{ass:single} and \ref{ass:pair} remain satisfied whenever these vectors are sufficiently close to the corresponding coefficient vectors considered in Example~\ref{ex:four}.

First, notice that every coefficient vector $\gamma_{k}^{(c), 0}$ considered in Example~\ref{ex:four} is nonzero, since its first element equals one. Moreover, for every $j < k$, the vectors $\gamma_{j}^{(c), 0}$ and $\gamma_{k}^{(c), 0}$ are linearly independent, since:
\begin{align}
    \det
    \begin{pmatrix}
        1     & 1      \\
        t_{j} & t_{k}
    \end{pmatrix}
    = t_{k} - t_{j} > 0.
\end{align}

Consider an arbitrary equality restriction in (\ref{eq:single}) or a pair of equality restrictions in (\ref{eq:pair}) and introduce the following matrices:
\begin{align}
    G &=
    \begin{cases}
        \gamma_k^{(c),0},
        &\text{for Condition~\ref{ass:single}},\\
        \begin{bmatrix}
            \gamma_{j}^{(c),0}&\gamma_{k}^{(c), 0}
        \end{bmatrix},
        &\text{for Condition~\ref{ass:pair}},
    \end{cases}\\
    \widetilde{G}&=
    \begin{cases}
        \widetilde{\gamma}_{k}^{(c), 0},
        &\text{for Condition~\ref{ass:single}},\\
        \begin{bmatrix}
            \widetilde{\gamma}_{j}^{(c), 0}&
            \widetilde{\gamma}_{k}^{(c), 0}
        \end{bmatrix},
        &\text{for Condition~\ref{ass:pair}}.
    \end{cases}
\end{align}

Since $\gamma_{k}^{(c), 0}$ is nonzero and the vectors $\gamma_{j}^{(c), 0}$ and $\gamma_{k}^{(c),0}$ are linearly independent for $j < k$, the matrix $G$ has full column rank in both cases. Hence, the matrix $G^{T} G$ is positive definite. Since the set of positive definite matrices is open, matrix $\widetilde{G}^T\widetilde{G}$ is also positive definite whenever the perturbed coefficient vectors are sufficiently close to the original ones.

Let $v$ be the row vector constructed in the corresponding preceding subsection, so that $vG = 0$ and all the corresponding strict inequalities in (\ref{eq:single}) or (\ref{eq:pair}) are satisfied. Consider the following row vector:
\begin{align}
    \widetilde{v} = v\left[
        I_{4} - \widetilde{G}
        \left(\widetilde{G}^{T}\widetilde{G}\right)^{-1}
        \widetilde{G}^{T}
    \right],
\end{align}
This vector is the orthogonal projection of $v$ onto the space of row vectors satisfying the perturbed equality restrictions. Indeed, we have:
\begin{align}
    \widetilde{v}\widetilde{G} &= v\left[
        \widetilde{G} - \widetilde{G}
        \underbrace{
            \left(\widetilde{G}^{T}\widetilde{G}\right)^{-1}
            \widetilde{G}^{T}\widetilde{G}
        }_{=I}
    \right] = 0.
\end{align}
Thus, the perturbed equality restrictions are satisfied exactly.

Furthermore, taking into account the continuity of matrix multiplication and inversion on the set of nonsingular matrices, we obtain:
\begin{align}
    \lim_{\widetilde{G}\to G}\widetilde{v} 
    &= v\left[
        I_{4} - G\left(G^{T}G\right)^{-1}G^{T}
    \right] = \nonumber \\
    &= v - \underbrace{vG}_{=0}
        \left(G^{T}G\right)^{-1}G^{T} = v.
\end{align}

Hence, for every index $l$ associated with a strict inequality in the considered condition, we obtain:
\begin{align}
    \widetilde{v}\widetilde{\gamma}_l^{(c),0}
    &= \underbrace{\widetilde{v}
    }_{\to v}\underbrace{
        \widetilde{\gamma}_l^{(c),0}
    }_{\to\gamma_l^{(c),0}}
    \longrightarrow
    \underbrace{v\gamma_l^{(c),0}
    }_{>0}
\end{align}
as the perturbed coefficient vectors converge to their original values. Thus, the strict inequalities are also satisfied whenever the perturbations are sufficiently small.

Finally, since for any fixed finite $n_{Z}$ the number of equality restrictions and strict inequalities in (\ref{eq:single}) and (\ref{eq:pair}) is finite, all these conditions remain satisfied simultaneously in a sufficiently small open neighborhood of the coefficient vectors considered in Example~\ref{ex:four}.

\subsection{Minimal number of continuous regressors}

Suppose that Condition~\ref{ass:geometry} holds and $n_{Z}\geq 5$. Below we show that the vectors $\gamma_{1}^{(c),0}, \ldots, \gamma_{4}^{(c), 0}$ are linearly independent. Specifically, consider any constants $a_{1}, \ldots, a_{4}\in\mathbb{R}$ satisfying:
\begin{align}\label{eq:four_linear_combination}
    \sum\limits_{l=1}^{4}a_{l}\gamma_{l}^{(c), 0} = 0.
\end{align}

According to Condition~\ref{ass:pair}, for every $j\in\{1 ,2, 3\}$ there exists a row vector $v_j$ such that:
\begin{align}
    v_j\gamma_j^{(c),0}
    &=v_j\gamma_4^{(c),0}=0,\\
    v_j\gamma_l^{(c),0}
    &>0,\quad l\in\{1,2,3\}, \quad l\ne j.
\end{align}

Premultiplying (\ref{eq:four_linear_combination}) by $v_{1}$, $v_{2}$ and $v_{3}$, respectively, we obtain the following equalities:
\begin{align}
    a_{2}\underbrace{v_{1}\gamma_{2}^{(c), 0}}_{>0}
    + a_{3}\underbrace{v_{1}\gamma_{3}^{(c), 0}}_{>0}
    &=0,\label{eq:four_sign_1}\\
    a_{1}\underbrace{v_{2}\gamma_{1}^{(c), 0}}_{>0}
    + a_{3}\underbrace{v_{2}\gamma_{3}^{(c), 0}}_{>0}
    &=0,\label{eq:four_sign_2}\\
    a_{1}\underbrace{v_{3}\gamma_{1}^{(c), 0}}_{>0}
    + a_{2}\underbrace{v_{3}\gamma_{2}^{(c), 0}}_{>0}
    &=0.\label{eq:four_sign_3}
\end{align}

The coefficient matrix of the system of linear equations (\ref{eq:four_sign_1})--(\ref{eq:four_sign_3}) has zero diagonal and strictly positive off-diagonal elements $b_{jl}$. Hence, its determinant is strictly positive:
\begin{align*}
    \det
    \begin{pmatrix}
        0      & b_{12} & b_{13} \\
        b_{21} & 0      & b_{23} \\
        b_{31} & b_{32} & 0
    \end{pmatrix}
    =b_{12}b_{23}b_{31}+b_{13}b_{21}b_{32}>0.
\end{align*}

Thus, we have $a_{1} = a_{2} = a_{3} = 0$ and, according to (\ref{eq:four_linear_combination}), we obtain the following equality:
\begin{align}
    a_{4}\gamma_{4}^{(c),0} = 0.
\end{align}

Furthermore, Condition~\ref{ass:single} for $k = 5$ implies that there exists a row vector $v$ such that $v\gamma_{4}^{(c), 0} > 0$. Consequently, $\gamma_{4}^{(c), 0}\ne 0$, implying that $a_{4} = 0$.

Thus, Condition~\ref{ass:geometry} for $n_{Z}\geq 5$ implies linear independence of $\gamma_{1}^{(c), 0}, \ldots, \gamma_{4}^{(c), 0}$. Consequently, $n_{W}^{(c)}\geq 4$. Combined with Example~\ref{ex:four}, this establishes that four is the smallest number of continuous regressors for which Condition~\ref{ass:geometry} can hold for an arbitrary number of binary equations.

\section{Proof of Lemma~\ref{lemma:prefix_injective}}\label{app:injectivity}

First, we exploit real analyticity to extend equality of the sequential probabilities beyond the regressor support for a fixed realization of $W_i^{(d)}$. We then employ Conditions~\ref{ass:single} and \ref{ass:pair} to isolate univariate and bivariate probabilities, respectively, and thereby identify the linear indices for this fixed realization and the correlation coefficients. Finally, we employ Condition~\ref{ass:span} to establish identification of the regression coefficients.

\subsection{Extension of the equality beyond the support of the regressors}

Denote by $\bar{w}^{(d)}$ the fixed vector of values of the remaining regressors specified in Condition~\ref{ass:support} of Assumption~\ref{ass:id}. For every $k\in\{1,\ldots,n_Z\}$, define the following function:
\begin{align}
    g_k\left(w^{(c)}\right)=
    p_k\left(\theta^0;\left(w^{(c)},\bar{w}^{(d)}\right)\right)
    -p_k\left(\tilde{\theta};\left(w^{(c)},\bar{w}^{(d)}\right)\right).
\end{align}
According to Lemma~\ref{lemma:mvn_cdf_analytic}, the MVN CDF is real analytic with respect to its arguments. Since these arguments are affine functions of $w^{(c)}$ for a fixed $\bar{w}^{(d)}$, by Proposition~2.2.8 of \citet{Krantz2002} the function $g_k\left(w^{(c)}\right)$ is real analytic on $\mathbb{R}^{n_W^{(c)}}$ as the difference of two compositions of real analytic functions. 

According to equality (\ref{eq:prefixequal}) from the statement of the lemma, for every $w^{(c)}$ such that $\left(w^{(c)},\bar{w}^{(d)}\right)\in\operatorname{supp}\left(W_i\right)$, we have:
\begin{align}
    g_{k}\left(w^{(c)}\right) = 0.
\end{align}
Since, according to Condition~\ref{ass:support} of Assumption~\ref{ass:id}, this set contains a nonempty open subset of $\mathbb{R}^{n_W^{(c)}}$, the real analytic function $g_k\left(w^{(c)}\right)$ equals zero on this subset. Therefore, according to the identity theorem for real analytic functions\footnote{For example, see Corollary~1.2.6 of \citet{Krantz2002} for the univariate case. The result extends to the multivariate case on $\mathbb{R}^{m}$ by considering restrictions of the function to straight lines passing through a point in the nonempty open subset. Each such restriction is a real analytic function of one variable that equals zero on a nonempty open interval and, consequently, on the entire real line.}, we obtain:
\begin{align}
    g_k\left(w^{(c)}\right)=0,\qquad
    \forall\,w^{(c)}\in\mathbb{R}^{n_W^{(c)}},\quad
    \forall\,k\in\{1,\ldots,n_Z\}.
\end{align}

Consequently, according to the definition of $g_k\left(\cdot\right)$, for every $w^{(c)}\in\mathbb{R}^{n_W^{(c)}}$ and $k\in\{1,\ldots,n_Z\}$, we have:
\begin{align}\label{eq:prefixequal_extended}
    p_k\left(\theta^0;\left(w^{(c)},\bar{w}^{(d)}\right)\right)
    =p_k\left(\tilde{\theta};\left(w^{(c)},\bar{w}^{(d)}\right)\right).
\end{align}

\subsection{Identification of the linear indices for a fixed realization of the remaining regressors}

Below, we show that for every $k\in\{1,\ldots,n_Z\}$ and $w=\left(w^{(c)},\bar{w}^{(d)}\right)\in\mathbb{R}^{n_W}$, we have:
\begin{align}\label{eq:indexequal}
    w\tilde{\gamma}_k=w\gamma_k^0.
\end{align}

First, consider the case $k = 1$. According to equality (\ref{eq:prefixequal_extended}), we obtain:
\begin{align}
    \Phi_1\left(w\gamma_1^0;1\right)
    =p_1\left(\theta^0;w\right)
    =p_1\left(\tilde{\theta};w\right)
    =\Phi_1\left(w\tilde{\gamma}_1;1\right).
\end{align}
Hence, since the standard normal CDF is strictly increasing, we have $w \tilde{\gamma}_{1} = w \gamma_{1}^{0}$.

Next, consider any $k\in\{2,\ldots,n_Z\}$. For every admissible parameter vector $\theta$ and any $w\in\mathbb{R}^{n_W}$, we have:
\begin{align}\label{eq:marginal_prefix_bound}
    0
    &\leq\Phi_1\left(w\gamma_k;1\right)
    -p_k\left(\theta;w\right) = \nonumber\\
    &=\mathbb{P}_\theta\left(
    Z_{ki}^{*}=1,\;
    \bigcup\limits_{l=1}^{k-1}\left\{Z_{li}^{*}=0\right\}
    \mid W_i=w\right)\leq \nonumber\\
    &\leq1-p_{k-1}\left(\theta;w\right).
\end{align}

Consequently, we obtain the following inequalities:
\begin{align}\label{eq:marginal_prefix_interval}
    p_k\left(\theta;w\right)
    \leq\Phi_1\left(w\gamma_k;1\right)
    \leq p_k\left(\theta;w\right)+1-p_{k-1}\left(\theta;w\right).
\end{align}

Consider arbitrary $w=\left(w^{(c)},\bar{w}^{(d)}\right)\in\mathbb{R}^{n_W}$ and the row vector $v$ satisfying Condition~\ref{ass:single} of Assumption~\ref{ass:id} for the considered $k$. For every $s\geq 0$, define the following row vector:
\begin{align}
    w(s)=\left(w^{(c)}+sv,\bar{w}^{(d)}\right).
\end{align}

According to Condition~\ref{ass:single} of Assumption~\ref{ass:id}, we have:
\begin{align}\label{eq:index_ray}
    w(s)\gamma_l^0
    =w\gamma_l^0+sv\gamma_l^{(c),0}
    \begin{cases}
        \to\infty\text{ as }s\to \infty,&\text{ if }l < k \\
        =w\gamma_{k}^{0},&\text{ if }l = k
    \end{cases}.
\end{align}

By using this condition, we obtain:
\begin{align}\label{eq:prefix_failure_limit}
    0&\leq 1-p_{k-1}\left(\theta^0;w(s)\right)=\nonumber\\
    &=1-\mathbb{P}_{\theta^0}\left(
    Z_{1i}^{*}=\cdots=Z_{(k-1)i}^{*}=1\mid W_i=w(s)\right)=\nonumber\\
    &=\mathbb{P}_{\theta^0}\left(
    \underbrace{\bigcup\limits_{l=1}^{k-1}\left\{Z_{li}^{*}=0\right\}}
    _{\text{De Morgan's law}}
    \mid W_i=w(s)\right)\leq\nonumber\\
    &\leq\underbrace{\sum\limits_{l=1}^{k-1}
    \mathbb{P}_{\theta^0}\left(Z_{li}^{*}=0\mid W_i=w(s)\right)}
    _{\substack{\text{Union bound}\\
    \mathbb{P}\left(\bigcup_{l=1}^{k-1}A_l\right)
    \leq\sum_{l=1}^{k-1}\mathbb{P}\left(A_l\right)}}=\nonumber\\
    &=\sum\limits_{l=1}^{k-1}
    \left[1-\Phi_1\left(w(s)\gamma_l^0;1\right)\right]=\sum\limits_{l=1}^{k-1}
    \underbrace{\left[1-\Phi_1\left(w\gamma_l^0+sv\gamma_l^{(c),0};1\right)\right]}
    _{\substack{\to 0\text{ as }s\to\infty\text{ since }v\gamma_l^{(c),0}>0\\
    \text{according to Condition~\ref{ass:single}}}}
    \xrightarrow[s\to\infty]{}0.
\end{align}

Taking into account inequalities (\ref{eq:marginal_prefix_interval}) and equalities (\ref{eq:prefixequal_extended}), we obtain:
\begin{align}
    &p_{k}\left(\theta^{0}; w(s)\right)
    \leq\Phi_{1}\left(w(s)\gamma_{k}^{0}; 1\right)
    \leq p_{k}\left(\theta^{0}; w(s)\right) + 1-p_{k-1}\left(\theta^{0}; w(s)\right),\\
    &p_{k}\left(\theta^{0}; w(s)\right)
    \leq\Phi_{1}\left(w(s)\tilde{\gamma}_{k}; 1\right)
    \leq p_{k}\left(\theta^{0}; w(s)\right) + 1 - p_{k-1}\left(\theta^{0}; w(s)\right).
\end{align}

Hence, both $\Phi_1\left(w(s)\gamma_k^0;1\right)$ and $\Phi_1\left(w(s)\tilde{\gamma}_k;1\right)$ belong to the same interval, implying that:
\begin{align}\label{eq:idray}
    0\leq&
    \left|\Phi_1\left(w(s)\tilde{\gamma}_k;1\right)
    -\Phi_1\left(w(s)\gamma_k^0;1\right)\right|
    \leq\underbrace{1-p_{k-1}\left(\theta^0;w(s)\right)}
    _{\substack{\to 0\text{ as }s\to\infty\\
    \text{according to }(\ref{eq:prefix_failure_limit})}}.
\end{align}

Consequently, we obtain:
\begin{align}\label{eq:cdf_limit}
    \lim\limits_{s\to\infty}\Phi_1\left(w\tilde{\gamma}_k+sv\tilde{\gamma}_k^{(c)};1\right)
    &=\lim\limits_{s\to\infty}\Phi_1\left(w(s)\tilde{\gamma}_k;1\right)=\nonumber\\
    &=\underbrace{\lim\limits_{s\to \infty}\left[
    \Phi_{1}\left(w(s)\tilde{\gamma}_{k}; 1\right)
    -\Phi_{1}\left(w(s)\gamma_k^0;1\right)\right]}
    _{\substack{=0\text{ according to}\\
    \text{inequality }(\ref{eq:idray})}}+\nonumber\\
    &+\underbrace{\lim\limits_{s\to \infty}
    \Phi_1\left(w(s)\gamma_{k}^{0}; 1\right)}
    _{\substack{w(s)\gamma_{k}^{0} = w\gamma_k^0\\
    \text{according to }(\ref{eq:index_ray})}}=\nonumber\\
    &=\Phi_{1}\left(w \gamma_{k}^{0}; 1\right).
\end{align}

Since $\Phi_1\left(w\gamma_{k}^{0}; 1\right)\in \left(0,1\right)$, applying the inverse of the standard normal CDF to both sides of equality (\ref{eq:cdf_limit}) and taking into account that this inverse is continuous on $\left(0,1\right)$, we obtain:
\begin{align}
    \lim\limits_{s\to\infty}
    \left(w\tilde{\gamma}_k+sv\tilde{\gamma}_k^{(c)}\right)
    &=\lim\limits_{s\to\infty}
    \Phi_1^{-1}\left(\Phi_{1}\left(w\tilde{\gamma}_{k}+sv\tilde{\gamma}_k^{(c)};1\right);1\right)=\nonumber\\
    &=\underbrace{\Phi_{1}^{-1}\left(
    \lim\limits_{s\to\infty}
    \Phi_1\left(w\tilde{\gamma}_{k} + sv\tilde{\gamma}_k^{(c)};1\right);1\right)}
    _{\text{By continuity of }\Phi_{1}^{-1}\left(\cdot; 1\right)\text{ on }(0,1)}=\nonumber\\
    &=\Phi_1^{-1}\left(\Phi_1\left(w\gamma_k^0;1\right); 1\right)
    =w\gamma_k^0.
\end{align}

Since the right-hand side of this equality is finite, whereas the left-hand side diverges to either $-\infty$ or $\infty$ whenever $v\tilde{\gamma}_k^{(c)}\ne 0$, we obtain:
\begin{align}
    v\tilde{\gamma}_k^{(c)}=0,\qquad
    w\tilde{\gamma}_k=w\gamma_k^0.
\end{align}

Since $k\in\{2,\ldots,n_Z\}$ and $w^{(c)}\in\mathbb{R}^{n_W^{(c)}}$ were chosen arbitrarily, and equality (\ref{eq:indexequal}) has already been established for $k=1$, this equality holds for every $k\in\{1,\ldots,n_Z\}$ and $w=\left(w^{(c)},\bar{w}^{(d)}\right)\in\mathbb{R}^{n_W}$.

\subsection{Identification of the correlation coefficients}

Below, we show that $\tilde{\Sigma}=\Sigma^0$. Consider any $k\in\{2,\ldots,n_Z\}$, $j\in\{1,\ldots,k-1\}$ and $w=\left(w^{(c)},\bar{w}^{(d)}\right)\in\mathbb{R}^{n_W}$. Moreover, consider a row vector $v$ satisfying Condition~\ref{ass:pair} of Assumption~\ref{ass:id} for the considered $j$ and $k$. For every $s\geq 0$, define the following row vector:
\begin{align}
    w(s)=\left(w^{(c)}+sv,\bar{w}^{(d)}\right).
\end{align}

Taking into account Condition~\ref{ass:pair} of Assumption~\ref{ass:id} and equality (\ref{eq:indexequal}), for every $l\in\{1,\ldots,k\}$ we obtain:
\begin{align}\label{eq:pair_index_ray}
    \begin{aligned}
        w(s)\tilde{\gamma}_l=w(s)\gamma_l^0
        &=w\gamma_l^0+sv\gamma_l^{(c),0}\begin{cases}
            =w\gamma_l^0,&\text{ if }l\in\{j,k\},\\
            \to\infty\text{ as }s\to\infty,&\text{ if }l\notin\{j,k\}.
        \end{cases}
    \end{aligned}
\end{align}

Taking into account equalities (\ref{eq:prefixequal_extended}) and (\ref{eq:indexequal}), we obtain:
\begin{align}\label{eq:cdf_equal_indices}
    \Phi_k\left(w(s)\gamma_1^0,\ldots,w(s)\gamma_k^0;\Sigma_k^0\right)
    &=\Phi_k\left(w(s)\tilde{\gamma}_1,\ldots,w(s)\tilde{\gamma}_k;\tilde{\Sigma}_k\right)=\nonumber\\
    &=\underbrace{\Phi_k\left(w(s)\gamma_1^0,\ldots,w(s)\gamma_k^0;\tilde{\Sigma}_k\right)}
    _{\substack{w(s)\tilde{\gamma}_l=w(s)\gamma_l^0,\quad l\in\{1,\ldots,k\}\\
    \text{according to }(\ref{eq:indexequal})}}.
\end{align}

Taking into account (\ref{eq:pair_index_ray}) and applying Lemma~\ref{lemma:gaussian_ray} with $K=\{j, k\}$, we obtain:
\begin{align}\label{eq:reducedcdf}
    \Phi_2\left(w\gamma_j^0,w\gamma_k^0;
    \begin{bmatrix}
        1&\rho_{jk}^0\\
        \rho_{jk}^0&1
    \end{bmatrix}\right)&=\underbrace{\lim\limits_{s\to\infty}
    \Phi_k\left(w(s)\gamma_1^0,\ldots,w(s)\gamma_k^0;\Sigma_k^0\right)}
    _{\substack{\text{Equality }(\ref{eq:ray_probability})\\
    \text{of Lemma~\ref{lemma:gaussian_ray}}}}=\nonumber\\
    &=\underbrace{\lim\limits_{s\to\infty}
    \Phi_k\left(w(s)\gamma_1^0,\ldots,w(s)\gamma_k^0;\tilde{\Sigma}_k\right)}
    _{\text{Equality }(\ref{eq:cdf_equal_indices})}=\nonumber\\
    &=\underbrace{\Phi_2\left(w\gamma_j^0,w\gamma_k^0;
    \begin{bmatrix}
        1&\tilde{\rho}_{jk}\\
        \tilde{\rho}_{jk}&1
    \end{bmatrix}\right)}
    _{\substack{\text{Equality }(\ref{eq:ray_probability})\\
    \text{of Lemma~\ref{lemma:gaussian_ray}}}}.
\end{align}

According to Plackett's reduction formula (\ref{eq:plackett}), for every $\rho\in(-1,1)$ we have:
\begin{align}
    \frac{\partial}{\partial\rho}
    \Phi_2\left(w\gamma_j^0,w\gamma_k^0;
    \begin{bmatrix}
        1&\rho\\
        \rho&1
    \end{bmatrix}\right)
    =\phi_2\left(w\gamma_j^0,w\gamma_k^0;
    \begin{bmatrix}
        1&\rho\\
        \rho&1
    \end{bmatrix}\right)>0.
\end{align}
Consequently, the bivariate normal CDF is strictly increasing with respect to the correlation coefficient on $(-1,1)$ for any fixed values of its arguments. Hence, equality (\ref{eq:reducedcdf}) implies $\tilde{\rho}_{jk}=\rho_{jk}^0$. Since $j$ and $k$ were chosen arbitrarily and the variances of the random errors are normalized to one, we finally obtain:
\begin{align}\label{eq:identified_sigma}
    \tilde{\Sigma}=\Sigma^0.
\end{align}

\subsection{Identification of the regression coefficients}

Below, we show that $\tilde{\gamma}_j=\gamma_j^0$ for every $j\in\{1,\ldots,n_Z\}$. To this end, we first extend the equality of the linear indices established in (\ref{eq:indexequal}) for a fixed realization of the remaining regressors to every $w\in\operatorname{supp}\left(W_i\right)$.

Consider any $w\in\operatorname{supp}\left(W_i\right)$ and suppose, by contradiction, that $w\tilde{\gamma}_j\ne w\gamma_j^0$ for at least one $j\in\{1,\ldots,n_Z\}$. Denote by $k$ the smallest index for which this inequality holds:
\begin{align}\label{eq:first_unequal_index}
    k=\min\left\{j\in\{1,\ldots,n_Z\}:w\tilde{\gamma}_j\ne w\gamma_j^0\right\}.
\end{align}
Consequently, for every $l\in\{1,\ldots,k-1\}$ we have:
\begin{align}
    w\tilde{\gamma}_l=w\gamma_l^0.
\end{align}
Taking into account equalities (\ref{eq:prefixequal}) and (\ref{eq:identified_sigma}), we obtain:
\begin{align}\label{eq:cdf_equal_induction}
    \Phi_k\left(w\gamma_1^0,\ldots,w\gamma_{k-1}^0,w\gamma_k^0;\Sigma_k^0\right)&=\underbrace{p_k\left(\theta^0;w\right)
    =p_k\left(\tilde{\theta};w\right)}
    _{\text{Equality }(\ref{eq:prefixequal})}=\nonumber\\
    &=\Phi_k\left(w\tilde{\gamma}_1,\ldots,w\tilde{\gamma}_{k-1},w\tilde{\gamma}_k;\tilde{\Sigma}_k\right)=\nonumber\\
    &=\Phi_k\left(
    \underbrace{w\gamma_1^0,\ldots,w\gamma_{k-1}^0}
    _{\substack{\text{Coincide with }w\tilde{\gamma}_1,\ldots, w\tilde{\gamma}_{k-1}\\
    \text{by the definition of }k\text{ in }(\ref{eq:first_unequal_index})}},
    w\tilde{\gamma}_k;
    \underbrace{\Sigma_k^0}
    _{\text{Equality }(\ref{eq:identified_sigma})}\right),
\end{align}
where for $k=1$ the arguments corresponding to the preceding selection equations are absent.

Since, according to (\ref{eq:threshold}), the MVN CDF is strictly increasing with respect to each of its arguments for fixed values of the other arguments and the covariance matrix, equality (\ref{eq:cdf_equal_induction}) implies $w\tilde{\gamma}_k=w\gamma_k^0$, which contradicts the definition of $k$ in (\ref{eq:first_unequal_index}). Therefore, for every $j\in\{1,\ldots,n_Z\}$ and $w\in\operatorname{supp}\left(W_i\right)$ we have:
\begin{align}\label{eq:indexequal_support}
    w\left(\tilde{\gamma}_j-\gamma_j^0\right)=0.
\end{align}

According to Condition~\ref{ass:span} of Assumption~\ref{ass:id}, we have $\operatorname{span}\left(\operatorname{supp}\left(W_i\right)\right)=\mathbb{R}^{n_W}$. Consequently, there exist $n_W$ linearly independent elements $w^{(1)},\ldots,w^{(n_W)}$ of $\operatorname{supp}\left(W_i\right)$ such that any row vector $a\in\mathbb{R}^{n_W}$ can be represented as their linear combination with some coefficients $c_l\in\mathbb{R}$, $l\in\{1,\ldots,n_W\}$:
\begin{align}
    a = \sum\limits_{l = 1}^{n_W}c_{l}w^{(l)}.
\end{align} 
Therefore, for every $j\in\{1,\ldots,n_Z\}$, we obtain:
\begin{align}
    a\left(\tilde{\gamma}_j-\gamma_j^0\right)
    =\left(\sum\limits_{l=1}^{n_W}c_lw^{(l)}\right)
    \left(\tilde{\gamma}_j-\gamma_j^0\right)=\sum\limits_{l=1}^{n_W}c_l
    \underbrace{w^{(l)}\left(\tilde{\gamma}_j-\gamma_j^0\right)}
    _{\substack{=0\text{ according to}\\
    (\ref{eq:indexequal_support})}}=0.
\end{align}
Since this equality holds for every $a\in\mathbb{R}^{n_W}$, substituting $a=\left(\tilde{\gamma}_j-\gamma_j^0\right)^T$, we obtain:
\begin{align}
    \left(\tilde{\gamma}_j-\gamma_j^0\right)^T
    \left(\tilde{\gamma}_j-\gamma_j^0\right)
    =\left\|\tilde{\gamma}_j-\gamma_j^0\right\|^2=0.
\end{align}
Consequently, for every $j\in\{1,\ldots,n_Z\}$, we have:
\begin{align}\label{eq:identified_gamma}
    \tilde{\gamma}_j=\gamma_j^0.
\end{align}

Finally, combining equalities (\ref{eq:identified_sigma}) and (\ref{eq:identified_gamma}), we obtain $\tilde{\theta}=\theta^0$.

\section{Proof of Lemma~\ref{lemma:prefix_rank}}\label{app:rank}

\subsection{Extension of the equality beyond the support of the regressors}

In accordance with the representation of the parameter vector in (\ref{eq:theta}), denote by $h_j\in\mathbb{R}^{n_W}$ the column vector of elements of $h$ corresponding to $\gamma_j$, $j\in\{1,\ldots,n_Z\}$, and by $h_{jt}\in\mathbb{R}$ the element of $h$ corresponding to $\rho_{jt}$, $1\leq j<t\leq n_Z$. Similarly to $\gamma_j$, partition every $h_j$ into subvectors $h_j^{(c)}$ and $h_j^{(d)}$ corresponding to the continuous and remaining regressors, respectively.

For brevity, for every $k\in\{1, \ldots ,n_Z\}$ and $x\in \mathbb{R}^{k}$, introduce the following notation:
\begin{align}
    a_{j}^{(k)}\left(x\right)
    &= \frac{\partial\Phi_{k}\left(x; \Sigma_{k}^{0}\right)}{\partial x_{j}},
    \qquad j\in\{1, \ldots, k\},\\
    b_{jt}^{(k)}\left(x\right)
    &= \left.\frac{\partial\Phi_{k}\left(x; \Sigma\right)}
    {\partial\Sigma_{jt}}\right|_{\Sigma = \Sigma_{k}^{0}},
    \qquad 1\leq j < t\leq k.
\end{align}

Differentiating the expression for $p_{k}\left(\theta; w\right)$ in (\ref{eq:prefix}) with respect to the parameter vector in direction $h$ and applying the chain rule, for every $w\in \mathbb{R}^{n_W}$ and $k\in \{1, \ldots, n_Z\}$ we obtain:
\begin{align}\label{eq:direction}
    D_hp_k\left(\theta^0;w\right)
    &=\sum\limits_{j=1}^{k}a_j^{(k)}\left(w\gamma_1^0,\ldots,w\gamma_k^0\right)
    \underbrace{\left.\frac{d}{d\tau}
    w\left(\gamma_j^0+\tau h_j\right)\right|_{\tau=0}}_{wh_j}
    +\nonumber\\
    &+\sum\limits_{1\leq j<t\leq k}b_{jt}^{(k)}\left(w\gamma_1^0,\ldots,w\gamma_k^0\right)
    \underbrace{\left.\frac{d}{d\tau}
    \left(\rho_{jt}^0+\tau h_{jt}\right)\right|_{\tau=0}}_{h_{jt}}
    =\nonumber\\
    &=\sum\limits_{j=1}^{k}a_j^{(k)}\left(w\gamma_1^0,\ldots,w\gamma_k^0\right)wh_j
    +\sum\limits_{1\leq j<t\leq k}b_{jt}^{(k)}\left(w\gamma_1^0,\ldots,w\gamma_k^0\right)h_{jt}.
\end{align}
Here and throughout the subsequent derivations, sums over empty sets of indices are understood to be equal to zero.

According to Assertion~\ref{item:mvn_cdf_derivative_analyticity} of Lemma~\ref{lemma:mvn_cdf_analytic}, the functions $a_j^{(k)}\left(x\right)$ and $b_{jt}^{(k)}\left(x\right)$ are real analytic with respect to $x$ on $\mathbb{R}^{k}$.

Denote by $\bar{w}^{(d)}$ the realization of the remaining regressors specified in Condition~\ref{ass:support} of Assumption~\ref{ass:id}. Since the functions $a_j^{(k)}\left(x\right)$ and $b_{jt}^{(k)}\left(x\right)$ are real analytic with respect to $x$, and both $x_j=w\gamma_j^0$ and $wh_j$ are affine functions of $w^{(c)}$ for a fixed $\bar{w}^{(d)}$, according to (\ref{eq:direction}) the directional derivative $D_hp_k\left(\theta^0;\left(w^{(c)},\bar{w}^{(d)}\right)\right)$ is real analytic with respect to $w^{(c)}$ on $\mathbb{R}^{n_W^{(c)}}$ as a sum of products and compositions of real analytic functions.

According to equality (\ref{eq:prefix_rank_condition}) from the statement of the lemma, this directional derivative equals zero for every $w^{(c)}$ such that $\left(w^{(c)},\bar{w}^{(d)}\right)\in\operatorname{supp}\left(W_i\right)$. Since, according to Condition~\ref{ass:support} of Assumption~\ref{ass:id}, this set contains a nonempty open subset of $\mathbb{R}^{n_W^{(c)}}$, using the identity theorem for real analytic functions as in the proof of Lemma~\ref{lemma:prefix_injective}, we obtain that $D_hp_k\left(\theta^0;\left(w^{(c)},\bar{w}^{(d)}\right)\right)=0$ for every $w^{(c)}\in\mathbb{R}^{n_W^{(c)}}$.

Thus, the real analyticity of the directional derivative with respect to the continuous regressors, combined with Condition~\ref{ass:support} of Assumption~\ref{ass:id}, allows us to extend equality (\ref{eq:prefix_rank_condition}) beyond the support of the regressors. Consequently, taking into account (\ref{eq:direction}), for every $w=\left(w^{(c)},\bar{w}^{(d)}\right)\in\mathbb{R}^{n_W}$ and $k\in\{1,\ldots,n_Z\}$ we have:
\begin{align}\label{eq:direction_extended}
    D_hp_k\left(\theta^0;w\right)
    =\sum\limits_{j=1}^{k}a_j^{(k)}\left(x\right)wh_j
    +\sum\limits_{1\leq j<t\leq k}b_{jt}^{(k)}\left(x\right)h_{jt}=0,
\end{align}
where $x=\left(w\gamma_1^0,\ldots,w\gamma_k^0\right)$.

\subsection{Identification of the regression coefficient directions for a fixed realization of the remaining regressors}

Below, we show that for every $k\in\{1,\ldots,n_Z\}$ and $w=\left(w^{(c)},\bar{w}^{(d)}\right)\in\mathbb{R}^{n_W}$, we have:
\begin{align}\label{eq:coefficient_direction_section}
    wh_k=0.
\end{align}

First, consider the case $k=1$. According to equality (\ref{eq:direction_extended}), we obtain:
\begin{align}
    a_1^{(1)}\left(w\gamma_1^0\right)wh_1
    =\phi_1\left(w\gamma_1^0;1\right)wh_1=0.
\end{align}
Since the standard normal PDF is strictly positive, we have $wh_1=0$.

Next, consider any $k\in\{2,\ldots,n_Z\}$, an arbitrary $w=\left(w^{(c)},\bar{w}^{(d)}\right)\in\mathbb{R}^{n_W}$ and a row vector $v$ satisfying Condition~\ref{ass:single} of Assumption~\ref{ass:id} for the considered $k$. For every $s\geq 0$, define the following row vectors:
\begin{align}
    w(s)&=\left(w^{(c)}+sv,\bar{w}^{(d)}\right),\\
    x(s)&=\left(w(s)\gamma_1^0,\ldots,w(s)\gamma_k^0\right).
\end{align}

According to Condition~\ref{ass:single} of Assumption~\ref{ass:id}, as shown in (\ref{eq:index_ray}) in the proof of Lemma~\ref{lemma:prefix_injective}, we have:
\begin{align}\label{eq:rank_single_ray}
    \begin{aligned}
        x_j(s)&=w\gamma_j^0+sv\gamma_j^{(c),0}
        \xrightarrow[s\to\infty]{}\infty,\qquad j\in\{1,\ldots,k-1\},\\
        x_k(s)&=w\gamma_k^0+sv\gamma_k^{(c),0}
        =w\gamma_k^0.
    \end{aligned}
\end{align}

Moreover, taking into account the partition of $h_j$ into $h_j^{(c)}$ and $h_j^{(d)}$, for every $j\in\{1,\ldots,k\}$ we obtain:
\begin{align}
    w(s)h_j
    &=\left(w^{(c)}+sv,\bar{w}^{(d)}\right)
    \begin{bmatrix}
        h_j^{(c)}\\
        h_j^{(d)}
    \end{bmatrix}=\nonumber\\
    &=\underbrace{w^{(c)}h_j^{(c)}+\bar{w}^{(d)}h_j^{(d)}}_{wh_j}
    +svh_j^{(c)}
    =wh_j+svh_j^{(c)}.
\end{align}

Taking into account (\ref{eq:rank_single_ray}), consider the limiting behavior of the terms in equality (\ref{eq:direction_extended}) evaluated at $w(s)$ according to Lemma~\ref{lemma:gaussian_ray} with $K=\{k\}$.

First, according to equality (\ref{eq:ray_retained_x}) of Lemma~\ref{lemma:gaussian_ray}, we obtain:
\begin{align}\label{eq:rank_retained_coefficient}
    \lim\limits_{s\to\infty}a_k^{(k)}\left(x(s)\right)
    =\phi_1\left(w\gamma_k^0;1\right)>0.
\end{align}

Next, for every $j\in\{1,\ldots,k-1\}$, we obtain:
\begin{align}\label{eq:rank_vanishing_coefficient}
    &\lim\limits_{s\to\infty}
    \left[a_j^{(k)}\left(x(s)\right)
    \left(wh_j+svh_j^{(c)}\right)\right]=\nonumber\\
    =&\lim\limits_{s\to\infty}
    \left[\underbrace{\left(1+s\right)a_j^{(k)}\left(x(s)\right)
    \frac{wh_j+svh_j^{(c)}}{1+s}}
    _{\text{Multiplying and dividing by }1+s}\right]=\nonumber\\
    =&\underbrace{\lim\limits_{s\to\infty}
    \left[\left(1+s\right)a_j^{(k)}\left(x(s)\right)\right]}
    _{\substack{=0\text{ according to }(\ref{eq:ray_vanishing_x})\\
    \text{of Lemma~\ref{lemma:gaussian_ray}}}}
    \lim\limits_{s\to\infty}
    \left[
    \underbrace{\frac{1}{1+s}}_{\to 0}wh_j
    +\underbrace{\frac{s}{1+s}}_{\to 1}vh_j^{(c)}
    \right]=\nonumber\\
    =&0\cdot vh_j^{(c)}=0.
\end{align}
The separation of the limit of the product into the product of the limits in (\ref{eq:rank_vanishing_coefficient}) is justified since both of these limits exist and are finite.

Finally, since for every pair of indices $1\leq j<t\leq k$ at least one of these indices does not belong to $K=\{k\}$, according to equality (\ref{eq:ray_vanishing_sigma}) of Lemma~\ref{lemma:gaussian_ray}, we obtain:
\begin{align}\label{eq:rank_vanishing_correlation}
    \lim\limits_{s\to\infty}b_{jt}^{(k)}\left(x(s)\right)=0.
\end{align}

Substituting $w(s)$ into equality (\ref{eq:direction_extended}) and taking into account that $a_k^{(k)}\left(x(s)\right)>0$ according to (\ref{eq:threshold}), we obtain:
\begin{align}\label{eq:dirray}
    wh_k+svh_k^{(c)}
    =-\frac{
    \underbrace{\displaystyle\sum\limits_{j=1}^{k-1}a_j^{(k)}\left(x(s)\right)
    \left(wh_j+svh_j^{(c)}\right)}
    _{\substack{\to 0\text{ as }s\to\infty\\
    \text{according to }(\ref{eq:rank_vanishing_coefficient})}}
    +\underbrace{\displaystyle\sum\limits_{1\leq j<t\leq k}
    b_{jt}^{(k)}\left(x(s)\right)h_{jt}}
    _{\substack{\to 0\text{ as }s\to\infty\\
    \text{according to }(\ref{eq:rank_vanishing_correlation})}}}
    {\underbrace{a_k^{(k)}\left(x(s)\right)}
    _{\substack{\to\phi_1\left(w\gamma_k^0;1\right)>0\\
    \text{according to }(\ref{eq:rank_retained_coefficient})}}}.
\end{align}

Consequently, taking the limit of both sides of equality (\ref{eq:dirray}) as $s\to\infty$, we obtain:
\begin{align}
    \lim\limits_{s\to\infty}\left(wh_k+svh_k^{(c)}\right)=0.
\end{align}
Since $wh_k+svh_k^{(c)}$ diverges to either $-\infty$ or $\infty$ whenever $vh_k^{(c)}\ne 0$, the obtained equality holds only if:
\begin{align}
    vh_k^{(c)}=0,\qquad wh_k=0.
\end{align}

Since $k\in\{2,\ldots,n_Z\}$ and $w^{(c)}\in\mathbb{R}^{n_W^{(c)}}$ were chosen arbitrarily, and equality (\ref{eq:coefficient_direction_section}) has already been established for $k=1$, this equality holds for every $k\in\{1,\ldots,n_Z\}$ and $w=\left(w^{(c)},\bar{w}^{(d)}\right)\in\mathbb{R}^{n_W}$.

\subsection{Identification of the correlation coefficient directions}

Below, we show that $h_{jk}=0$ for every $1\leq j<k\leq n_Z$. Taking into account equality (\ref{eq:coefficient_direction_section}), for every $k\in\{2,\ldots,n_Z\}$ and $w=\left(w^{(c)},\bar{w}^{(d)}\right)\in\mathbb{R}^{n_W}$, according to (\ref{eq:direction_extended}) we obtain:
\begin{align}\label{eq:corrdir}
    0
    &=\sum\limits_{l=1}^{k}a_l^{(k)}\left(w\gamma_1^0,\ldots,w\gamma_k^0\right)
    \underbrace{wh_l}_{\substack{=0\text{ according to}\\
    (\ref{eq:coefficient_direction_section})}}
    +\nonumber\\
    &+\sum\limits_{1\leq a<b\leq k}
    b_{ab}^{(k)}\left(w\gamma_1^0,\ldots,w\gamma_k^0\right)h_{ab}=\nonumber\\
    &=\sum\limits_{1\leq a<b\leq k}
    b_{ab}^{(k)}\left(w\gamma_1^0,\ldots,w\gamma_k^0\right)h_{ab}.
\end{align}

Consider any $k\in\{2,\ldots,n_Z\}$, $j\in\{1,\ldots,k-1\}$, $w=\left(w^{(c)},\bar{w}^{(d)}\right)\in\mathbb{R}^{n_W}$ and a row vector $v$ satisfying Condition~\ref{ass:pair} of Assumption~\ref{ass:id} for the considered $j$ and $k$. For every $s\geq 0$, define the following row vectors:
\begin{align}
    w(s)&=\left(w^{(c)}+sv,\bar{w}^{(d)}\right),\\
    x(s)&=\left(w(s)\gamma_1^0,\ldots,w(s)\gamma_k^0\right).
\end{align}

According to Condition~\ref{ass:pair} of Assumption~\ref{ass:id}, as shown in (\ref{eq:pair_index_ray}) in the proof of Lemma~\ref{lemma:prefix_injective}, we have:
\begin{align}\label{eq:rank_pair_ray}
    \begin{aligned}
        x_l(s)&=w\gamma_l^0+sv\gamma_l^{(c),0}
        =w\gamma_l^0,\qquad l\in\{j,k\},\\
        x_l(s)&=w\gamma_l^0+sv\gamma_l^{(c),0}
        \xrightarrow[s\to\infty]{}\infty,\qquad
        l\in\{1,\ldots,k\}\setminus\{j,k\}.
    \end{aligned}
\end{align}

Taking into account (\ref{eq:rank_pair_ray}), consider the limiting behavior of the functions $b_{ab}^{(k)}\left(x(s)\right)$ according to Lemma~\ref{lemma:gaussian_ray} with $K=\{j,k\}$.

First, according to equality (\ref{eq:ray_retained}) of Lemma~\ref{lemma:gaussian_ray}, we obtain:
\begin{align}\label{eq:rank_retained_correlation}
    \lim\limits_{s\to\infty}b_{jk}^{(k)}\left(x(s)\right)
    &=\left.
    \frac{\partial}{\partial\rho}
    \Phi_2\left(w\gamma_j^{0}, w\gamma_k^{0};
    \begin{bmatrix}
        1&\rho\\
        \rho&1
    \end{bmatrix}\right)
    \right|_{\rho=\rho_{jk}^0}=\nonumber\\
    &=\underbrace{\phi_2\left(w\gamma_{j}^{0}, w\gamma_{k}^{0};
    \begin{bmatrix}
        1&\rho_{jk}^0\\
        \rho_{jk}^0&1
    \end{bmatrix}\right)}
    _{\text{Reduction formula }(\ref{eq:plackett})}>0.
\end{align}

Next, for every pair of indices $1\leq a < b\leq k$ such that $(a, b)\ne(j, k)$, at least one of these indices does not belong to $K = \{j, k\}$. Consequently, according to equality (\ref{eq:ray_vanishing_sigma}) of Lemma~\ref{lemma:gaussian_ray}, we obtain:
\begin{align}\label{eq:rank_vanishing_other_correlations}
    \lim\limits_{s\to\infty}b_{ab}^{(k)}\left(x(s)\right)=0.
\end{align}

Substituting $w(s)$ into equality (\ref{eq:corrdir}) and separating the term corresponding to the pair of indices $(j, k)$ from the remaining terms, we obtain:
\begin{align}\label{eq:corrdir_ray}
    0=
    \underbrace{b_{jk}^{(k)}\left(x(s)\right)}
    _{\substack{\text{Converges to a positive value}\\
    \text{according to }(\ref{eq:rank_retained_correlation})}}h_{jk}
    +\sum\limits_{\substack{1\leq a<b\leq k\\(a,b)\ne(j,k)}}
    \underbrace{b_{ab}^{(k)}\left(x(s)\right)}
    _{\substack{\to 0\text{ as }s\to\infty\\
    \text{according to }(\ref{eq:rank_vanishing_other_correlations})}}h_{ab}.
\end{align}

Consequently, taking the limit of both sides of equality (\ref{eq:corrdir_ray}) as $s\to \infty$, we obtain:
\begin{align}
    0=\underbrace{\phi_2\left(w\gamma_j^0,w\gamma_k^0;
    \begin{bmatrix}
        1&\rho_{jk}^0\\
        \rho_{jk}^0&1
    \end{bmatrix}\right)}_{>0}h_{jk}.
\end{align}
Hence, $h_{jk}=0$. Since $j$ and $k$ were chosen arbitrarily, for every $1\leq j < k\leq n_{Z}$ we obtain:
\begin{align}\label{eq:correlation_direction_zero}
    h_{jk}=0.
\end{align}

\subsection{Identification of the regression coefficient directions}

Below, we show that $h_j=0$ for every $j\in\{1,\ldots,n_Z\}$. To this end, we first extend equality (\ref{eq:coefficient_direction_section}), established for a fixed realization of the remaining regressors, to every $w\in\operatorname{supp}\left(W_i\right)$.

Taking into account equalities (\ref{eq:prefix_rank_condition}), (\ref{eq:direction}) and (\ref{eq:correlation_direction_zero}), for every $w\in\operatorname{supp}\left(W_i\right)$ and $k\in\{1,\ldots,n_Z\}$ we obtain:
\begin{align}\label{eq:coefficient_direction_system}
    0=D_hp_k\left(\theta^0;w\right)
    &=\sum\limits_{j=1}^{k}a_j^{(k)}\left(w\gamma_1^0,\ldots,w\gamma_k^0\right)wh_j+\nonumber\\
    &+\underbrace{\sum\limits_{1\leq j<t\leq k}
    b_{jt}^{(k)}\left(w\gamma_1^0,\ldots,w\gamma_k^0\right)h_{jt}}
    _{\substack{=0\text{ according to}\\
    (\ref{eq:correlation_direction_zero})}}=\nonumber\\
    &=\sum\limits_{j=1}^{k}a_j^{(k)}\left(w\gamma_1^0,\ldots,w\gamma_k^0\right)wh_j.
\end{align}

Consider any $w\in\operatorname{supp}\left(W_i\right)$. Notice that equalities (\ref{eq:coefficient_direction_system}) constitute a homogeneous system of $n_Z$ linear equations with respect to $wh_1,\ldots,wh_{n_Z}$. Denote by $A\left(w\right)$ the $n_Z\times n_Z$ matrix of coefficients of this system, with elements:
\begin{align}
    A_{kj}\left(w\right)=
    \begin{cases}
        a_j^{(k)}\left(w\gamma_1^0,\ldots,w\gamma_k^0\right),&\text{if }j\leq k\\
        0,&\text{if }j>k
    \end{cases}.
\end{align}
Then the system of equations (\ref{eq:coefficient_direction_system}) can be represented as follows:
\begin{align}
    A\left(w\right)
    \begin{bmatrix}
        wh_1\\
        \vdots\\
        wh_{n_Z}
    \end{bmatrix}
    =
    \begin{bmatrix}
        0\\
        \vdots\\
        0
    \end{bmatrix}.
\end{align}
Since $A\left(w\right)$ is a lower triangular matrix, its determinant equals the product of its diagonal elements:
\begin{align}
    \det\left(A\left(w\right)\right)
    =\prod\limits_{k=1}^{n_Z}
    \underbrace{a_k^{(k)}\left(w\gamma_1^0,\ldots,w\gamma_k^0\right)}
    _{>0\text{ according to }(\ref{eq:threshold})}>0.
\end{align}
Consequently, $A\left(w\right)$ is nonsingular and the only solution of the system is the zero vector. Since $w\in\operatorname{supp}\left(W_i\right)$ was chosen arbitrarily, for every $j\in\{1,\ldots,n_Z\}$ and $w\in\operatorname{supp}\left(W_i\right)$ we obtain:
\begin{align}\label{eq:coefficient_direction_support}
    wh_j=0.
\end{align}

According to Condition~\ref{ass:span} of Assumption~\ref{ass:id}, we have $\operatorname{span}\left(\operatorname{supp}\left(W_i\right)\right)=\mathbb{R}^{n_W}$. Since the left-hand side of (\ref{eq:coefficient_direction_support}) is linear in $w$, using the same reasoning as in the identification of the regression coefficients in the proof of Lemma~\ref{lemma:prefix_injective}, we obtain that equality (\ref{eq:coefficient_direction_support}) holds for every $w\in\mathbb{R}^{n_W}$. In particular, substituting $w=h_j^T$, we obtain:
\begin{align}
    h_j^Th_j=\left\|h_j\right\|^2=0.
\end{align}
Consequently, for every $j\in\{1,\ldots,n_Z\}$ we have:
\begin{align}\label{eq:coefficient_direction_zero}
    h_j=0.
\end{align}

Finally, combining equalities (\ref{eq:correlation_direction_zero}) and (\ref{eq:coefficient_direction_zero}), we obtain $h=0$.

\section{Proof of Theorem~\ref{theorem:id}}\label{app:id}

Consider any $\tilde{\theta}\in\Theta$ such that the conditional distributions of $Z_i$ at $\theta^0$ and $\tilde{\theta}$ coincide almost surely. That is, for every $z\in\mathcal{Z}$ we have:
\begin{align}\label{eq:likelihood_equal_as}
    \text{L}\left(\theta^0;z,W_i\right)
    =\text{L}\left(\tilde{\theta};z,W_i\right)
    \quad\text{almost surely}.
\end{align}

According to the representation of the likelihood in (\ref{eq:likelihood}), both sides of equality (\ref{eq:likelihood_equal_as}) are continuous functions of $W_i$. Suppose, by contradiction, that for some $z\in\mathcal{Z}$ and $w\in\operatorname{supp}\left(W_i\right)$ we have $\text{L}\left(\theta^0;z,w\right)\ne\text{L}\left(\tilde{\theta};z,w\right)$. By continuity, this inequality also holds in some open neighborhood of $w$. Since $w\in\operatorname{supp}\left(W_i\right)$, the probability that $W_i$ belongs to this neighborhood is strictly positive, which contradicts equality (\ref{eq:likelihood_equal_as}). Consequently, for every $z\in\mathcal{Z}$ and $w\in\operatorname{supp}\left(W_i\right)$ we have the following equality:
\begin{align}\label{eq:likelihood_equal_support}
    \text{L}\left(\theta^0;z,w\right)
    =\text{L}\left(\tilde{\theta};z,w\right).
\end{align}

Therefore, taking into account the representation of the probabilities of satisfying the first $k$ selection criteria in (\ref{eq:prefix}), for every $k\in\{1, \ldots, n_{Z}\}$ and $w\in \operatorname{supp}\left(W_{i}\right)$ we obtain:
\begin{align}
    p_{k}\left(\theta^{0}; w\right)
    &=\sum\limits_{z\in \mathcal{Z}_{k}}
    \text{L}\left(\theta^{0}; z, w\right)
    =\sum\limits_{z\in \mathcal{Z}_{k}}
    \underbrace{\text{L}\left(\tilde{\theta};z, w\right)}
    _{\substack{\text{Equals }\text{L}\left(\theta^{0}; z, w\right)\\
    \text{according to }(\ref{eq:likelihood_equal_support})}}
    =p_{k}\left(\tilde{\theta}; w\right).
\end{align}
Hence, according to Lemma~\ref{lemma:prefix_injective}, we have $\tilde{\theta}=\theta^0$. Thus, the conditional distribution of $Z_i$ given $W_i$ uniquely determines the true parameter vector.

Notice that $Z_i$ takes values in the finite set $\mathcal{Z}$, the marginal distribution of $W_i$ does not depend on $\theta$, and, according to (\ref{eq:likelihood}), the conditional probabilities $\text{L}\left(\theta;z,w\right)$ are strictly positive and jointly continuous with respect to $\theta$ and $w$. Moreover, the identification result established above implies that condition (\ref{eq:finite_outcome_identification}) holds. Consequently, according to Assertion~\ref{item:finite_outcome_identification} of Lemma~\ref{lemma:finite_outcome_mle}, taking into account that $\left|\mathcal{Z}\right|=n_Z+1$, we obtain the following inequalities:
\begin{align}\label{eq:true_loglikelihood_finite}
    -\ln\left(n_Z+1\right)
    \leq\mathbb{E}\left(\ln\text{L}\left(\theta^0;Z_i,W_i\right)\right)
    \leq 0.
\end{align}

Furthermore, $\theta^0$ is the unique maximizer of the expected log-likelihood:
\begin{align}
    \left\{\theta^0\right\}=\operatorname*{argmax}_{\theta\in\Theta}
    \mathbb{E}\left(\ln\text{L}\left(\theta;Z_i,W_i\right)\right).
\end{align}

\section{Proof of Theorem~\ref{theorem:cons}}\label{app:cons}

Notice that $Z_i$ takes values in the finite set $\mathcal{Z}$, the marginal distribution of $W_i$ does not depend on $\theta$, and, according to (\ref{eq:likelihood}), the conditional probabilities $\text{L}\left(\theta;z,w\right)$ are strictly positive and jointly continuous with respect to $\theta$ and $w$. Moreover, according to Theorem~\ref{theorem:id}, the conditional distribution of $Z_i$ given $W_i$ uniquely determines the true parameter vector. Hence, condition (\ref{eq:finite_outcome_identification}) of Lemma~\ref{lemma:finite_outcome_mle} holds.

Furthermore, according to Assumption~\ref{ass:cons}, the observations $\left(Z_i,W_i\right)$ are independent and identically distributed and the parameter space $\Theta$ is compact. Hence, all the conditions of Assertion~\ref{item:finite_outcome_consistency} of Lemma~\ref{lemma:finite_outcome_mle} are satisfied.

Therefore, a measurable maximum likelihood estimator defined by (\ref{eq:mle}) exists for every $n\geq 1$, and every sequence of such estimators is strongly consistent:
\begin{align}
    \hat{\theta}^{\text{ML}}_n\xrightarrow{\text{a.s.}}\theta^{0}.
\end{align}

\section{Proof of Theorem~\ref{theorem:normal}}\label{app:normal}

\subsection{Finiteness and positive definiteness of the Fisher information matrix}

Suppose that Assumption~\ref{ass:id} holds and $\mathbb{E}\left(\left\|W_i\right\|_2^2\right)<\infty$.

Recall that $\mathcal{D}$ denotes the open set of parameter vectors for which $\Sigma$ is positive definite and $\Theta\subseteq\mathcal{D}$. Consider any admissible realization $z$ of $Z_i$ with $k$ observed selection variables. According to (\ref{eq:likelihood}), the likelihood contribution can be represented as:
\begin{align}
    \text{L}\left(\theta;z,w\right)
    &=\Phi_k\left(x;\breve{\Sigma}^{(\breve z)}\right),\\
    x&=\left(\breve z_1w\gamma_1,\ldots,\breve z_kw\gamma_k\right).
\end{align}
Notice that the arguments of the MVN CDF are linear functions of $w$, with coefficients that are linear functions of $\theta$. Moreover, according to (\ref{eq:signcov}), the diagonal elements of $\breve{\Sigma}^{(\breve z)}$ are equal to one, whereas its off-diagonal elements are linear functions of the corresponding parameters:
\begin{align}
    \breve{\Sigma}_{ab}^{(\breve z)}
    =\breve z_a\breve z_b\rho_{ab},
    \qquad 1\leq a<b\leq k.
\end{align}
The matrix $\breve{\Sigma}^{(\breve z)}$ is positive definite for every $\theta\in\mathcal{D}$ since it is obtained from a positive definite principal submatrix of $\Sigma$ by multiplying the corresponding rows and columns by $\breve z_j\in\{-1,1\}$.

Consequently, all the conditions of Lemma~\ref{lemma:gaussian_likelihood_bounds} are satisfied for every $z\in\mathcal{Z}$. According to Assertion~\ref{item:gaussian_likelihood_regularity} of this lemma, $\text{L}\left(\theta;z,w\right)$ is strictly positive and jointly continuous with respect to $\theta$ and $w$. Moreover, $\text{L}\left(\theta;z,w\right)$ and $\ln\text{L}\left(\theta;z,w\right)$ are twice continuously differentiable with respect to $\theta$ on $\mathcal{D}$, and their first and second derivatives with respect to $\theta$ are jointly continuous with respect to $\theta$ and $w$.

Furthermore, since $\mathcal{D}$ is open and $\theta^0\in\mathcal{D}$, there exists a closed ball $B_0$ of positive radius centered at $\theta^0$ and contained in $\mathcal{D}$. Since $B_0$ is compact and $\mathcal{Z}$ is finite, according to Assertion~\ref{item:gaussian_bounds_uniform} of Lemma~\ref{lemma:gaussian_likelihood_bounds}, there exists a finite constant $C>0$, independent of $z$, $w$ and $\theta$, such that:
\begin{align}\label{eq:henv}
    \sup\limits_{\theta\in B_0}
    \max\limits_{z\in\mathcal{Z}}
    \left\|\nabla_\theta^2\ln\text{L}\left(\theta;z,w\right)\right\|_2
    \leq C\left(1+\left\|w\right\|_2^2\right).
\end{align}
Hence, taking into account the definition of $H_i\left(\theta\right)$, we obtain:
\begin{align}\label{eq:finite_hessian_assumption}
    \mathbb{E}\left(\sup\limits_{\theta\in B_0}
    \left\|H_i\left(\theta\right)\right\|_2\right)
    &=\mathbb{E}\left(
    \underbrace{\sup\limits_{\theta\in B_0}
    \left\|\nabla_\theta^2\ln\text{L}\left(\theta;Z_i,W_i\right)\right\|_2}
    _{\leq C\left(1+\left\|W_i\right\|_2^2\right)
    \text{ according to }(\ref{eq:henv})}
    \right)\leq\nonumber\\
    &\leq C\left(1+
    \underbrace{\mathbb{E}\left(\left\|W_i\right\|_2^2\right)}
    _{<\infty\text{ by assumption}}\right)<\infty.
\end{align}
The supremum in (\ref{eq:finite_hessian_assumption}) is measurable, since $B_0$ is separable and $H_i\left(\theta\right)$ is measurable with respect to the observations and continuous with respect to $\theta$. Moreover, since $\theta^0\in B_0$, we obtain:
\begin{align}\label{eq:finite_true_hessian}
    \mathbb{E}\left(\left\|H_i\left(\theta^0\right)\right\|_2\right)
    \leq
    \underbrace{\mathbb{E}\left(
    \sup\limits_{\theta\in B_0}
    \left\|H_i\left(\theta\right)\right\|_2\right)}
    _{<\infty\text{ according to }(\ref{eq:finite_hessian_assumption})}
    <\infty.
\end{align}

Notice that $Z_i$ takes values in the finite set $\mathcal{Z}$, the marginal distribution of $W_i$ does not depend on $\theta$, and the conditional probabilities $\text{L}\left(\theta;z,w\right)$ satisfy the regularity conditions established above on the open set $\mathcal{D}$ containing $\Theta$. Moreover, since these probabilities constitute the conditional distribution of $Z_i$ given $W_i=w$, for every $\theta\in\mathcal{D}$ and $w\in\mathbb{R}^{n_W}$ we have:
\begin{align}
    \sum\limits_{z\in\mathcal{Z}}
    \text{L}\left(\theta;z,w\right)=1.
\end{align}
Consequently, taking into account (\ref{eq:finite_true_hessian}), all the conditions of Lemma~\ref{lemma:finite_outcome_information} required to establish finiteness of the Fisher information matrix and the information equality are satisfied with $\mathcal{D}_0=\mathcal{D}$. Hence, we obtain:
\begin{align}\label{eq:score_second_moment}
    \mathbb{E}\left(
    \left\|s_i\left(\theta^0\right)\right\|_2^2\right)<\infty,
\end{align}
which implies finiteness of every element of $I\left(\theta^0\right)$. Moreover, the following equalities hold:
\begin{align}\label{eq:infoidentity}
    \mathbb{E}\left(s_i\left(\theta^0\right)\right)=0,\qquad
    \mathbb{E}\left(H_i\left(\theta^0\right)\right)
    =-I\left(\theta^0\right).
\end{align}

Next, let us establish positive definiteness of the Fisher information matrix. Since the first derivatives of $\text{L}\left(\theta;z,w\right)$ with respect to $\theta$ are jointly continuous with respect to $\theta$ and $w$, according to Lemma~\ref{lemma:finite_outcome_information}, it is sufficient to show that there is no nonzero column vector $h$ of the same dimension as $\theta$ such that:
\begin{align}\label{eq:likelihood_direction_zero}
    D_h\text{L}\left(\theta^0;z,w\right)=0,
    \qquad z\in\mathcal{Z},\quad
    w\in\operatorname{supp}\left(W_i\right).
\end{align}

Consider any column vector $h$ satisfying (\ref{eq:likelihood_direction_zero}). Differentiating both sides of equality (\ref{eq:prefix}) with respect to the parameter vector in direction $h$, for every $k\in\{1,\ldots,n_Z\}$ and $w\in\operatorname{supp}\left(W_i\right)$ we obtain:
\begin{align}
    D_hp_k\left(\theta^0;w\right)
    &=D_h\left(\sum\limits_{z\in\mathcal{Z}_k}
    \text{L}\left(\theta^0;z,w\right)\right)
    =\sum\limits_{z\in\mathcal{Z}_k}
    \underbrace{D_h\text{L}\left(\theta^0;z,w\right)}
    _{=0\text{ according to }(\ref{eq:likelihood_direction_zero})}
    =0.
\end{align}
Consequently, according to Lemma~\ref{lemma:prefix_rank}, we have $h=0$. Hence, taking into account the characterization of positive definiteness provided in Lemma~\ref{lemma:finite_outcome_information}, we obtain:
\begin{align}\label{eq:information_positive_definite}
    I\left(\theta^0\right)\succ 0.
\end{align}

This completes the proof of Assertion~\ref{item:information_pd} of Theorem~\ref{theorem:normal}.

\subsection{Asymptotic normality of maximum likelihood estimators and strong consistency of the estimator of the Fisher information matrix}

Suppose, additionally, that Assumptions~\ref{ass:cons} and \ref{ass:normal} hold.

Finally, let us verify the remaining conditions of Lemma~\ref{lemma:finite_outcome_normality}. According to Theorem~\ref{theorem:id}, the conditional distribution of $Z_i$ given $W_i$ uniquely determines the true parameter vector. Moreover, according to Assumption~\ref{ass:cons}, the observations $\left(Z_i,W_i\right)$ are independent and identically distributed and $\Theta$ is compact. Hence, the conditions of Assertion~\ref{item:finite_outcome_consistency} of Lemma~\ref{lemma:finite_outcome_mle} are satisfied. As established above, the conditional probabilities $\text{L}\left(\theta;z,w\right)$ also satisfy the conditions of Lemma~\ref{lemma:finite_outcome_information} with $\mathcal{D}_0=\mathcal{D}$.

According to Assumption~\ref{ass:normal}, $\theta^0$ is an interior point of $\Theta$. Moreover, $\theta^0$ is an interior point of the closed ball $B_0$ constructed above. Consequently, there exists a closed ball $B$ of positive radius centered at $\theta^0$ and contained in $\operatorname{int}\left(\Theta\right)\cap B_0$ and, therefore, in $\operatorname{int}\left(\Theta\right)\cap\mathcal{D}$. Taking into account (\ref{eq:finite_hessian_assumption}), we obtain:
\begin{align}
    \mathbb{E}\left(
    \sup\limits_{\theta\in B}
    \left\|H_i\left(\theta\right)\right\|_2\right)
    &\leq
    \underbrace{\mathbb{E}\left(
    \sup\limits_{\theta\in B_0}
    \left\|H_i\left(\theta\right)\right\|_2\right)}
    _{<\infty\text{ according to }(\ref{eq:finite_hessian_assumption})}
    <\infty,
\end{align}
where the first inequality follows from $B\subseteq B_0$.
Hence, condition (\ref{eq:finite_outcome_hessian_envelope}) is satisfied. Moreover, positive definiteness of the Fisher information matrix has been established in (\ref{eq:information_positive_definite}).

Consequently, all the conditions of Lemma~\ref{lemma:finite_outcome_normality} are satisfied. Applying this lemma, we obtain:
\begin{align}
    \sqrt{n}\left(\hat{\theta}^{\text{ML}}_n-\theta^0\right)
    &\xrightarrow{d}\text{N}\left(0,I\left(\theta^0\right)^{-1}\right),\\
    -\frac{1}{n}\sum\limits_{i=1}^{n}
    H_i\left(\hat{\theta}^{\text{ML}}_n\right)
    &\xrightarrow{\text{a.s.}}I\left(\theta^0\right).
\end{align}

This establishes (\ref{eq:normal}) and (\ref{eq:information_consistency}), completing the proof of Assertion~\ref{item:asymptotic_normality} and Theorem~\ref{theorem:normal}.

\section{Proof of Corollary~\ref{cor:refine}}\label{app:refine}

Corollary~\ref{cor:refine} follows from Corollary~\ref{cor:subsystems} by ordering the binary equations as in Corollary~\ref{cor:refine} and setting $K = 1$, $\mathcal{J}_{1}=(1, \ldots, n_{Z})$ and $d_{1t} = 1$ for every $t\in\{1, \ldots, n_{Z}\}$. In this case, $Z_{i}^{(1)} = Z_{i}$, condition (\ref{eq:subsystem_refinement}) coincides with (\ref{eq:observation_refinement}) upon setting $T_{1} = T$, and condition (\ref{eq:reduced_likelihood}) is satisfied trivially since $\theta_{R} = \theta$.

\section{Proof of Corollary~\ref{cor:subsystems}}\label{app:subsystems}

\subsection{Regularity properties of the conditional probabilities}\label{app:subsystems_reduction}

Recall that $\mathcal{D}$ denotes the open set of parameter vectors for which the covariance matrix $\Sigma$ is positive definite. For every $b\in\{0,1\}^{n_Z}$, denote by $\pi_b\left(\theta;w\right)$ the conditional probability of observing the corresponding realization of $Z_i^*$ given $W_i=w$. Using the same arguments as in (\ref{eq:likelihood}), taking into account (\ref{eq:latent}) and (\ref{eq:errors}), we obtain:
\begin{align}\label{eq:full_binary_probability}
    \pi_{b}\left(\theta; w\right)
    &=\mathbb{P}_{\theta}\left(
    Z_{i}^{*} = b\mid W_{i} = w\right) = \nonumber\\
    &=\mathbb{P}_{\theta}\left(
    -\breve b_{1}U_{1i}\leq\breve b_{1}w\gamma_{1},
    \ldots,
    -\breve b_{n_Z}U_{n_Zi}\leq\breve b_{n_Z}w\gamma_{n_Z}
    \mid W_{i} = w\right)=\nonumber\\
    &=\Phi_{n_Z}\left(
    \breve b_{1}w\gamma_{1},\ldots,
    \breve b_{n_Z}w\gamma_{n_Z};
    \breve\Sigma^{(\breve b)}\right),
\end{align}
where $\breve b_{j} = 2b_{j} - 1$, $j\in\{1, \ldots, n_{Z}\}$. The second equality holds because, conditional on $W_{i} = w$, the probability of any latent index equaling zero is zero. The last equality follows from joint normality of the sign-transformed errors with covariance matrix $\breve\Sigma^{(\breve b)}=A^{(\breve b)}\Sigma A^{(\breve b)}$ defined according to (\ref{eq:signcov}). 

Notice that covariance matrix $\breve\Sigma^{(\breve b)}$ is positive definite for every parameter $\theta\in\mathcal{D}$, because matrix $A^{(\breve b)}$ is nonsingular and covariance matrix $\Sigma$ is positive definite. Moreover, the arguments of the MVN CDF are linear functions of $w$ with coefficients linear in $\theta$, whereas the distinct elements of $\breve\Sigma^{(\breve b)}$ are either constant or linear functions of $\theta$. Hence, according to Assertion~\ref{item:gaussian_likelihood_regularity} of Lemma~\ref{lemma:gaussian_likelihood_bounds}, the probabilities $\pi_{b}\left(\theta; w\right)$ are strictly positive and jointly continuous on set $\mathcal{D}\times\mathbb{R}^{n_{W}}$.

For every $r\in\mathcal{R}$, denote by $q_{r}\left(\theta; w\right)$ the conditional probability of observing $R_{i} = r$ given $W_{i} = w$, expressed as a function of the original parameter vector. Taking into account $R_{i} = M\left(Z_{i}^{*}\right)$, we obtain:
\begin{align}\label{eq:subsystems_aggregation}
    q_{r}\left(\theta; w\right) =\mathbb{P}_\theta\left(R_{i} = r\mid W_{i} = w\right) = \sum\limits_{\substack{b\in\{0, 1\}^{n_{Z}}:\\M(b) = r}}
    \underbrace{\pi_{b}\left(\theta; w\right)}_{>0}>0,
\end{align}
where the last inequality follows from the definition of $\mathcal{R}$ as the image of $M\left(\cdot\right)$. Consequently, $q_{r}\left(\theta; w\right)$ is also jointly continuous on set $\mathcal{D}\times \mathbb{R}^{n_W}$ as a finite sum of jointly continuous functions.

Denote by $\mathcal{D}_{R} = P\mathcal{D}$ the set of reduced parameter vectors associated with $\mathcal{D}$. Moreover, notice that $\Theta_{R}\subseteq \mathcal{D}_{R}$. According to (\ref{eq:reduced_likelihood}), $q_{R,r}\left(\theta_R;w\right)$ is well defined and strictly positive on set $\mathcal{D}_R\times\mathbb{R}^{n_W}$, and for every parameter $\theta\in\mathcal{D}$ we have:
\begin{align}\label{eq:subsystems_probability}
    q_{r}\left(\theta;w\right) = q_{R, r}\left(P\theta; w\right).
\end{align}

Since $P$ selects distinct elements of $\theta$, we have $PP^{T} = I_{n_{\theta_R}}$. Consider any $\bar{\theta}_R\in \mathcal{D}_{R}$ and any $\bar{\theta}\in \mathcal{D}$ such that $P\bar\theta=\bar\theta_R$. For every $\theta_{R}$ sufficiently close to $\bar{\theta}_{R}$, consider the parameter vector $\bar{\theta} + P^{T}\left(\theta_{R} - \bar{\theta}_{R}\right)$. Since $\mathcal{D}$ is open and this vector tends to $\bar{\theta}\in\mathcal{D}$ as $\theta_{R}$ tends to $\bar\theta_{R}$, it belongs to $\mathcal{D}$ for all $\theta_{R}$ in some open neighborhood of $\bar\theta_R$. Moreover, we have:
\begin{align}
    P\left(\bar{\theta} + P^{T}\left(\theta_{R} - \bar\theta_{R}\right)\right)
    &=\underbrace{P\bar{\theta}}_{=\bar{\theta_R}}
    +\underbrace{PP^{T}}_{=I_{n_{\theta_R}}}\left(\theta_{R} - \bar\theta_{R}\right)=\theta_{R}.
\end{align}

Hence, this neighborhood is contained in $\mathcal{D}_R$. Taking into account (\ref{eq:subsystems_probability}), in this neighborhood we obtain:
\begin{align}
    q_{R, r}\left(\theta_{R}; w\right) = q_{r}\left(\underbrace{\bar{\theta} + P^{T}\left(\theta_{R} - \bar{\theta}_{R}\right)}_{\in\mathcal{D}}; w\right).
\end{align}

Thus, $q_{R, r}\left(\theta_{R}; w\right)$ is jointly continuous with respect to parameter $\theta_{R}$ and $w$ in a neighborhood of $\bar{\theta}_{R}$ as a composition of continuous functions. Since $\bar{\theta}_{R}$ was chosen arbitrarily, $\mathcal{D}_{R}$ is open and $q_{R, r}\left(\theta_R; w\right)$ is jointly continuous on set $\mathcal{D}_{R}\times\mathbb{R}^{n_{W}}$ and, therefore, on set $\Theta_{R}\times \mathbb{R}^{n_{W}}$.

\subsection{Global identification}\label{app:subsystems_id}

\subsubsection{Likelihood functions associated with the subsystems}

First, we show that every subsystem constitutes a sequential multivariate probit model of the form considered in Section~\ref{sec:model}. Specifically, for each $l\in \{1, \ldots, K\}$, denote:
\begin{align}
    U_{ti}^{(l)} = d_{lt}U_{j_{lt}i},\qquad t\in \{1, \ldots, n_{l}\},\qquad
    U_{i}^{(l)}=\left(U_{1i}^{(l)}, \ldots, U_{n_li}^{(l)}\right).
\end{align}

Taking into account (\ref{eq:latent}), (\ref{eq:subsystem_latent}) and (\ref{eq:subsystem_parameters}), we obtain:
\begin{align}
    Z_{ti}^{*(l)}
    & = \mathbb{I}\left(d_{lt}\left(W_{i}\gamma_{j_{lt}} + U_{j_{lt}i}\right)\geq 0\right) = \mathbb{I}\left(W_{i}\underbrace{d_{lt}\gamma_{j_{lt}}}_{=\gamma_t^{(l)}}
     + \underbrace{d_{lt}U_{j_{lt}i}}_{=U_{ti}^{(l)}}\geq 0\right)=\nonumber\\
    &= \mathbb{I}\left(W_{i}\gamma_{t}^{(l)} + U_{ti}^{(l)}\geq 0\right),
\end{align}
where the first equality holds almost surely since, for every $w$, the conditional probability of $W_{i}\gamma_{j_{lt}} + U_{j_{lt}i} = 0$ given $W_{i} = w$ is zero.  

According to (\ref{eq:errors}), random errors $U_{i}^{(l)}$ are conditionally multivariate normal with zero mean vector and a covariance matrix that does not depend on $w$. Moreover, we have:
\begin{align}\label{eq:subsystem_covariance}
    \operatorname{Var}\left(U_{ti}^{(l)}\mid W_{i} = w\right)
    &=\underbrace{d_{lt}^2}_{=1}\underbrace{\operatorname{Var}\left(U_{j_{lt}i}\mid W_i=w\right)}_{=1}=1,\\
    \operatorname{Cov}\left(U_{ti}^{(l)},U_{si}^{(l)}\mid W_i=w\right)
    &=d_{lt}d_{ls}\underbrace{\operatorname{Cov}\left(U_{j_{lt}i},U_{j_{ls}i}\mid W_i=w\right)}_{=\rho_{j_{lt}j_{ls}}}=\nonumber\\
    &=d_{lt}d_{ls}\rho_{j_{lt}j_{ls}}=\rho_{ts}^{(l)},\qquad 1\leq t<s\leq n_l.
\end{align}

The covariance matrix defined by (\ref{eq:subsystem_covariance}) is positive definite, since it is obtained from a positive definite principal submatrix of $\Sigma$ by simultaneously reordering its rows and columns and multiplying the resulting matrix from the left and right by a nonsingular diagonal matrix with diagonal elements belonging to $\{-1, 1\}$. Since $Z_{i}^{(l)}$ is obtained from $Z_{i}^{*(l)}$ according to (\ref{eq:observed}), the considered subsystem is a sequential multivariate probit model with parameter vector $\theta^{(l)} = P_{l}\theta_R$, parameter space $\Theta^{(l)}=P_{l}\Theta_{R}$ and true parameter vector $\theta^{(l), 0}=P_{l}\theta_R^{0}$.

Let $\text{L}^{(l)}\left(\theta^{(l)}; z, w\right)$ be the likelihood contribution associated with subsystem $l$. Taking into account (\ref{eq:subsystem_refinement}), for every $\theta_{R}\in \mathcal{D}_{R}$, $z\in\mathcal{Z}^{(l)}$ and $w\in \mathbb{R}^{n_W}$ we obtain:
\begin{align}\label{eq:subsystems_likelihood}
    \text{L}^{(l)}\left(P_{l}\theta_{R}; z, w\right)
    &= \mathbb{P}_{\theta}\left(Z_{i}^{(l)} = z\mid W_{i} = w\right) = \mathbb{P}_{\theta}\left(T_{l}\left(R_{i}\right) = z\mid W_{i} = w\right) = \nonumber \\
    &=\sum\limits_{\substack{r\in\mathcal{R}:\\T_{l}(r) = z}}
    \underbrace{\mathbb{P}_\theta\left(R_{i} = r\mid W_{i} = w\right)}_{=q_{R, r}\left(\theta_R; w\right)} = \sum\limits_{\substack{r\in\mathcal{R}:\\T_{l}(r) = z}}q_{R, r}\left(\theta_{R}; w\right),
\end{align}
where $\theta$ is any element of set $\mathcal{D}$ such that $P\theta=\theta_R$. Notice that (\ref{eq:subsystem_refinement}) is a property of the deterministic observation mechanisms. Even if interpreted as an almost sure equality at $\theta^{0}$, it must hold for every possible realization of $Z_{i}^{*}$, because every such realization has strictly positive conditional probability given $W_{i} = w$ for every $w$ and, therefore, strictly positive unconditional probability. Consequently, equality (\ref{eq:subsystems_likelihood}) holds on the entire set $\mathcal{D}_{R}\times \mathbb{R}^{n_W}$.

Recall that every binary equation is included in at least one of the considered subsystems. Moreover, according to (\ref{eq:subsystem_pairs}) and (\ref{eq:reduced_parameter}), every correlation coefficient included in $\theta_{R}$ is associated with a pair of binary equations jointly included in at least one subsystem. Consequently, every element of $\theta_{R}$ is selected by at least one of the matrices $P_{l}$, possibly with a change of sign. Hence, for every column vector $h\in \mathbb{R}^{n_{\theta_R}}$ we obtain:
\begin{align}\label{eq:subsystems_coverage}
    \left[P_{l}h=0,\quad\forall l\in\{1, \ldots, K\}\right]
    \quad\implies \quad h=0.
\end{align}

\subsubsection{Identification of the reduced parameter vector}

Consider any parameter $\tilde{\theta}_{R}\in \Theta_{R}$ such that the conditional distributions of $R_{i}$ given $W_{i}$ associated with $\tilde{\theta}_{R}$ and $\theta_{R}^{0}$ coincide almost surely. That is, for every $r\in \mathcal{R}$ we have:
\begin{align}\label{eq:subsystems_equal_probabilities}
    q_{R, r}\left(\tilde\theta_{R}; W_{i}\right) = q_{R, r}\left(\theta_{R}^{0}; W_{i}\right)
    \quad\text{almost surely}.
\end{align}

Consequently, according to (\ref{eq:subsystems_likelihood}), for every $l\in\{1,\ldots,K\}$ and $z\in\mathcal{Z}^{(l)}$ we obtain:
\begin{align}
    \text{L}^{(l)}\left(P_{l}\tilde{\theta}_{R}; z, W_{i}\right)
    &= \sum\limits_{\substack{r\in\mathcal{R}:\\T_{l}(r) = z}}
    \underbrace{q_{R, r}\left(\tilde{\theta}_{R}; W_{i}\right)}_{=q_{R, r}\left(\theta_{R}^{0}; W_{i}\right)\text{ a.s.}} = \sum\limits_{\substack{r\in\mathcal{R}:\\T_{l}(r) = z}}q_{R, r}\left(\theta_{R}^{0}; W_{i}\right) = \nonumber \\
    &= \text{L}^{(l)}\left(P_{l}\theta_{R}^{0}; z, W_{i}\right)\quad\text{almost surely},
\end{align}
where the almost sure equality of the sums follows from finiteness of the set $\mathcal{R}$.

Since $P_{l}\tilde{\theta}_{R}\in \Theta^{(l)}$ and Assumption~\ref{ass:id} holds for subsystem $l$, according to Theorem~\ref{theorem:id} applied to this subsystem, we obtain:
\begin{align}
    P_{l}\tilde{\theta}_{R} = P_{l}\theta_{R}^{0}, \qquad l\in\{1, \ldots, K\}.
\end{align}

Taking into account (\ref{eq:subsystems_coverage}), we finally obtain:
\begin{align}
    \left[P_l\left(\tilde{\theta}_{R} - \theta_{R}^{0}\right) = 0,
    \quad\forall l\in\{1, \ldots, K\}\right]
    \implies\tilde{\theta}_{R} - \theta_{R}^{0} = 0.
\end{align}

Thus, $\tilde{\theta}_{R} = \theta_{R}^{0}$. Since equality of the joint distributions of $\left(R_{i}, W_{i}\right)$ implies equality of the corresponding conditional distributions of $R_{i}$ given $W_{i}$ almost surely, the reduced parameter vector is globally identified at its true value. This completes the proof of Assertion~1 of Corollary~\ref{cor:subsystems}.

\subsection{Existence and strong consistency of maximum likelihood estimators}

Recall that variable $R_{i}$ takes values in a finite set $\mathcal{R}$. Moreover, the marginal distribution of $W_{i}$ does not depend on the parameter vector, and, according to Appendix~\ref{app:subsystems_reduction}, the probabilities $q_{R, r}\left(\theta_{R}; w\right)$ are strictly positive and jointly continuous on set $\Theta_{R}\times \mathbb{R}^{n_{W}}$. Also, according to the results established in Appendix~\ref{app:subsystems_id}, condition (\ref{eq:finite_outcome_identification}) is satisfied with $R_{i}$, $\mathcal{R}$, $\theta_{R}$, $\theta_{R}^{0}$, $\Theta_{R}$ and $q_{R, r}\left(\theta_{R}; w\right)$ substituting for $Z_{i}$, $\mathcal{Z}$, $\theta$, $\theta^{0}$, $\Theta$ and $\text{L}\left(\theta; z, w\right)$, respectively. Under Assumption~\ref{ass:cons}, with the corresponding substitutions, the observations $\left(R_{i}, W_{i}\right)$ are independent and identically distributed and $\Theta_{R}$ is compact. Consequently, all the conditions of Assertion~\ref{item:finite_outcome_consistency} of Lemma~\ref{lemma:finite_outcome_mle} are satisfied. Therefore, a measurable maximum likelihood estimator defined by (\ref{eq:mle_subsystems}) exists for every $n\geq 1$, and every sequence of such estimators is strongly consistent:
\begin{align}
    \hat{\theta}^{\text{ML}}_{R, n}\xrightarrow{\text{a.s.}}\theta_{R}^{0}.
\end{align}
This completes the proof of Assertion~2 and Corollary~\ref{cor:subsystems}.

\bibliographystyle{plainnat}
\bibliography{references}

@article{Poirier1980,
    author={Poirier, Dale J.},
    title={Partial observability in bivariate probit models},
    journal={Journal of Econometrics},
    year={1980},
    volume={12},
    number={2},
    pages={209--217},
    doi={10.1016/0304-4076(80)90007-X}
}

@article{Meng1985,
    author={Meng, Chun-Lo and Schmidt, Peter},
    title={On the cost of partial observability in the bivariate probit model},
    journal={International Economic Review},
    year={1985},
    volume={26},
    number={1},
    pages={71--85}
}

@article{Freedman2010,
    author={Freedman, David A. and Sekhon, Jasjeet S.},
    title={Endogeneity in probit response models},
    journal={Political Analysis},
    year={2010},
    volume={18},
    number={2},
    pages={138--150}
}

@article{Lahiri2020,
    author={Lahiri, Kajal and Gao, Chuanming and Wixon, Bernard},
    title={Value of sample separation information in a sequential probit model},
    journal={Arthaniti: Journal of Economic Theory and Practice},
    year={2020},
    volume={19},
    number={2},
    pages={151--176},
    doi={10.1177/0976747919900040}
}

@article{Plackett1954,
    author={Plackett, R. L.},
    title={A reduction formula for normal multivariate integrals},
    journal={Biometrika},
    year={1954},
    volume={41},
    number={3-4},
    pages={351--360},
    doi={10.1093/biomet/41.3-4.351}
}

@article{Prekopa1973,
    author={Pr{\'e}kopa, Andr{\'a}s},
    title={On logarithmic concave measures and functions},
    journal={Acta Scientiarum Mathematicarum (Szeged)},
    year={1973},
    volume={34},
    pages={335--343}
}

@article{Poirier2014,
    author={Poirier, Dale J.},
    title={Identification in multivariate partial observability probit},
    journal={International Journal of Mathematical Modelling and Numerical Optimisation},
    year={2014},
    volume={5},
    number={1--2},
    pages={45--63},
    doi={10.1504/IJMMNO.2014.059945}
}

@article{Potanin2026bounds,
    author={Potanin, Bogdan and Dolgikh, Sofiia},
    title={Bounds on the derivatives of the log-cumulative distribution function of the multivariate normal distribution},
    journal={Statistics \& Probability Letters},
    year={2027},
    volume={241},
    pages={110984},
    doi={10.1016/j.spl.2026.110984}
}

@article{Koyama2016,
    author={Koyama, Tamio},
    title={Holonomic modules associated with multivariate normal probabilities of polyhedra},
    journal={Funkcialaj Ekvacioj},
    year={2016},
    volume={59},
    number={2},
    pages={217--242},
    doi={10.1619/fesi.59.217}
}

@article{IariaWang2025,
    author={Iaria, Alessandro and Wang, Ao},
    title={Real analytic discrete choice models of demand: Theory and implications},
    journal={Econometric Theory},
    year={2025},
    volume={41},
    number={5},
    pages={1080--1128},
    doi={10.1017/S0266466624000148}
}

@article{Indritz1961,
    author={Indritz, Jack},
    title={An inequality for Hermite polynomials},
    journal={Proceedings of the American Mathematical Society},
    volume={12},
    number={6},
    pages={981--983},
    year={1961},
    doi={10.1090/S0002-9939-1961-0132852-2}
}

@book{Olive2014,
    author={Olive, David J.},
    title={Statistical Theory and Inference},
    publisher={Springer},
    address={Cham},
    year={2014},
    doi={10.1007/978-3-319-04972-4}
}

@book{Krantz2002,
    author={Krantz, Steven G. and Parks, Harold R.},
    title={A Primer of Real Analytic Functions},
    edition={2nd},
    year={2002},
    publisher={Birkh{\"a}user},
    doi={10.1007/978-0-8176-8134-0}
}

@book{Folland2024,
    author={Gerald B. Folland},
    title={Advanced Calculus},
    year={2024},
    edition={2nd},
    publisher={Published by the author},
    url={https://www.math.washington.edu/~folland/AdvCalc24.pdf}
}

@article{Manjunath2021,
    author={Manjunath, B. G. and Wilhelm, Stefan},
    title={Moments Calculation for the Doubly Truncated Multivariate Normal Density},
    journal={Journal of Behavioral Data Science},
    year={2021},
    volume={1},
    number={1},
    pages={17--33},
    doi={10.35566/jbds/v1n1/p2}
}

@book{Davison2003,
    author={Davison, A. C.},
    title={Statistical Models},
    year={2003},
    publisher={Cambridge University Press},
    address={Cambridge},
    series={Cambridge Series in Statistical and Probabilistic Mathematics}
}

@article{mnorm,
    title={mnorm: An R Package for Calculation and Differentiation of Conditional Multivariate Normal Densities and Probabilities},
    author={Dolgikh, Sofiia and Potanin, Bogdan},
    journal={arXiv preprint arXiv:2607.15382},
    year={2026}
}

@article{ChafaiConcordet2007,
    author={Chafa{\"i}, Djalil and Concordet, Didier},
    title={On the strong consistency of asymptotic {M}-estimators},
    journal={Journal of Statistical Planning and Inference},
    year={2007},
    volume={137},
    number={9},
    pages={2774--2783},
    doi={10.1016/j.jspi.2006.09.027}
}

@book{Folland1999,
    author={Folland, Gerald B.},
    title={Real Analysis: Modern Techniques and Their Applications},
    edition={2},
    year={1999},
    publisher={John Wiley \& Sons},
    address={New York}
}

@article{Jennrich1969,
    author={Jennrich, Robert I.},
    title={Asymptotic Properties of Non-Linear Least Squares Estimators},
    journal={The Annals of Mathematical Statistics},
    year={1969},
    volume={40},
    number={2},
    pages={633--643},
    doi={10.1214/aoms/1177697731}
}

@article{CappellariJenkins2006,
    author={Cappellari, Lorenzo and Jenkins, Stephen P.},
    title={Calculation of multivariate normal probabilities by simulation, with applications to maximum simulated likelihood estimation},
    journal={The Stata Journal},
    year={2006},
    volume={6},
    number={2},
    pages={156--189},
    doi={10.1177/1536867X0600600202}
}

@article{Jenkins2006,
    author={Jenkins, Stephen P. and Cappellari, Lorenzo and Lynn, Peter and J{\"a}ckle, Annette and Sala, Emanuela},
    title={Patterns of consent: Evidence from a general household survey},
    journal={Journal of the Royal Statistical Society: Series A (Statistics in Society)},
    year={2006},
    volume={169},
    number={4},
    pages={701--722},
    doi={10.1111/j.1467-985X.2006.00417.x}
}

@article{Dolgikh2026,
    author={Dolgikh, Sofiia and Potanin, Bogdan},
    title={Fertility and Labor Supply in {Mexico}},
    journal={Journal of Economic Studies},
    year={2026},
    volume={ahead-of-print},
    doi={https://doi.org/10.1108/JES-07-2025-0534}
}

@article{Wilde2000,
    author={Wilde, Joachim},
    title={Identification of multiple equation probit models with endogenous dummy regressors},
    journal={Economics Letters},
    year={2000},
    volume={69},
    number={3},
    pages={309--312}
}

@article{Mourifie2014,
    author={Mourifi{\'e}, Ismael and M{\'e}ango, Romuald},
    title={A note on the identification in two equations probit model with dummy endogenous regressor},
    journal={Economics Letters},
    year={2014},
    volume={125},
    number={3},
    pages={360--363},
    doi={10.1016/j.econlet.2014.10.006}
}

@incollection{McFadden1984,
    author={McFadden, Daniel L.},
    title={Econometric analysis of qualitative response models},
    booktitle={Handbook of Econometrics},
    editor={Griliches, Zvi and Intriligator, Michael D.},
    publisher={Elsevier},
    year={1984},
    volume={2},
    chapter={24},
    pages={1395--1457},
    doi={10.1016/S1573-4412(84)02016-X}
}

@article{EkvallBottai2023,
    author={Ekvall, Karl Oskar and Bottai, Matteo},
    title={Concave likelihood-based regression with finite-support response variables},
    journal={Biometrics},
    year={2023},
    volume={79},
    number={3},
    pages={2286--2297},
    doi={10.1111/biom.13760}
}

@book{Wooldridge2002,
    author={Wooldridge, Jeffrey M.},
    title={Econometric Analysis of Cross Section and Panel Data},
    publisher={MIT Press},
    year={2002}
}

@book{CoverThomas2006,
    author={Cover, Thomas M. and Thomas, Joy A.},
    title={Elements of Information Theory},
    edition={2},
    publisher={John Wiley \& Sons},
    year={2006}
}

@article{Pal2004,
    author={Pal, Sarmistha},
    title={Child schooling in Peru: Evidence from a sequential analysis of school progression},
    journal={Journal of Population Economics},
    year={2004},
    volume={17},
    number={4},
    pages={657--680},
    doi={10.1007/s00148-004-0196-z}
}

@article{Ferguson2008,
    author={Ferguson, John-Paul},
    title={The eyes of the needles: A sequential model of union organizing drives, 1999--2004},
    journal={Industrial and Labor Relations Review},
    year={2008},
    volume={62},
    number={1},
    pages={3--21},
    doi={10.1177/001979390806200101}
}

@article{DrakosGiannakopoulos2018,
    author={Drakos, Konstantinos and Giannakopoulos, Nicholas},
    title={Self and bank credit rationing: A trivariate probit with double selection},
    journal={Research in International Business and Finance},
    year={2018},
    volume={44},
    pages={124--134},
    doi={10.1016/j.ribaf.2017.04.049}
}

@article{LokshinSajaia2011,
    author={Lokshin, Michael and Sajaia, Zurab},
    title={Impact of interventions on discrete outcomes: Maximum likelihood estimation of the binary choice models with binary endogenous regressors},
    journal={The Stata Journal},
    year={2011},
    volume={11},
    number={3},
    pages={368--385},
    doi={10.1177/1536867X1101100303}
}

@article{HanVytlacil2017,
    author={Han, Sukjin and Vytlacil, Edward J.},
    title={Identification in a generalization of bivariate probit models with dummy endogenous regressors},
    journal={Journal of Econometrics},
    year={2017},
    volume={199},
    number={1},
    pages={63--73},
    doi={10.1016/j.jeconom.2017.04.001}
}

@article{VanDeVenVanPraag1981,
    author={van de Ven, Wynand P. M. M. and van Praag, Bernard M. S.},
    title={The demand for deductibles in private health insurance: A probit model with sample selection},
    journal={Journal of Econometrics},
    year={1981},
    volume={17},
    number={2},
    pages={229--252},
    doi={10.1016/0304-4076(81)90028-2}
}

@article{LahiriSong1999,
    author={Lahiri, Kajal and Song, Jae G.},
    title={Testing for normality in a probit model with double selection},
    journal={Economics Letters},
    year={1999},
    volume={65},
    number={1},
    pages={33--39},
    doi={10.1016/S0165-1765(99)00134-2}
}

@article{Sartori2003,
    author={Sartori, Anne E.},
    title={An estimator for some binary-outcome selection models without exclusion restrictions},
    journal={Political Analysis},
    year={2003},
    volume={11},
    number={2},
    pages={111--138},
    doi={10.1093/pan/mpg001}
}

@article{HanLee2019,
    author={Han, Sukjin and Lee, Sungwon},
    title={Estimation in a generalization of bivariate probit models with dummy endogenous regressors},
    journal={Journal of Applied Econometrics},
    year={2019},
    volume={34},
    number={6},
    pages={994--1015},
    doi={10.1002/jae.2727}
}

@article{LiPoskittZhao2019,
    author={Li, Chuhui and Poskitt, D. S. and Zhao, Xueyan},
    title={The bivariate probit model, maximum likelihood estimation, pseudo true parameters and partial identification},
    journal={Journal of Econometrics},
    year={2019},
    volume={209},
    number={1},
    pages={94--113},
    doi={10.1016/j.jeconom.2018.07.009}
}

@article{Roodman2011,
    author={Roodman, David},
    title={Fitting fully observed recursive mixed-process models with cmp},
    journal={The Stata Journal},
    year={2011},
    volume={11},
    number={2},
    pages={159--206},
    doi={10.1177/1536867X1101100202}
}

@manual{Potanin2026switchSelection,
    author={Potanin, Bogdan},
    title={{switchSelection}: Endogenous Switching and Sample Selection Regression Models},
    year={2026},
    note={R package version 2.1.0},
    doi={10.32614/CRAN.package.switchSelection},
    url={https://CRAN.R-project.org/package=switchSelection}
}

@article{Kossova2018,
    author={Kossova, Elena and Potanin, Bogdan},
    title={Heckman method and switching regression model multivariate generalization},
    journal={Applied Econometrics},
    year={2018},
    volume={50},
    pages={114--143}
}

@article{Rezaee2022,
    author={Rezaee, Alireza and Ganjali, Mojtaba and Samani, Ehsan Bahrami},
    title={Sample selection bias with multiple dependent selection rules: An application to survey data analysis with multilevel nonresponse},
    journal={Swiss Journal of Economics and Statistics},
    year={2022},
    volume={158},
    pages={8},
    doi={10.1186/s41937-022-00089-1}
}

@article{Mullahy2016,
    author={Mullahy, John},
    title={Estimation of multivariate probit models via bivariate probit},
    journal={The Stata Journal},
    year={2016},
    volume={16},
    number={1},
    pages={37--51},
    doi={10.1177/1536867X1601600107}
}

@article{Blackwell1953,
    author={Blackwell, David},
    title={Equivalent comparisons of experiments},
    journal={The Annals of Mathematical Statistics},
    year={1953},
    volume={24},
    number={2},
    pages={265--272},
    doi={10.1214/aoms/1177729032}
}

@article{Varin2011,
    author={Varin, Cristiano and Reid, Nancy and Firth, David},
    title={An overview of composite likelihood methods},
    journal={Statistica Sinica},
    year={2011},
    volume={21},
    number={1},
    pages={5--42}
}

@article{Hasebe2022,
    author={Hasebe, Takuya},
    title={Endogenous models of binary choice outcomes: Copula-based maximum-likelihood estimation and treatment effects},
    journal={The Stata Journal},
    year={2022},
    volume={22},
    number={4},
    pages={734--771},
    doi={10.1177/1536867X221140943}
}

@article{Chamberlain1986,
    author={Chamberlain, Gary},
    title={Asymptotic efficiency in semi-parametric models with censoring},
    journal={Journal of Econometrics},
    year={1986},
    volume={32},
    number={2},
    pages={189--218}
}

@article{Heckman1990,
    author={Heckman, James J.},
    title={Varieties of selection bias},
    journal={American Economic Review},
    year={1990},
    volume={80},
    number={2},
    pages={313--318}
}

@article{HeckmanNavarro2007,
    author={Heckman, James J. and Navarro, Salvador},
    title={Dynamic discrete choice and dynamic treatment effects},
    journal={Journal of Econometrics},
    year={2007},
    volume={136},
    number={2},
    pages={341--396},
    doi={10.1016/j.jeconom.2005.11.002}
}

@incollection{AbbringHeckman2008,
    author={Abbring, Jaap H. and Heckman, James J.},
    title={Dynamic policy analysis},
    booktitle={The Econometrics of Panel Data: Fundamentals and Recent Developments in Theory and Practice},
    editor={M{\'a}ty{\'a}s, L{\'a}szl{\'o} and Sevestre, Patrick},
    publisher={Springer},
    address={Berlin, Heidelberg},
    edition={3},
    year={2008},
    pages={795--863},
    doi={10.1007/978-3-540-75892-1_24}
}

@article{Lee1995,
    author={Lee, Lung-Fei},
    title={Semiparametric maximum likelihood estimation of polychotomous and sequential choice models},
    journal={Journal of Econometrics},
    year={1995},
    volume={65},
    number={2},
    pages={381--428},
    doi={10.1016/0304-4076(93)01591-9}
}

@misc{KomarovaMatcham2026,
    author={Komarova, Tatiana and Matcham, William},
    title={The Anatomy of Dependence in Multivariate Ordered Choice},
    year={2026},
    eprint={2205.05779},
    archivePrefix={arXiv},
    primaryClass={econ.EM},
    note={Revised October 22, 2026},
    doi={10.48550/arXiv.2205.05779}
}

@article{Barrett2015,
    author={Barrett, Jessica and Diggle, Peter and Henderson, Robin and Taylor-Robinson, David},
    title={Joint modelling of repeated measurements and time-to-event outcomes: Flexible model specification and exact likelihood inference},
    journal={Journal of the Royal Statistical Society: Series B (Statistical Methodology)},
    year={2015},
    volume={77},
    number={1},
    pages={131--148},
    doi={10.1111/rssb.12060}
}

@article{Maity2014,
    author={Maity, Arnab and Williams, Paige L. and Ryan, Louise and Missmer, Stacey A. and Coull, Brent A. and Hauser, Russ},
    title={Analysis of in vitro fertilization data with multiple outcomes using discrete time-to-event analysis},
    journal={Statistics in Medicine},
    year={2014},
    volume={33},
    number={10},
    pages={1738--1749},
    doi={10.1002/sim.6050}
}

\end{document}